%% file: main.tex
\documentclass[a4paper,11pt]{article}
\pdfoutput=1
\usepackage{jheppub}
\usepackage[T1]{fontenc}
\usepackage{tikz}
\usepackage{mathrsfs}
\usetikzlibrary{decorations.markings}
\usepackage{comment}
\usepackage{xcolor}
\usepackage{float}

\title{Chemical or Mechanical: Cosmological Collider Trispectrum from a Hidden Resonance}
\author[a,b]{Yanjiao Ma,}
\author[a,b]{Yi Wang,}
\author[a,b]{and Xingkai Zhang}

\affiliation[a]{Department of Physics, The Hong Kong University of Science and Technology,\\
Clear Water Bay, Kowloon, Hong Kong S.A.R., P.R. China}
\affiliation[b]{HKUST Jockey Club Institute for Advanced Study,\\
The Hong Kong University of Science and Technology, Hong Kong S.A.R., P.R. China}

\emailAdd{ymaby@connect.ust.hk}
\emailAdd{phyw@ust.hk}
\emailAdd{xzhanghu@connect.ust.hk}

\abstract{We study the primordial trispectrum in a model where the rolling inflaton generates a so-called chemical potential for a heavy complex scalar. In the presence of a linear $U(1)$-breaking interaction, a field redefinition reveals a hidden resonance underlying the production of heavy particles. {When the chemical potential $\lambda$ exceeds the mass parameter $\mu$ of the heavy scalar, the leading local signal in the collapsed limit oscillates at frequency $\lambda-\mu$ without exponential suppression.} The nonlocal signal, however, remains suppressed by $e^{-\pi\mu}$. {We also find an unsuppressed oscillation at the same frequency in the external single-soft limit. In both limits, summing all tree diagrams at leading order reveals partial cancellations among diagrams with different numbers of vertices. Applying the same power counting to the squeezed bispectrum, we identify a previously omitted three-vertex contribution. Finally, we verify the clock signals in both correlators using Lean.}}
\keywords{Cosmology of Theories BSM, Early Universe Particle Physics, de Sitter space}

\begin{document}
\maketitle
\flushbottom

\section{Introduction}
\label{sec:introduction}

The inflationary Universe provides a unique opportunity to probe particles with masses far beyond the reach of terrestrial colliders. Massive particles produced during inflation can leave characteristic signatures in the primordial non-Gaussianities~\cite{Chen:2009we,Chen:2009zp,Assassi:2012zq,Noumi:2012vr,Arkani-Hamed:2015bza,An:2017hlx}. In particular, the oscillations of a massive field in time can be imprinted as oscillations in the logarithm of momentum ratios. The frequency of these oscillations carries information about the particle mass, while their angular dependence can reveal its spin~\cite{Arkani-Hamed:2015bza,Chen:2015lza,Chen:2018sce,Lee:2016vti,Baumann:2019oyu}. These signatures form the basis of cosmological collider physics~\cite{Arkani-Hamed:2015bza,Chen:2015lza,Meerburg:2016zdz,Chen:2016nrs,Chen:2016uwp,Chen:2016hrz,Lu:2019tjj,Hook:2019zxa,Hook:2019vcn,Baumann:2011nk,Kumar:2017ecc,Kumar:2018jxz,Alexander:2019vtb,Kumar:2019ebj,Li:2020xwr,Cui:2021iie,Cabass:2024wob,Sohn:2024xzd,Philcox:2025bvj,Philcox:2025wts,Suman:2025tpv,Kumar:2026dih,Philcox:2026tjj}. For particles with masses well above the inflationary Hubble scale $H$, however, gravitational particle production is exponentially suppressed~\cite{Arkani-Hamed:2015bza,Li:2020xwr,Racco:2024aac}, severely limiting the mass reach of the cosmological collider.

One way to overcome this suppression is to exploit the kinetic energy of the rolling inflaton. A derivative coupling of the inflaton to a current built from heavy fields can generate an effective chemical potential during inflation, facilitating the production of particles much heavier than $H$~\cite{Wang:2019gbi,Sou:2021juh,Tong:2022cdz,Bodas:2024hih,Bodas:2025vpb,Sundrum:2026ghf,Adshead:2015kza,Chen:2018xck}. This mechanism has been studied extensively for fermions~\cite{Hook:2019vcn,Adshead:2018oaa,You:2026xoq,Han:2026dns,Song:2026zfo} and massive vector fields~\cite{Liu:2019fag,Wang:2020uic,Wang:2020ioa,Wang:2021qez,QinXianyu:2023Helical}, where the chemical potential modifies the dispersion relations of different helicity states and preferentially enhances the production of one helicity~\cite{Sou:2021juh}. The resulting enhancement of cosmological collider signals can substantially extend the range of accessible particle masses.

An interesting realization of the chemical potential mechanism for scalar particles was proposed by Bodas, Kumar and Sundrum~\cite{BodasKumarSundrum:2021Scalar}. In their model, the inflaton couples derivatively to the $U(1)$ current of a heavy complex scalar, with the $U(1)$ symmetry explicitly broken by a term linear in the scalar field. A field redefinition removes the inflaton--current coupling and introduces an oscillatory phase into the symmetry-breaking interaction. In this description, the rolling inflaton acts as a periodic source for the heavy field, allowing resonant particle production~\cite{BodasKumarSundrum:2021Scalar,Chen:2008wn,Chen:2010bka,Flauger:2016idt,Chen:2022vzh,Wang:2025qww}. The authors showed that this mechanism can generate a tree-level oscillatory signal in the squeezed bispectrum without exponential suppression, even for scalar masses well above $H$~\cite{BodasKumarSundrum:2021Scalar}.

The four-point function offers a further probe of the underlying particle production mechanism~\cite{Arkani-Hamed:2015bza,Chen:2018sce,Arkani-Hamed:2018kmz,Sleight:2019mgd,Sleight:2019hfp,Jazayeri:2022kjy,Ahmed:2026qtc,Ahmed:2026zuy}. In the collapsed limit, the momentum carried by the exchanged {heavy field} becomes soft, while the two pairs of external momenta can have different hard scales. This configuration admits two distinct types of clock signals~\cite{Han:2026dns,QinXianyu:2023Helical,TongWangZhu:2022CuttingRule}. The local signal oscillates in {the logarithm of the hard-scale ratio} and is analytic in the soft internal momentum. The nonlocal signal exhibits an additional oscillatory dependence on the soft internal momentum and is nonanalytic in it~\cite{Qin:2022lva,Qin:2023nhv}. Since these two signals originate from different particle processes, it is natural to ask whether the scalar chemical potential alleviates their exponential suppression in the same way.

In this work, we investigate this question by studying the inflaton four-point function in the scalar chemical-potential model of ref.~\cite{BodasKumarSundrum:2021Scalar}. We find a hierarchy between the local and nonlocal clock signals. We denote the chemical potential by $\lambda$ and the mass parameter of the heavy scalar by $\mu$. For $\lambda>\mu$, the leading local signal oscillates at frequency $\lambda-\mu$ and is free of exponential suppression. The nonlocal signal, however, remains exponentially suppressed by $e^{-\pi\mu}$. This behavior differs from that of a massive vector with a helical chemical potential, for which both the local and nonlocal signals can be exponentially enhanced~\cite{QinXianyu:2023Helical}.

To understand the origin of this hierarchy, we calculate the collapsed signal in both the original and the rotated field variables. The two descriptions reveal the same resonance, with the chemical-potential phase entering through the heavy-field modes in one description and the interaction vertices in the other. By examining the underlying particle processes, we identify two distinct sources of exponential suppression. One arises from the vertex time integrals, while the other originates from the expansion of the Bunch--Davies state in the late-time particle basis. The scalar chemical potential removes the former through resonant particle production, leaving the latter unchanged at fixed effective mass. The nonlocal signal requires an additional particle--antiparticle pair in the initial state and therefore retains its exponential suppression.

We also study the external single-soft limit, where one of the four external momenta becomes soft. {For $\lambda>\mu$, the leading clock signal in this limit is free of exponential suppression and oscillates at the same frequency $\lambda-\mu$ as the leading local signal in the collapsed limit. The oscillation amplitude depends on the shape of the triangle formed by the three hard momenta.} To determine the size of the signals in both limits, we include all tree diagrams at the same order in the couplings. We find that diagrams with different numbers of vertices can partially cancel, substantially reducing the signal amplitude. The same consideration leads us to revisit the squeezed bispectrum of ref.~\cite{BodasKumarSundrum:2021Scalar}, where an additional three-vertex diagram contributes at the same order as the two-vertex exchange considered there.

The remainder of this paper is organized as follows. In section~\ref{sec:model}, we review the scalar chemical-potential model and establish the perturbative setup. In section~\ref{sec:rotated}, we calculate the clock signals in the collapsed and external single-soft limits and study their amplitudes in the curvature trispectrum. In section~\ref{sec:original}, we rederive the collapsed signal in the original field variables. In section~\ref{sec:chemical-potential-resonance}, we discuss the relation between the chemical potential and resonant particle production, explain the origin of exponential suppression, and compare the scalar mechanism with a helical chemical potential. {In section~\ref{sec:lean}, we use Lean to verify the clock signals in the two soft limits of the trispectrum and in the squeezed limit of the bispectrum.} We conclude in section~\ref{sec:conclusions}. Appendices~\ref{app:local-nonlocal-clock-signals} and~\ref{app:general-c-clock-signals} present the calculations of the clock signals in the two soft limits beyond the large-mass and large-frequency approximations. In appendix~\ref{app:bispectrum}, we revisit the oscillatory signal in the squeezed bispectrum.

\paragraph*{Notation and conventions.}
At leading order in slow roll, we take the Hubble parameter $H$ to be constant and approximate the inflationary metric by the de Sitter metric $ds^2=-dt^2+a^2(t)d\mathbf x^2$, with $a(t)=e^{Ht}$. We use cosmic time $t$ and conformal time $\eta<0$, related by $dt=a\,d\eta$, so that $a(\eta)=-1/(H\eta)$. Unless otherwise indicated, we set $H=1$. We denote derivatives with respect to $t$ and $\eta$ by dots and primes, respectively.

For comoving momenta $\mathbf k_i$, we write $k_i=|\mathbf k_i|$. We use the shorthand $k_{12}\equiv k_1+k_2$, $k_{34}\equiv k_3+k_4$, $k_{123}\equiv k_1+k_2+k_3$, and $k_s\equiv|\mathbf k_1+\mathbf k_2|$.

\filbreak
\section{The model and perturbative setup}
\label{sec:model}

{
We investigate the tree-level four-point function in the scalar
chemical-potential model introduced in ref.~\cite{BodasKumarSundrum:2021Scalar}.
We first review the model and its field redefinition, then establish
the perturbative setup for the four-point calculation.\par}

\subsection{The action and field redefinition}
\label{sec:model-field-redefinition}

{
Let $\phi$ denote the inflaton and $\chi$ a heavy complex scalar.
We write the matter action as
$S=\int d^4x\,\sqrt{-g}\,\mathcal L$, with
\begin{equation}
\begin{aligned}
\mathcal L={}&-\frac12(\partial\phi)^2-V(\phi)
-|\partial\chi|^2-M^2|\chi|^2
\\
&-\frac{i}{\Lambda}\partial_\mu\phi
\left(\chi\partial^\mu\chi^\dagger-\chi^\dagger\partial^\mu\chi\right)
-\frac{c}{\Lambda^2}(\partial\phi)^2|\chi|^2
+\alpha(\chi+\chi^\dagger),
\end{aligned}
\label{eq:original-lagrangian}
\end{equation}
where $V(\phi)$ supports slow-roll inflation, $M$ is the bare mass
of $\chi$, and $\Lambda$ is the scale suppressing the
higher-dimensional operators. The dimensionless coefficient $c$ is a free parameter. The coefficient $\alpha$ has mass dimension
three and is taken to be real by a constant rephasing of $\chi$.\footnote{For a complex $\alpha$, the Hermitian linear term is $\alpha\chi+\alpha^*\chi^\dagger$. Since the other terms in~\eqref{eq:original-lagrangian} are invariant under a constant rephasing of $\chi$, the change of variables $\chi'=e^{i\arg\alpha}\chi$ brings the linear term to $|\alpha|(\chi'+\chi'^\dagger)$.}
Derivatives are contracted with the spacetime metric; in particular,
$|\partial\chi|^2=g^{\mu\nu}\partial_\mu\chi^\dagger\partial_\nu\chi$.
The inflaton--current coupling and the $(\partial\phi)^2|\chi|^2$
interaction involve $\phi$ only through its derivatives. Both preserve
the inflaton shift symmetry and the $U(1)$ symmetry
$\chi\to e^{i\theta}\chi$. The linear term $\alpha(\chi+\chi^\dagger)$
explicitly breaks this $U(1)$ symmetry.

On the homogeneous inflaton background $\phi_0(t)$, we define
\begin{equation}
\lambda\equiv\frac{\dot\phi_0}{\Lambda}.
\label{eq:chemical-potential}
\end{equation}
We treat $\dot\phi_0$, and hence $\lambda$, as approximately constant
at leading order in slow roll. On this background, the inflaton--current
coupling becomes $i\lambda(\chi\dot\chi^\dagger-\chi^\dagger\dot\chi)$,
which has the standard form of a chemical-potential coupling to the
$U(1)$ charge density.

To remove the explicit inflaton--current coupling, we perform the
field redefinition
\begin{equation}
\chi=e^{-i\phi/\Lambda}\widetilde\chi.
\label{eq:field-redefinition}
\end{equation}
This transformation involves the full inflaton field, including its
fluctuations. Substituting it into~\eqref{eq:original-lagrangian} gives
the equivalent Lagrangian
\begin{equation}
\begin{aligned}
\mathcal L={}&-\frac12(\partial\phi)^2-V(\phi)
-|\partial\widetilde\chi|^2-M^2|\widetilde\chi|^2
\\
&+\frac{1-c}{\Lambda^2}(\partial\phi)^2|\widetilde\chi|^2
+\alpha\left(e^{-i\phi/\Lambda}\widetilde\chi
+e^{i\phi/\Lambda}\widetilde\chi^\dagger\right),
\end{aligned}
\label{eq:rotated-lagrangian}
\end{equation}
where the inflaton--current coupling has been removed, while the linear
$U(1)$-breaking term in the rotated Lagrangian carries the phases
$e^{\pm i\phi/\Lambda}$. On the rolling inflaton background, these phases
oscillate with frequency $\lambda$, so that this term acts as an
oscillatory source for the heavy-field background.
\par}

\subsection{Background solution and mode functions}
\label{sec:background-modes}

In the following, we first determine the heavy-field background solution and then discuss the fluctuations. We write
\begin{equation}
\phi=\phi_0+\xi,\qquad
\chi=\chi_0+\sigma,\qquad
\widetilde\chi=\widetilde\chi_0+\widetilde\sigma.
\label{eq:fluctuation-decomposition}
\end{equation}
Integrating~\eqref{eq:chemical-potential} gives $\phi_0(t)/\Lambda=\lambda t+\theta_0$, where $\theta_0=\phi_0(0)/\Lambda$. The factor $e^{-i\theta_0}$ enters the $U(1)$-breaking term in~\eqref{eq:rotated-lagrangian} as a constant phase of $\alpha$. As discussed above, such a phase drops out of the inflaton correlators, so we set $\theta_0=0$ below. The inflaton background also contributes to the effective mass $M_{\mathrm{eff}}$ of the
redefined field $\widetilde\chi$. We define
\begin{equation}
M_{\mathrm{eff}}^2=M^2+(1-c)\lambda^2,
\qquad
\mu=\sqrt{M_{\mathrm{eff}}^2-\frac94},
\label{eq:effective-mass}
\end{equation}
and focus on the large-mass regime $M_{\mathrm{eff}}^2>9/4$, for
which the mass parameter $\mu$ is real.\footnote{For $c<1$, this condition can be satisfied even for a negative bare mass squared $M^2$. We include this possibility in our mass scans, as in ref.~\cite{BodasKumarSundrum:2021Scalar}.} From~\eqref{eq:rotated-lagrangian}, the
heavy-field background $\widetilde\chi_0(t)$ obeys the equation of motion (EOM)
\begin{equation}
\ddot{\widetilde\chi}_0+3\dot{\widetilde\chi}_0
+M_{\mathrm{eff}}^2\widetilde\chi_0=\alpha e^{i\lambda t}.
\label{eq:background-eom}
\end{equation}
The general solution contains a driven term and homogeneous terms whose
amplitudes decay as $a^{-3/2}$. The driven term has constant amplitude, so the homogeneous terms become small relative to it as the universe expands.\footnote{In computing the clock signals, we assume that the homogeneous terms are already negligible compared with the driven term over the time intervals that dominate the vertex integrals.} The background then approaches the driven solution~\cite{BodasKumarSundrum:2021Scalar}
\begin{equation}
\widetilde\chi_0(t)=e^{i\lambda t}\chi_0,
\qquad
\chi_0=\frac{\alpha}{M_{\mathrm{eff}}^2-\lambda^2+3i\lambda}.
\label{eq:background-solution}
\end{equation}
By~\eqref{eq:field-redefinition}, $\chi_0$ is the constant background
of the original field $\chi$.

Having determined the background, we now turn to the fluctuations and
their free mode functions. 
For the calculation in the rotated variables, we use the free
Lagrangian
\begin{equation}
\mathcal L_0=-\frac12(\partial\xi)^2
-|\partial\widetilde\sigma|^2
-M_{\mathrm{eff}}^2|\widetilde\sigma|^2,
\label{eq:free-lagrangian}
\end{equation}
neglecting gravitational mixing and treating the inflaton fluctuation
$\xi$ as massless at leading order in slow roll. The quadratic mixing between $\xi$ and
$\widetilde\sigma$ is treated perturbatively through the interaction
vertices in section~\ref{sec:interaction-vertices}~\cite{Chen:2009zp}.\footnote{Along with the mixing, we treat the corrections to the $\xi$ kinetic and mass terms induced by the heavy-field background as quadratic vertices. Each such insertion carries two additional powers of $\alpha$, so the canonical massless mode function suffices at leading order. We discuss the size of these corrections in section~\ref{sec:parameter-dependence}.} Thus~\eqref{eq:free-lagrangian} specifies the free part of our perturbative
expansion. The free Lagrangian is invariant under $U(1)$, while the explicit symmetry-breaking term sources the heavy-field background and contributes to the interactions.

We use the Fourier convention
$X(\eta,\mathbf x)=\int d^3k\,(2\pi)^{-3}
 e^{i\mathbf k\cdot\mathbf x}X_{\mathbf k}(\eta)$.
The interaction-picture fields are expanded as
\begin{equation}
\begin{aligned}
\xi_{\mathbf k}(\eta)
&=u_k(\eta)\hat c_{\mathbf k}
 +u_k^*(\eta)\hat c_{-\mathbf k}^\dagger,
\\
\widetilde\sigma_{\mathbf k}(\eta)
&=h_k(\eta)\hat a_{\mathbf k}
 +h_k^*(\eta)\hat b_{-\mathbf k}^\dagger,
\end{aligned}
\label{eq:mode-expansions}
\end{equation}
where $(\widetilde\sigma^\dagger)_{\mathbf k}
=h_k\hat b_{\mathbf k}+h_k^*\hat a_{-\mathbf k}^\dagger$
is the Fourier mode of the conjugate field.
Here $\hat a$ and $\hat b$ annihilate particles and antiparticles, respectively. The creation and annihilation operators satisfy the canonical commutation relations
\begin{equation}
[\hat a_{\mathbf k},\hat a_{\mathbf p}^\dagger]
=[\hat b_{\mathbf k},\hat b_{\mathbf p}^\dagger]
=[\hat c_{\mathbf k},\hat c_{\mathbf p}^\dagger]
=(2\pi)^3\delta^{(3)}(\mathbf k-\mathbf p),
\label{eq:ladder-commutators}
\end{equation}
and all other commutators vanish. We choose the Bunch--Davies vacuum, annihilated by all three sets of annihilation operators. Since the particle and antiparticle modes obey the same free equation of motion, the early-time positive-frequency condition selects the same mode function $h_k(\eta)$ for both.

The free EOMs for the mode functions are
\begin{equation}
u_k''-\frac{2}{\eta}u_k'+k^2u_k=0,
\qquad
h_k''-\frac{2}{\eta}h_k'
+\left(k^2+\frac{M_{\mathrm{eff}}^2}{\eta^2}\right)h_k=0.
\label{eq:free-mode-equations}
\end{equation}
With the above vacuum, their normalized solutions are
\begin{equation}
u_k(\eta)=\frac{(1+ik\eta)e^{-ik\eta}}{\sqrt{2k^3}},
\qquad
h_k(\eta)=\frac{\sqrt\pi}{2}e^{-\pi\mu/2+i\pi/4}
(-\eta)^{3/2}H^{(1)}_{i\mu}(-k\eta),
\label{eq:bd-mode-functions}
\end{equation}
where $H^{(1)}_{i\mu}$ is the Hankel function of the first kind.
The normalization is fixed by
\begin{equation}
u_k u_k^{*\prime}-u_k'u_k^*
=h_k h_k^{*\prime}-h_k'h_k^*=\frac{i}{a^2}.
\label{eq:mode-wronskians}
\end{equation}
The two independent oscillator sets imply that free heavy-field
contractions pair $\widetilde\sigma$ with
$\widetilde\sigma^\dagger$, while contractions of two
$\widetilde\sigma$ fields or two $\widetilde\sigma^\dagger$ fields
vanish. We retain the full Hankel mode here and introduce the
kinematic approximations when evaluating the clock signals.

\subsection{Interaction vertices}
\label{sec:interaction-vertices}

Expanding Lagrangian~\eqref{eq:rotated-lagrangian} in the fluctuations defined in~\eqref{eq:fluctuation-decomposition} and using the background solution~\eqref{eq:background-solution}, we obtain the interactions between
$\xi$ and $\widetilde\sigma$ needed for the tree-level four-point
calculation. The quadratic mixing is~\cite{BodasKumarSundrum:2021Scalar}
\begin{equation}
\mathcal L_{\mathrm{mix}}
=\frac{e^{-i\lambda t}}{\Lambda}
\left[-2(1-c)\lambda\chi_0^*\dot\xi-i\alpha\xi\right]
\widetilde\sigma+\mathrm{h.c.}
\label{eq:mixing-interactions}
\end{equation}
The derivative mixing arises from expanding the derivative interaction
$(\partial\phi)^2|\widetilde\chi|^2$ around the backgrounds
$\phi_0$ and $\widetilde\chi_0$. The nonderivative mixing arises from expanding the $U(1)$-breaking
term $\alpha e^{-i\phi/\Lambda}\widetilde\chi+\mathrm{h.c.}$
in the inflaton fluctuation $\xi$. These terms
connect an inflaton fluctuation $\xi$ to a heavy-field fluctuation
$\widetilde\sigma$ or $\widetilde\sigma^\dagger$. Both mixing terms
are treated as perturbative insertions using the free modes of
section~\ref{sec:background-modes}.

The cubic interactions involving $\widetilde\sigma$ are
\begin{equation}
\begin{aligned}
\mathcal L_3={}&
\left\{\frac{e^{-i\lambda t}}{\Lambda^2}
\left[(1-c)\chi_0^*(\partial\xi)^2-\frac{\alpha}{2}\xi^2\right]
\widetilde\sigma+\mathrm{h.c.}\right\}
\\
&-\frac{2(1-c)\lambda}{\Lambda}\dot\xi\,
\widetilde\sigma^\dagger\widetilde\sigma.
\end{aligned}
\label{eq:cubic-interactions}
\end{equation}
Here $(\partial\xi)^2=-\dot\xi^2+a^{-2}(\nabla\xi)^2$.
In the first line of~\eqref{eq:cubic-interactions}, two inflaton
fluctuations $\xi$ couple to a single heavy-field fluctuation
$\widetilde\sigma$ or $\widetilde\sigma^\dagger$. These vertices
carry the phases $e^{\pm i\lambda t}$ inherited from the background
$\widetilde\chi_0$ and the $U(1)$-breaking term. This explicit
time dependence allows energy transfer at frequency $\lambda$
between the rolling inflaton background and the fluctuations,
providing an energy source for heavy-particle
production~\cite{BodasKumarSundrum:2021Scalar}. The second line
couples one inflaton fluctuation $\xi$ to the heavy-field bilinear
$\widetilde\sigma^\dagger\widetilde\sigma$ and has no explicit
oscillatory phase.

The quartic interactions involving $\widetilde\sigma$ are
\begin{equation}
\mathcal L_4=
\left(\frac{i\alpha}{3!\Lambda^3}e^{-i\lambda t}
\xi^3\widetilde\sigma+\mathrm{h.c.}\right)
+\frac{1-c}{\Lambda^2}(\partial\xi)^2
\widetilde\sigma^\dagger\widetilde\sigma.
\label{eq:quartic-interactions}
\end{equation}
The $\xi^3\widetilde\sigma$ term comes from expanding the factor
$e^{-i\xi/\Lambda}$ in the $U(1)$-breaking term to cubic order.
The $(\partial\xi)^2\widetilde\sigma^\dagger\widetilde\sigma$ term
comes from the derivative interaction.

Since $\chi_0\propto\alpha$, every vertex with a single heavy-field
fluctuation is linear in $\alpha$, while the vertices with two
heavy-field fluctuations are independent of $\alpha$. We calculate
the tree-level clock signals at order
$\alpha^2/\Lambda^4$, holding $\lambda$, $M_{\mathrm{eff}}$ and $c$ fixed.
We use the Schwinger--Keldysh (SK) formalism~\cite{Weinberg:2005vy}. The diagrammatic organization and the relevant momentum
limits are developed in section~\ref{sec:rotated}.

\section{Cosmological collider signals in the four-point function}
\label{sec:rotated}

Time-dependent interactions in the model in section~\ref{sec:model} can
generate oscillatory bispectrum signals without Boltzmann suppression
for $\lambda>\mu$~\cite{BodasKumarSundrum:2021Scalar}.
{The trispectrum admits a richer set of clock signals, distinguished by their dependence on different momentum ratios~\cite{Arkani-Hamed:2015bza,TongWangZhu:2022CuttingRule,QinXianyu:2023Helical}. We ask which of these signals can evade exponential suppression through the same mechanism.}

{To address this question, we consider two soft limits. In the collapsed limit, the internal momentum $k_s$ is soft compared with all four external momenta, $k_s\ll k_1,k_2,k_3,k_4$. In the external single-soft limit, the external momentum $k_4$ is soft compared with the other three, $k_4\ll k_1,k_2,k_3$. In both limits, we calculate the tree-level clock signals in the rotated variables to leading order in the soft momentum.}

We work in the regime $\lambda>\mu\gg1$ and $\lambda-\mu\gg1$.
The large mass justifies the adiabatic approximation, while $\lambda>\mu$
allows resonant production without exponential suppression.
The condition $\lambda-\mu\gg1$ ensures the validity of the
stationary-phase approximation.\footnote{We use the stationary-phase approximation to make the resonance mechanism transparent. Appendix~\ref{app:local-nonlocal-clock-signals} gives the leading local and nonlocal signals in the collapsed limit without this approximation.} We first introduce the four-point function and the diagrammatic rules,
then derive the local signal in the collapsed limit, and finally
analyze the external single-soft limit.

\subsection{Four-point function and diagrammatic rules}
\label{sec:four-point-rules}

We define the late-time connected four-point function of the inflaton
fluctuation $\xi$ by
\begin{equation}
T_\xi(\{\mathbf k_i\})
\equiv\lim_{\eta_f\to0^-}
\left\langle\xi_{\mathbf k_1}(\eta_f)\xi_{\mathbf k_2}(\eta_f)
\xi_{\mathbf k_3}(\eta_f)\xi_{\mathbf k_4}(\eta_f)\right\rangle'_{\!c},
\qquad\sum_{i=1}^4\mathbf k_i=0.
\label{eq:four-point-definition}
\end{equation}
The prime removes the factor $(2\pi)^3\delta^{(3)}(\sum_i\mathbf k_i)$,
and the subscript $c$ denotes the connected part. We calculate the tree-level contributions to its clock signals at order $\alpha^2/\Lambda^4$,
using the free modes and interactions specified in section~\ref{sec:model}.

We use the SK diagrammatic rules of
ref.~\cite{ChenWangXianyu:2017SK}. The forward and backward contour
branches are labelled by sans-serif indices
$\mathsf a,\mathsf b,\mathsf c,\ldots=+1,-1$, respectively.
For the redefined complex fluctuation $\widetilde\sigma$, we define
\begin{equation}
D_{\mathsf a\mathsf b}(k;\eta,\eta')
\equiv\left\langle T_C\,
\widetilde\sigma_{\mathsf a,\mathbf k}(\eta)
(\widetilde\sigma^\dagger)_{\mathsf b,-\mathbf k}(\eta')
\right\rangle'_0,
\label{eq:heavy-propagator}
\end{equation}
where $T_C$ denotes contour ordering and the subscript \(0\) indicates that the expectation value is taken
in the free Bunch--Davies vacuum. Since particles and antiparticles share the same mode function,
the charge-conjugate propagator is also given by
$D_{\mathsf{ab}}(k;\eta,\eta')$. The two Wightman functions are
\begin{equation}
D_>(k;\eta,\eta')=h_k(\eta)h_k^*(\eta'),
\qquad
D_<(k;\eta,\eta')=h_k^*(\eta)h_k(\eta').
\label{eq:wightman}
\end{equation}
The four SK propagators are
\begin{equation}
\begin{aligned}
D_{++}&=\theta(\eta-\eta')D_>+\theta(\eta'-\eta)D_<,
&\qquad D_{+-}&=D_<,\\
D_{--}&=\theta(\eta'-\eta)D_>+\theta(\eta-\eta')D_<,
& D_{-+}&=D_>.
\end{aligned}
\label{eq:contour-propagators}
\end{equation}
The two same-branch propagators are time ordered and anti-time ordered,
respectively; the opposite-branch propagators are Wightman functions.

The external inflaton legs connect an interaction vertex at time $\eta$
to the final observation slice. Their propagators are
\begin{equation}
K_+(k;\eta)=u_k(0)u_k^*(\eta),
\qquad
K_-(k;\eta)=u_k^*(0)u_k(\eta),
\label{eq:external-propagators}
\end{equation}
where the sign labels the vertex branch. The mode functions $u_k$ and
$h_k$ are those in~\eqref{eq:bd-mode-functions}.

For a vertex on branch $\mathsf a$, the interaction insertion is
\begin{equation}
i\mathsf a\int_{-\infty}^{0}d\eta\int d^3\mathbf x\,
 a^4(\eta)\,
\mathcal L_{\rm int}[\xi_{\mathsf a},\widetilde\sigma_{\mathsf a}],
\qquad
\mathcal L_{\rm int}=\mathcal L_{\rm mix}+\mathcal L_3+\mathcal L_4.
\label{eq:vertex-prescription}
\end{equation}
We impose the Bunch–Davies initial condition in the infinite past.
The spatial integral enforces momentum conservation at each vertex.

\begin{figure}[!htbp]
\centering
\input{figures/current/four_point_diagrams.tex}
\caption{Tree-level diagram classes for the clock signals considered here.
Solid lines represent the inflaton fluctuation $\xi$, dashed lines
represent the redefined complex fluctuation $\widetilde\sigma$, and
crosses denote quadratic mixing insertions. Dots denote cubic or quartic
vertices. Each panel shows a representative assignment of the external momenta. {We include the relevant permutations in the calculation.}}
\label{fig:four-point-diagrams}
\end{figure}
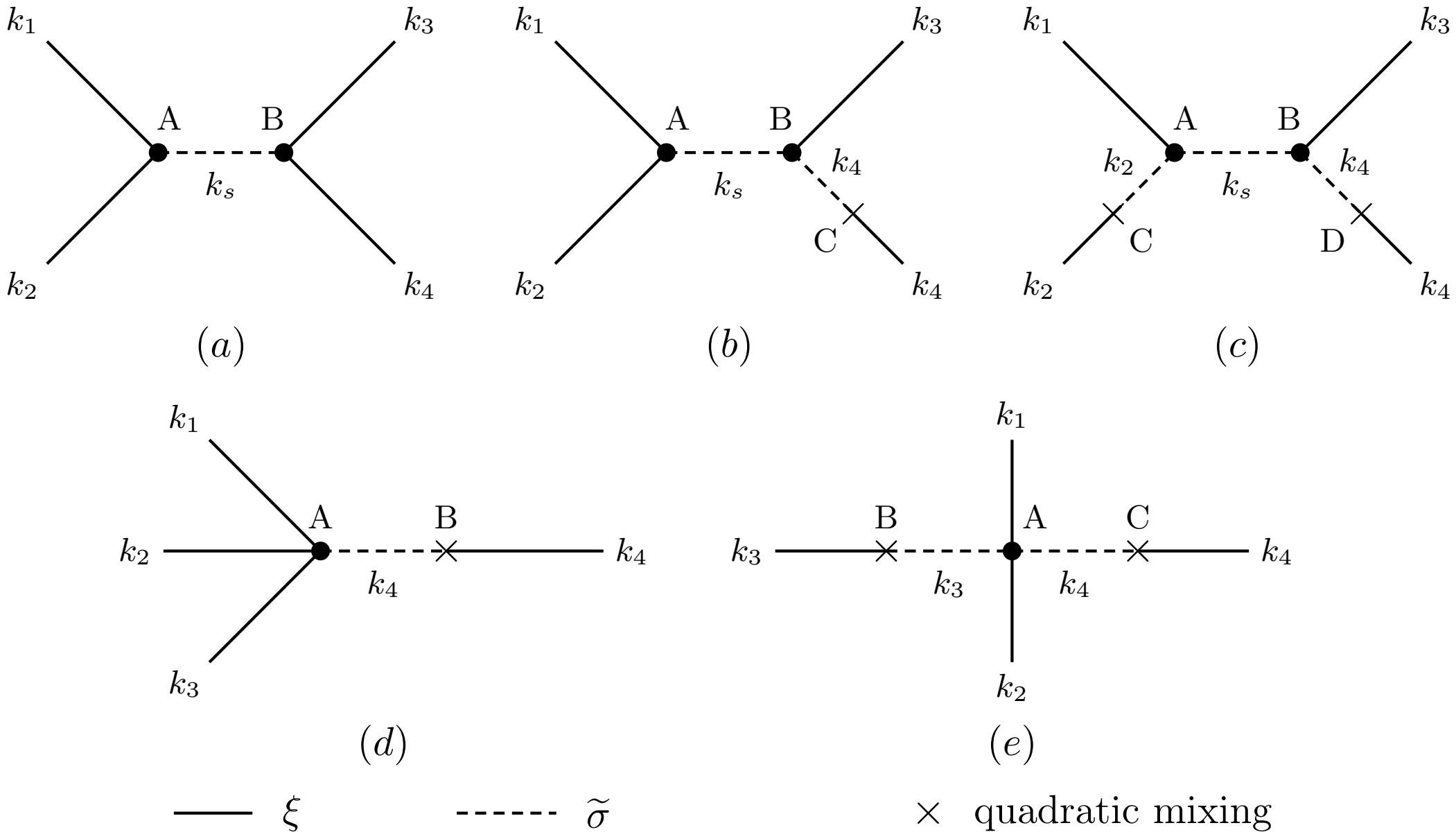

\paragraph*{Diagram organization.}
The interactions in section~\ref{sec:interaction-vertices} give the five
diagram classes in figure~\ref{fig:four-point-diagrams}.
In terms of field content, panel (a) connects a $\xi^2\widetilde\sigma$
vertex and a $\xi^2\widetilde\sigma^\dagger$ vertex through a heavy-field
propagator. In panel (b), one of these vertices is replaced by a
$\xi\widetilde\sigma^\dagger\widetilde\sigma$ vertex, with the additional
heavy-field leg connected to an external $\xi$ leg through quadratic
mixing. Applying this replacement at both vertices gives panel (c).
Panels (d) and (e) contain $\xi^3\widetilde\sigma$ (or its Hermitian
conjugate) and $\xi^2\widetilde\sigma^\dagger\widetilde\sigma$ quartic
vertices, respectively, with one and two quadratic mixing insertions.

Although these classes contain different numbers of vertices, all five
contribute at order $\alpha^2/\Lambda^4$. Each diagram contains exactly two
vertices linear in the heavy-field fluctuation, each supplying one factor
of $\alpha$; the remaining vertices are independent of $\alpha$.
The product of all vertex coefficients is proportional to $\Lambda^{-4}$. Diagrams with
mixing insertions must therefore be included alongside the direct
exchange in panel (a).\footnote{The same power counting applies to the bispectrum. Previous studies of the bispectrum in this model~\cite{Kumar:2026dih,BodasKumarSundrum:2021Scalar} considered only the two-vertex exchange topology. However, the three-vertex diagram in which two quadratic mixing insertions are joined by a $\dot{\xi}\,\widetilde{\sigma}^{\dagger}\widetilde{\sigma}$ vertex contributes at the same order, $\alpha^2/\Lambda^3$. We give the resulting squeezed-limit clock signal in appendix~\ref{app:bispectrum}.}

{A diagram with multiple heavy-field propagators can give rise to clock signals in different channels. We label each channel by the two groups of external legs on either side of the corresponding propagator. In each soft limit, we focus on the clock signals generated by the propagation of a heavy field carrying soft momentum. At leading order in the soft momentum, these signals exhibit periodic oscillations in the logarithms of momentum ratios.\footnote{In computing correlators, we also use $\simeq$ to denote equality up to terms that do not contribute to the clock signal under consideration.}}

{In the collapsed limit, we focus on the $12|34$ channel, which requires a heavy-field propagator carrying the soft momentum $k_s$ and thus receives contributions only from diagrams (a)--(c). In the external single-soft limit, we consider the $123|4$ channel. The clock signal in this channel comes only from diagrams (b)--(e), in which a heavy-field propagator can carry the soft momentum $k_4$.}

\subsection{Local clock signal in the collapsed limit}
\label{sec:local-clock}

We now study the clock signals generated by scalar exchange in the collapsed limit $k_s\ll k_i$. To leading order in $k_s/k_{12}$ and $k_s/k_{34}$, we have $k_1\simeq k_2\simeq k_{12}/2$ and $k_3\simeq k_4\simeq k_{34}/2$, while the two hard scales $k_{12}$ and $k_{34}$ can differ. In this limit, scalar exchange can produce two oscillatory structures. Local signals depend on the hard-scale ratio $R\equiv k_{34}/k_{12}$ and are analytic in $k_s$, while nonlocal signals are nonanalytic in $k_s$~\cite{TongWangZhu:2022CuttingRule,QinXianyu:2023Helical}.
As we will show, the nonlocal signal is exponentially suppressed
in the parameter regime considered below, so we focus on the local signal. We present the calculation in the
$12|34$ channel.

\subsubsection{Direct scalar exchange}
\label{sec:direct-scalar-exchange}

\begin{figure}[!htbp]
\centering
\input{figures/current/direct_interaction_assignments.tex}
\caption{The four combinations of cubic interactions for direct scalar
exchange in the $12|34$ channel. The expressions beside the vertices specify the interaction
structures, with coefficients and oscillatory phases given
in~\eqref{eq:direct-cubic-interactions}. Note that the arrows point from
$\widetilde\sigma$ to $\widetilde\sigma^\dagger$, indicating the heavy-field
orientation rather than momentum flow. The reversed orientation is obtained
by replacing the interaction at each vertex with its Hermitian conjugate,
while keeping the external-leg attachments fixed. For the external momentum
assignment shown, each panel represents the sum
over all SK branch assignments and both heavy-field orientations,
although only one orientation is displayed.}
\label{fig:direct-interaction-assignments}
\end{figure}
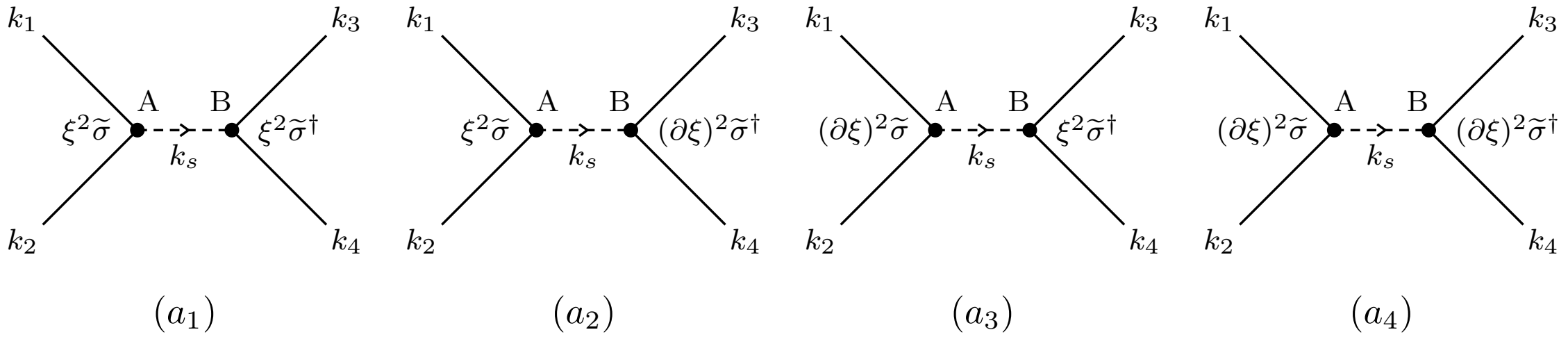

We begin with the simplest case, direct scalar exchange.
The two vertices in panel (a) come from the cubic interactions
in~\eqref{eq:cubic-interactions}, namely
\begin{equation}
\frac{e^{-i\lambda t}}{\Lambda^2}
\left[(1-c)\chi_0^*(\partial\xi)^2-\frac{\alpha}{2}\xi^2\right]
\widetilde\sigma+\mathrm{h.c.}
\label{eq:direct-cubic-interactions}
\end{equation}
For a fixed heavy-field orientation, these two interactions give four
possible combinations at the two vertices, shown as $(a_1)$--$(a_4)$ in
figure~\ref{fig:direct-interaction-assignments}. We illustrate the calculation
with the $\xi^2\widetilde\sigma$ and $\xi^2\widetilde\sigma^\dagger$
interactions in $(a_1)$, and include the derivative interactions at the end
of this subsection.

The contribution of diagram $(a_1)$ in the $12|34$ channel is\footnote{For individual diagram contributions, we suppress the field subscript $\xi$ in $T_\xi$. We retain it on the summed result in each momentum channel.}
\begin{equation}
\begin{aligned}
T_{(a_1)}^{12|34}
=&-\frac{\alpha^2}{\Lambda^4}
\sum_{\mathsf a,\mathsf b=\pm1}\mathsf a\mathsf b
\int_{-\infty}^{0}d\eta_1\,d\eta_2\,
a^4(\eta_1)a^4(\eta_2)
\left[\left(\frac{\eta_1}{\eta_2}\right)^{i\lambda}+\left(\frac{\eta_1}{\eta_2}\right)^{-i\lambda}\right]\\
&\times D_{\mathsf a\mathsf b}(k_s;\eta_1,\eta_2)
K_{\mathsf a}(k_1;\eta_1)K_{\mathsf a}(k_2;\eta_1)
K_{\mathsf b}(k_3;\eta_2)K_{\mathsf b}(k_4;\eta_2),
\end{aligned}
\label{eq:direct-exchange-sk}
\end{equation}
where the two phase factors correspond to the two heavy-field
orientations. The same $D_{\mathsf a\mathsf b}$ applies to both orientations,
since the particle and antiparticle modes coincide.

In the momentum region of interest,
$k_{12}/k_s,k_{34}/k_s\gg\max\{1,(\lambda+\mu)/\sqrt{\mu}\}$,
the clock signal is dominated by contributions from the late-time regime of the heavy mode.\footnote{This
collapsed hierarchy ensures that phase corrections remain
small, allowing the signal to take the simple logarithmic oscillatory
form used below.}
Expanding the heavy-field mode function $h_{k_s}$
in~\eqref{eq:bd-mode-functions} in this region gives
\begin{equation}
h_{k_s}(\eta)\simeq\frac{e^{-i\pi/4}}{2\sqrt\pi}(-\eta)^{3/2}\Big[
e^{\pi\mu/2}\Gamma(-i\mu)
\left(-\frac{k_s\eta}{2}\right)^{i\mu}
+e^{-\pi\mu/2}\Gamma(i\mu)
\left(-\frac{k_s\eta}{2}\right)^{-i\mu}\Big].
\label{eq:heavy-mode-late-time}
\end{equation}
Using~\eqref{eq:heavy-mode-late-time}, we separate the late-time Wightman
propagator $D_{+-}=h_{k_s}^*(\eta_1)h_{k_s}(\eta_2)$ into local and
nonlocal parts~\cite{TongWangZhu:2022CuttingRule,EmaMukaida:2024CuttingRule},
$D_{+-}=D_{+-}^{\mathrm{loc}}+D_{+-}^{\mathrm{nonloc}}$, with
\begin{equation}
\begin{aligned}
D_{+-}^{\mathrm{loc}}&\simeq
\frac{(\eta_1\eta_2)^{3/2}}{2\mu(1-e^{-2\pi\mu})}
\left[\left(\frac{\eta_2}{\eta_1}\right)^{i\mu}
+e^{-2\pi\mu}\left(\frac{\eta_1}{\eta_2}\right)^{i\mu}\right],\\
D_{+-}^{\mathrm{nonloc}}&\simeq
\frac{(\eta_1\eta_2)^{3/2}e^{-\pi\mu}}{2\mu(1-e^{-2\pi\mu})}
\left[\frac{\Gamma(-i\mu)}{\Gamma(i\mu)}
\left(\frac{k_s^2\eta_1\eta_2}{4}\right)^{i\mu}
+\mathrm{c.c.}\right].
\end{aligned}
\label{eq:heavy-propagator-local-nonlocal}
\end{equation}
The local part is independent of $k_s$ at this order, whereas the nonlocal
part contains the nonanalytic powers $k_s^{\pm2i\mu}$.
The cross terms between the two late-time branches of the mode function generate the nonlocal
signal and carry an $e^{-\pi\mu}$ suppression. In the parameter regime of interest, the time integrals do not compensate
this exponential suppression.\footnote{The oscillatory couplings provide a fixed driving frequency $\lambda$.
As cosmic expansion redshifts the physical momenta, the energy-matching
conditions are satisfied only transiently for a given set of comoving
momenta.
These resonances yield algebraic prefactors rather than an
exponential enhancement that could compensate the suppression inherited
from the mode functions.}
Appendix~\ref{app:local-nonlocal-clock-signals} confirms this suppression by including both late-time branches and summing the SK contributions. We therefore focus on the
unsuppressed local signal and retain only the first term
in~\eqref{eq:heavy-mode-late-time}.

As an example, we evaluate the $(+,-)$ contribution with the heavy-field orientation
shown in diagram $(a_1)$, taking $\xi^2\widetilde\sigma$ at $\eta_1$ and
$\xi^2\widetilde\sigma^\dagger$ at $\eta_2$.
We denote this contribution by $T_{(a_1),+-}^{12|34,\rightarrow}$,
where the arrow specifies the displayed heavy-field orientation in figure~\ref{fig:direct-interaction-assignments}, and $\leftarrow$ denotes
its reverse.
Substituting the mode functions and defining $x_1=-k_{12}\eta_1$ and
$x_2=-k_{34}\eta_2$, we obtain
\begin{equation}
\begin{aligned}
T_{(a_1),+-}^{12|34,\rightarrow}\simeq{}&
\frac{\alpha^2(k_{12}k_{34})^{3/2}R^{i(\lambda-\mu)}}
{32\mu\Lambda^4\prod_{i=1}^4 k_i^3}
\int_0^\infty dx_1\,dx_2\,
\frac{(1+ix_1-x_1^2/4)(1-ix_2-x_2^2/4)}{(x_1x_2)^{5/2}}\\
&\times\exp\!\left\{i\left[
(\lambda-\mu)\ln\frac{x_1}{x_2}-x_1+x_2
\right]\right\}.
\end{aligned}
\label{eq:direct-nonderivative-integral}
\end{equation}
These integrals exhibit late-time divergences at $x_1=0$ and $x_2=0$,
which cancel upon summing all contributions at the same perturbative
order.\footnote{This cancellation follows from the inflaton shift symmetry
of the interaction sector, as discussed in
ref.~\cite{BodasKumarSundrum:2021Scalar}. In terms of the original field
variable $\chi$, the inflaton couples to the heavy field only through
derivatives. As we will show in section~\ref{sec:original}, the corresponding
time integrals are convergent at late times diagram by diagram, making
the absence of late-time divergences manifest.} We therefore focus on the finite contributions.

We evaluate~\eqref{eq:direct-nonderivative-integral} using the
stationary-phase approximation~\cite{Chen:2015lza}.
The phase is stationary at
\begin{equation}
 x_{1*}=x_{2*}=\lambda-\mu.
\label{eq:direct-nonderivative-saddles}
\end{equation}
The stationary points lie on the positive real integration axes,
indicating resonant on-shell particle
production~\cite{BodasKumarSundrum:2021Scalar}. The rolling inflaton
background supplies energy $\lambda$ at each vertex through the
oscillatory coupling. At these stationary points, the heavy mode lies in its late-time
regime, with energy approximately $\mu$, while the inflaton pair carries
the remaining energy $\lambda-\mu$.
Since $x_{1*}=x_{2*}=\lambda-\mu\gg1$, the two polynomial factors from the
external inflaton propagators in~\eqref{eq:direct-nonderivative-integral}
can be approximated by $-x_1^2/4$ and $-x_2^2/4$, respectively.
Evaluating the integrals around these stationary points gives
\begin{equation}
T_{(a_1),+-}^{12|34,\rightarrow}\simeq
\frac{\pi\alpha^2}{256\mu\Lambda^4}
\frac{(k_{12}k_{34})^{3/2}}{\prod_{i=1}^4 k_i^3}
R^{i(\lambda-\mu)}.
\label{eq:direct-nonderivative-saddle-result}
\end{equation}
This contribution has no exponential suppression. Reversing the heavy-field
orientation and taking the $(-,+)$ branches gives its complex conjugate,
$T_{(a_1),-+}^{12|34,\leftarrow}=\bigl(T_{(a_1),+-}^{12|34,\rightarrow}\bigr)^*$.
In these two contributions, the oscillatory couplings supply energy at
both vertices, allowing both production conditions to be satisfied.

The remaining combinations of contour branches and heavy-field
orientations do not admit positive real stationary points at both vertices.
Reversing the heavy-field orientation while keeping the contour branches
fixed changes energy injection into extraction at both vertices, so
neither production condition can be satisfied. When both vertices lie
on the same contour branch, energy injection at a resonant production
vertex is accompanied by energy extraction at the decay
vertex~\cite{BodasKumarSundrum:2021Scalar}. For example, the stationary-phase conditions for the $(+,+)$
contribution with $\eta_1<\eta_2$ are
\begin{equation}
\lambda=\frac{k_{12}}{a(\eta_1)}+\mu,\qquad
\mu=\frac{k_{34}}{a(\eta_2)}+\lambda,
\label{eq:same-branch-energy-matching}
\end{equation}
where the second condition cannot be satisfied for $\lambda>\mu$: the
heavy-particle energy is smaller than the energy returned to the
background, even before accounting for the inflaton pair. These other
clock contributions are exponentially suppressed in the parameter regime
of interest; their explicit expressions will be presented in
appendix~\ref{app:local-nonlocal-clock-signals}.

Summing over the contour branches and both heavy-field orientations,
we obtain the leading clock signal from direct exchange between the $\xi^2\widetilde\sigma$ and $\xi^2\widetilde\sigma^\dagger$ vertices:
\begin{equation}
T_{(a_1)}^{12|34}
\simeq\frac{\pi\alpha^2}{128\mu\Lambda^4}
\frac{(k_{12}k_{34})^{3/2}}{\prod_{i=1}^4 k_i^3}
\cos\!\big[(\lambda-\mu)\ln R\big].
\label{eq:direct-nonderivative-clock-result}
\end{equation}
The oscillation frequency with respect to $\ln R$ is $\lambda-\mu$, equal to the total physical energy of the inflaton pair at each stationary point.

The remaining diagrams $(a_2)$--$(a_4)$ follow from $(a_1)$ by applying
the replacement $\xi^2\widetilde\sigma\to(\partial\xi)^2\widetilde\sigma$ at one or both vertices, with the coefficients
given in~\eqref{eq:direct-cubic-interactions}. These replacements leave
the oscillatory phases, and hence the stationary points, unchanged.
Evaluating the derivative factors at these points gives
\begin{equation}
T_{(a_2)}^{12|34}
\simeq T_{(a_3)}^{12|34}
\simeq\mathcal C_{(\partial\xi)^2}\,
T_{(a_1)}^{12|34},
\qquad
T_{(a_4)}^{12|34}
\simeq\mathcal C_{(\partial\xi)^2}^{\,2}\,
T_{(a_1)}^{12|34},
\label{eq:direct-derivative-ratio}
\end{equation}
where the relative coefficients are obtained by normalizing the leading
resonant vertex integrals to that
of the $\xi^2\widetilde\sigma$ interaction:
\begin{equation}
\mathcal C_{\xi^2}\equiv1,
\qquad
\mathcal C_{(\partial\xi)^2}\simeq
(1-c)\frac{\lambda-\mu}{\lambda+\mu}.
\label{eq:direct-vertex-coefficients}
\end{equation}

Summing the contributions from $(a_1)$--$(a_4)$, we obtain the complete
leading local clock signal from direct scalar exchange in the $12|34$ channel,
\begin{equation}
T_{(a)}^{12|34}
\simeq
\bigl[\mathcal C_{\xi^2}+\mathcal C_{(\partial\xi)^2}\bigr]^2
T_{(a_1)}^{12|34}.
\label{eq:direct-local-clock-result}
\end{equation}

\subsubsection{Scalar exchange with quadratic mixing}
\label{sec:scalar-exchange-mixing}

We next consider diagram classes (b) and (c), which contain one and two
quadratic mixing insertions, respectively.
Our strategy is to reduce the local clock contributions of diagrams (b) and
(c) in the collapsed limit to the same integral form as the direct scalar
exchange considered in section~\ref{sec:direct-scalar-exchange}~\cite{Ma:2026gdh}.

\begin{figure}[!htbp]
\centering
\input{figures/current/mixing_interaction_assignments.tex}
\caption{The four combinations of the cubic interaction at $\mathrm{A}$
and the quadratic mixing at $\mathrm{C}$ for diagram class (b) in the
$12|34$ channel. The expressions beside the vertices specify the interaction
structures, with coefficients and oscillatory phases given in
section~\ref{sec:interaction-vertices}. The arrows indicate the
heavy-field orientation rather than momentum flow. As in
figure~\ref{fig:direct-interaction-assignments}, each panel represents
the sum over all SK branch assignments and both heavy-field orientations.
In addition, we sum over the four placements of the mixing insertion on
the external legs, although only the configuration with the insertion
attached to the $k_4$ leg is shown.}
\label{fig:mixing-interaction-assignments}
\end{figure}
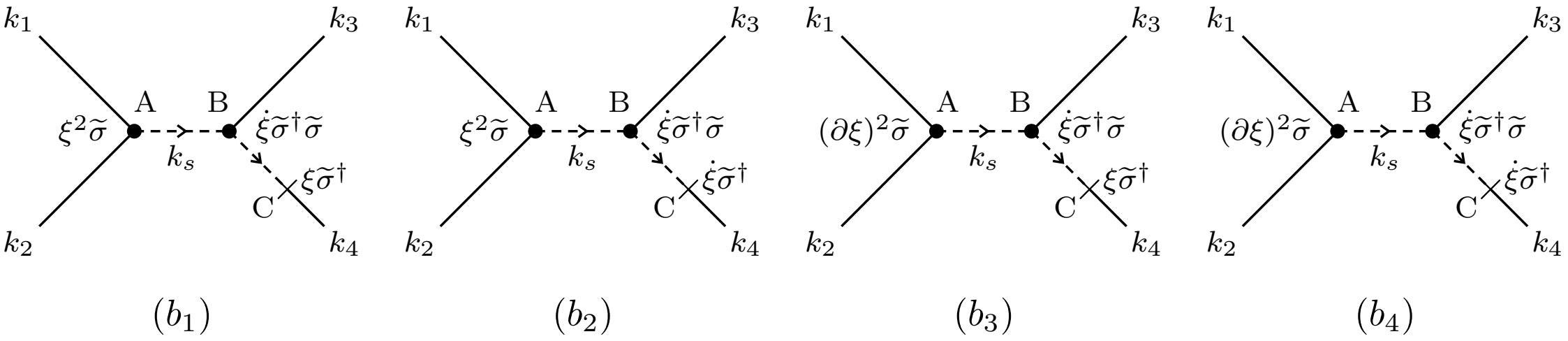

For diagram class (b), the cubic vertex $\mathrm{A}$ and the mixing insertion
$\mathrm{C}$ in figure~\ref{fig:mixing-interaction-assignments} each admit
two interactions, giving the four combinations $(b_1)$--$(b_4)$.
All four diagrams contain the same cubic interaction at vertex $\mathrm{B}$,
\begin{equation}
-\frac{2(1-c)\lambda}{\Lambda}\dot\xi\,
\widetilde\sigma^\dagger\widetilde\sigma,
\label{eq:mixing-neutral-cubic}
\end{equation}
whose coupling coefficient has no oscillatory time dependence.

We illustrate the calculation with diagram $(b_1)$, taking
\begin{equation}
-\frac{\alpha}{2\Lambda^2}(-\eta)^{i\lambda}\xi^2\widetilde\sigma
\qquad\text{and}\qquad
\frac{i\alpha}{\Lambda}(-\eta)^{-i\lambda}\xi\widetilde\sigma^\dagger
\label{eq:mixing-example-interactions}
\end{equation}
at vertices $\mathrm{A}$ and $\mathrm{C}$, respectively.
To extract the unsuppressed local clock signal, we follow the analysis in
section~\ref{sec:direct-scalar-exchange} and take vertex $\mathrm{A}$ on
branch $+$ at $\eta_1$ and vertex $\mathrm{B}$ on branch $-$ at $\eta_2$, with the
heavy-field orientation shown in figure~\ref{fig:mixing-interaction-assignments}.
Summing over the SK branch of the mixing insertion at vertex $\mathrm{C}$,
we obtain
\begin{equation}
\begin{aligned}
T_{(b_1),+-}^{12|34,\rightarrow}={}&
\frac{2(1-c)\lambda\alpha}{\Lambda^3}
\int d\eta_1\,d\eta_2\,a^4(\eta_1)a^3(\eta_2)(-\eta_1)^{i\lambda}
D_{+-}(k_s;\eta_1,\eta_2)\\
&\times K_+(k_1;\eta_1)K_+(k_2;\eta_1)
K_-'(k_3;\eta_2)\mathcal G_-^{\xi\widetilde\sigma^\dagger}(k_4;\eta_2),
\end{aligned}
\label{eq:single-mixing-selected-integral}
\end{equation}
where we have combined the heavy-field propagator and external inflaton
propagator attached to vertex $\mathrm{C}$ into the mixed
propagator~\cite{ChenWangXianyu:2017SK},
\begin{equation}
\mathcal G_{\mathsf b}^{\xi\widetilde\sigma^\dagger}(k;\eta)
=-\frac{\alpha}{\Lambda}\sum_{\mathsf c=\pm1}\mathsf c
\int_{-\infty}^{0}d\eta'\,a^4(\eta')(-\eta')^{-i\lambda}
D_{\mathsf b\mathsf c}(k;\eta,\eta')K_{\mathsf c}(k;\eta').
\label{eq:mixed-propagator-definition}
\end{equation}
Here, the indices $\mathsf a$, $\mathsf b$, and $\mathsf c$ label the SK branches
of vertices $\mathrm{A}$, $\mathrm{B}$, and $\mathrm{C}$, respectively.
The mixed propagator retains the index $\mathsf b$ at $\mathrm{B}$, while
summing over $\mathsf c$ at $\mathrm{C}$. Its superscript specifies
the mixing interaction, with coupling coefficients omitted. For the conjugate
mixing interaction $\xi\widetilde\sigma$, the corresponding mixed propagator is
$\mathcal G_{\mathsf b}^{\xi\widetilde\sigma}
=(\mathcal G_{-\mathsf b}^{\xi\widetilde\sigma^\dagger})^*$.

In the collapsed limit, the heavy-field propagator connecting the two
cubic vertices carries soft momentum $k_s$. Following
section~\ref{sec:direct-scalar-exchange}, we retain the unsuppressed
late-time branch of the mode function and write
\[
D_{+-}(k_s;\eta_1,\eta_2)\simeq\frac{s^*(\eta_1)s(\eta_2)}{2\mu},
\qquad
s(\eta)\equiv(-\eta)^{3/2+i\mu}.
\]
The heavy-field propagator within the mixed
propagator~\eqref{eq:mixed-propagator-definition}, however, carries a hard
external momentum, and we retain its full mode function.

The mixed propagator defined in~\eqref{eq:mixed-propagator-definition}
satisfies the inhomogeneous EOM
\begin{equation}
\mathcal O_{k_4,\eta_2}\mathcal G_{\mathsf b}^{\xi\widetilde\sigma^\dagger}(k_4;\eta_2)
=\frac{i\alpha}{\Lambda}(-\eta_2)^{-i\lambda}K_{\mathsf b}(k_4;\eta_2),\quad
\mathcal O_{k,\eta}\equiv\eta^2\partial_\eta^2-2\eta\partial_\eta
+(k\eta)^2+M_{\mathrm{eff}}^2.
\label{eq:mixed-propagator-eom}
\end{equation}
Using the free EOMs for $s(\eta_2)$ and
$K_{\mathsf b}(k_3;\eta_2)$, we find
\begin{equation}
\begin{aligned}
\mathcal O_{k_4,\eta_2}\!\left[s(\eta_2)K_{\mathsf b}(k_3;\eta_2)\right]
\simeq{}&(3+2i\mu)\eta_2s(\eta_2)K_{\mathsf b}'(k_3;\eta_2),
\end{aligned}
\label{eq:mixed-product-identity}
\end{equation}
where we use $k_3\simeq k_4$ at leading order in the collapsed
limit. Using~\eqref{eq:mixed-product-identity}, followed by integration by parts (IBP) and~\eqref{eq:mixed-propagator-eom}, we rewrite the $\eta_2$ integral
in~\eqref{eq:single-mixing-selected-integral} as
\begin{equation}
\begin{aligned}
&\int_{\eta_i}^{\eta_f}d\eta_2\,a^3(\eta_2)s(\eta_2)K_{\mathsf b}'(k_3;\eta_2)
\mathcal G_{\mathsf b}^{\xi\widetilde\sigma^\dagger}(k_4;\eta_2)\\
&\quad\simeq-\frac{1}{3+2i\mu}
\int_{\eta_i}^{\eta_f}d\eta_2\,a^4(\eta_2)
\mathcal G_{\mathsf b}^{\xi\widetilde\sigma^\dagger}(k_4;\eta_2)
\mathcal O_{k_4,\eta_2}\!\left[s(\eta_2)K_{\mathsf b}(k_3;\eta_2)\right]\\
&\quad=-\frac{i\alpha}{\Lambda(3+2i\mu)}
\int_{\eta_i}^{\eta_f}d\eta_2\,a^4(\eta_2)s(\eta_2)(-\eta_2)^{-i\lambda}
K_{\mathsf b}(k_3;\eta_2)K_{\mathsf b}(k_4;\eta_2)
+\mathcal B_{(b_1)},
\end{aligned}
\label{eq:mixed-green-reduction}
\end{equation}
where $\mathcal B_{(b_1)}$ denotes the boundary term generated by IBP,
which does not contribute to the clock signal considered here after summing
over the SK branches.\footnote{The past boundary vanishes by the BD
$i\epsilon$ prescription. The late-time boundary terms leave no oscillatory
dependence on $\ln R$ when the SK sum is performed before taking
$\eta_f\to0^-$.}

Substituting the bulk term of~\eqref{eq:mixed-green-reduction}
into~\eqref{eq:single-mixing-selected-integral}, we recover the time integrals
of the direct-exchange contribution
$T_{(a_1),+-}^{12|34,\rightarrow}$.
For $\mu\gg1$, we therefore obtain
\begin{equation}
T_{(b_1),+-}^{12|34,\rightarrow}
\simeq-\frac{(1-c)\lambda}{\mu}\,
T_{(a_1),+-}^{12|34,\rightarrow}
\simeq-\frac{\pi(1-c)\lambda\alpha^2}{256\mu^2\Lambda^4}
\frac{(k_{12}k_{34})^{3/2}}{\prod_{i=1}^{4}k_i^3}
R^{i(\lambda-\mu)}.
\label{eq:single-mixing-selected-clock-result}
\end{equation}
Summing over the SK branches, both heavy-field orientations, and all
placements of the mixing insertion,\footnote{
$\mathcal M_\xi$ includes the two placements related by $k_3\leftrightarrow k_4$, and the prefactor $2$ in $2\mathcal C_{\xi^2}\mathcal M_\xi$
accounts for the pair interchange $12\leftrightarrow34$.
The same convention applies to $\mathcal M_{\dot\xi}$.}
we obtain the complete leading clock contribution of $(b_1)$ in the $12|34$ channel,
\begin{equation}
T_{(b_1)}^{12|34}
\simeq2\mathcal C_{\xi^2}\mathcal M_\xi\,
T_{(a_1)}^{12|34},
\qquad
\mathcal M_\xi\simeq-\frac{2(1-c)\lambda}{\mu},
\label{eq:single-mixing-nonderivative-clock-result}
\end{equation}
where $\mathcal M_\xi$ is the ratio of the contribution from the reduced integral at vertex B
to that of the direct $\xi^2\widetilde\sigma^\dagger$ coupling.

For diagram $(b_2)$, replacing $\xi\widetilde\sigma^\dagger$ with
$\dot\xi\widetilde\sigma^\dagger$ and applying the same reduction with
one additional IBP\footnote{
After the reduction, summing the two mixing placements $k_3\leftrightarrow k_4$ gives
\[
K_{\mathsf b}(k_3;\eta_2)K_{\mathsf b}'(k_4;\eta_2)
+K_{\mathsf b}'(k_3;\eta_2)K_{\mathsf b}(k_4;\eta_2)
=\partial_{\eta_2}\!\left[
K_{\mathsf b}(k_3;\eta_2)K_{\mathsf b}(k_4;\eta_2)
\right].
\]
An additional IBP then moves this time derivative onto
$a^3(\eta_2)s(\eta_2)(-\eta_2)^{-i\lambda}$, recovering the same integral
form as for $(b_1)$ up to an overall coefficient, with boundary terms treated as above.
}
gives
\begin{equation}
T_{(b_2)}^{12|34}
\simeq2\mathcal C_{\xi^2}\mathcal M_{\dot\xi}\,
T_{(a_1)}^{12|34},
\qquad
\mathcal M_{\dot\xi}\simeq
\frac{2(1-c)^2\lambda^2}{\mu(\lambda+\mu)}.
\label{eq:mixed-derivative-ratio}
\end{equation}

Diagrams $(b_3)$ and $(b_4)$ follow from $(b_1)$ and $(b_2)$,
respectively, by replacing $\xi^2\widetilde\sigma$ with
$(\partial\xi)^2\widetilde\sigma$ at vertex $\mathrm A$.
This replaces $\mathcal C_{\xi^2}$ with
$\mathcal C_{(\partial\xi)^2}$, giving
\begin{equation}
T_{(b_3)}^{12|34}
\simeq
2\mathcal C_{(\partial\xi)^2}\mathcal M_\xi\,
T_{(a_1)}^{12|34},
\qquad
T_{(b_4)}^{12|34}
\simeq
2\mathcal C_{(\partial\xi)^2}\mathcal M_{\dot\xi}\,
T_{(a_1)}^{12|34}.
\label{eq:single-mixing-other-clock-results}
\end{equation}
Summing the contributions from $(b_1)$--$(b_4)$, we obtain the complete
leading local clock signal from scalar exchange with one quadratic mixing
insertion in the $12|34$ channel,
\begin{equation}
T_{(b)}^{12|34}
\simeq
2\bigl[\mathcal C_{\xi^2}+\mathcal C_{(\partial\xi)^2}\bigr]
\bigl[\mathcal M_\xi+\mathcal M_{\dot\xi}\bigr]
T_{(a_1)}^{12|34}.
\label{eq:single-mixing-local-clock-result}
\end{equation}

For diagram class (c), both cubic vertices carry the
$\dot\xi\widetilde\sigma^\dagger\widetilde\sigma$ interaction
in~\eqref{eq:mixing-neutral-cubic}, and each is connected to
one quadratic mixing insertion.
Applying the reduction~\eqref{eq:mixed-green-reduction}
and its conjugate to the two vertex integrals gives the
relative coefficient $\mathcal M_\xi$ or $\mathcal M_{\dot\xi}$
for each external pair.
Thus the complete leading local clock signal from diagram class (c) in the $12|34$ channel is
\begin{equation}
T_{(c)}^{12|34}
\simeq
\bigl[\mathcal M_\xi+\mathcal M_{\dot\xi}\bigr]^2
T_{(a_1)}^{12|34}.
\label{eq:double-mixing-local-clock-result}
\end{equation}

Combining the contributions from diagram classes (a), (b), and (c),
we obtain the total leading local clock signal in the $12|34$ channel,
\begin{equation}
\begin{aligned}
T_\xi^{12|34}
&\simeq
\left[
\mathcal C_{\xi^2}
+\mathcal C_{(\partial\xi)^2}
+\mathcal M_\xi
+\mathcal M_{\dot\xi}
\right]^2
T_{(a_1)}^{12|34}
\\
&\simeq
\frac{\pi c^2\alpha^2}{128\mu\Lambda^4}
\frac{(k_{12}k_{34})^{3/2}}{\prod_{i=1}^4 k_i^3}
\left[1-\frac{2(1-c)\lambda^2}{\mu(\lambda+\mu)}\right]^2
\cos\!\big[(\lambda-\mu)\ln R\big].
\end{aligned}
\label{eq:collapsed-total-clock}
\end{equation}

Two special choices of $c$ help clarify the coupling dependence of the signal. At $c=1$, the chemical potential leaves the effective mass unchanged, $M_{\mathrm{eff}}=M$. The derivative interaction $(\partial\phi)^2|\widetilde\chi|^2$ in~\eqref{eq:rotated-lagrangian} then vanishes, eliminating the $(\partial\xi)^2\widetilde\sigma$ vertex and the cubic vertices with two heavy fields. The $\xi^2\widetilde\sigma$ vertex survives through the $U(1)$-breaking term. Consequently, diagram classes $(b)$ and $(c)$ vanish, while class $(a)$ reduces to diagram $(a_1)$.

At $c=0$, the dimension-six operator $(\partial\phi)^2|\chi|^2$ is absent from the original Lagrangian. The remaining dimension-five current coupling gives $M_{\mathrm{eff}}^2=M^2+\lambda^2$. In the rotated variables, both the derivative interaction $(\partial\phi)^2|\widetilde\chi|^2$ and the oscillatory term $e^{-i\phi/\Lambda}\widetilde\chi+\mathrm{h.c.}$ contribute to the diagrams above. At this point, the contributions from the three diagram classes satisfy
\begin{equation}
T_{(b)}^{12|34}\simeq-2T_{(a)}^{12|34},
\qquad
T_{(c)}^{12|34}\simeq T_{(a)}^{12|34}.
\label{eq:collapsed-c0-cancellation}
\end{equation}
Their sum therefore vanishes, as reflected in the overall factor $c^2$ in the leading local clock signal.\footnote{Section~4.3 of ref.~\cite{BodasKumarSundrum:2021Scalar} discusses the exponential suppression of the bispectrum signal at $c=0$. In this limit, however, the tree-level clock signal vanishes altogether, just as in the trispectrum (see appendix~\ref{app:bispectrum}).} We return to this cancellation in section~\ref{sec:original}, where its origin becomes transparent in the original field variables.

\subsection{Oscillatory signal in the external single-soft limit}
\label{sec:single-soft}

We next consider the external single-soft limit $k_4\ll k_1,k_2,k_3$, with the
three hard momenta of comparable magnitude. To leading order in $k_4$, the
three hard momenta form a closed triangle, which we take to be nondegenerate. We define
\begin{equation}
P\equiv\frac{k_{123}}{k_4},\qquad
r_j\equiv\frac{k_j}{k_{123}}\quad(j=1,2,3),
\label{eq:single-soft-momenta}
\end{equation}
where the ratios $r_j$ specify the hard-triangle shape and remain fixed
as $P$ becomes large.

The relevant contributions come from diagram classes (b)--(e) in
figure~\ref{fig:four-point-diagrams}. We denote their oscillatory contributions
by $T_{(n)}^{123|4}$, where $n=b,c,d,e$, keeping $k_4$ as the soft
leg and summing the required hard-leg assignments within each class.

\paragraph{Diagram class (d).}
We begin with diagram class (d).
This class connects the $\xi^3\widetilde\sigma$ interaction at vertex A
to the soft external leg through the $\xi\widetilde\sigma^\dagger$ and
$\dot\xi\widetilde\sigma^\dagger$ mixing interactions at B, together
with their Hermitian conjugates. Its contribution is
\begin{equation}
\begin{aligned}
T_{(d)}^{123|4}
={}&-\frac{i\alpha}{\Lambda^4}
\sum_{\mathsf a,\mathsf b=\pm1}\mathsf a\mathsf b
\int_{-\infty}^{0}d\eta_1\,d\eta_2\,
a^4(\eta_1)a^4(\eta_2)
\left(\frac{\eta_1}{\eta_2}\right)^{i\lambda}
 D_{\mathsf a\mathsf b}(k_4;\eta_1,\eta_2)
\\
&\times\prod_{j=1}^{3}K_{\mathsf a}(k_j;\eta_1)
\left[
i\alpha K_{\mathsf b}(k_4;\eta_2)
-\frac{2(1-c)\lambda\chi_0}{a(\eta_2)}
K_{\mathsf b}'(k_4;\eta_2)
\right]
+\mathrm{c.c.},
\end{aligned}
\label{eq:single-soft-d-integral}
\end{equation}
where $\eta_1$ and $\eta_2$ are the conformal times at A and B,
respectively, and the prime denotes differentiation with respect
to $\eta_2$. The first term takes $\widetilde\sigma$ at A and
$\widetilde\sigma^\dagger$ at B; its complex conjugate supplies the
reversed heavy-field orientation after the SK branch sum.

For the heavy-field mode, we use the adiabatic form
\begin{equation}
h_{k_4}(\eta)\simeq
\frac{(-\eta)^{3/2}}{\sqrt{2\omega(x)}}
\exp\!\left[i\int^x\frac{\omega(y)}{y}\,dy\right],
\qquad
\omega(x)=\sqrt{x^2+\mu^2},
\label{eq:single-soft-adiabatic-mode}
\end{equation}
where $x=-k_4\eta$.
The stationary-point conditions at the quartic and mixing vertices are,
respectively,
\begin{equation}
\lambda=P x_{\mathrm h*}+\sqrt{x_{\mathrm h*}^{\,2}+\mu^2},
\qquad
\lambda=x_{\mathrm s*}+\sqrt{x_{\mathrm s*}^{\,2}+\mu^2}.
\label{eq:single-soft-stationary-conditions}
\end{equation}
Solving these equations and expanding $x_{\mathrm h*}$ to leading order in $1/P$, we obtain
\begin{equation}
x_{\mathrm h*}\simeq\frac{\lambda-\mu}{P},
\qquad
x_{\mathrm s*}=\frac{\lambda^2-\mu^2}{2\lambda}.
\label{eq:single-soft-stationary-points}
\end{equation}
In the momentum hierarchy of interest,
$P\gg\max\{1,(\lambda-\mu)/\sqrt{\mu}\}$, the stationary point at the
quartic vertex lies in the late-time regime of the heavy mode. At the mixing vertex, however, this need not be the case, so we retain the full adiabatic form there.

Evaluating the two vertex integrals at their stationary points gives
an oscillatory contribution without exponential suppression.
For this contribution, IBP relates the
$\dot\xi\widetilde\sigma^\dagger$ mixing integral to the
$\xi\widetilde\sigma^\dagger$ mixing integral, with a relative coefficient
$-(1-c)$ after including the couplings.
Their sum therefore supplies a factor of $c$.
We then sum this contribution over the SK branches and both heavy-field orientations to obtain
\begin{equation}
T_{(d)}^{123|4}\simeq
\frac{\pi c\alpha^2}{4\Lambda^4k_1^2k_2^2k_3^2k_4^3}
\sqrt{\frac{\lambda}{\mu}}\,
\frac{P^{-3/2}}{\lambda+\mu}
\cos\!\left[(\lambda-\mu)\ln P-\delta_0\right],
\label{eq:single-soft-d}
\end{equation}
where
\begin{equation}
\delta_0\equiv
\lambda\ln\frac{2\lambda}{\lambda+\mu}
+\mu\ln\frac{2\mu}{\lambda+\mu}.
\label{eq:single-soft-phase}
\end{equation}

\paragraph{Diagram class (b).}
We next consider diagram class (b) in figure~\ref{fig:four-point-diagrams}, with the soft leg $k_4$ attached to the mixing insertion $\xi\widetilde\sigma^\dagger$ and
$\dot\xi\widetilde\sigma^\dagger$ at vertex C. The cubic interactions at A are $\xi^2\widetilde\sigma$ and $(\partial\xi)^2\widetilde\sigma$, while B contains the $\dot\xi\widetilde\sigma^\dagger\widetilde\sigma$ interaction. The heavy-field propagator connecting vertices A and B carries hard momentum $k_s\simeq k_3$, whereas the one connecting B and C carries the soft momentum $k_4$.

Following the reduction in section~\ref{sec:scalar-exchange-mixing}, we use the EOM for the heavy-field propagator connecting cubic vertices A and B,\footnote{Diagrammatically, the EOM reduction in the collapsed limit collapses the heavy-field propagator between vertices B and C, merging these vertices and recovering the integral form
of diagram (a). In the single-soft limit, it instead collapses the
heavy-field propagator between the vertices A and B, merging
them and recovering the integral form of diagram (d).}
\begin{equation}
\mathcal O_{k_s,\eta_2}D_{\mathsf a\mathsf b}(k_s;\eta_1,\eta_2)
=-\frac{i\mathsf b}{a^4(\eta_2)}\delta_{\mathsf a\mathsf b}\,\delta(\eta_1-\eta_2),
\label{eq:single-soft-heavy-propagator-eom}
\end{equation}
where $\eta_1$ and $\eta_2$ are the conformal times at A and B, respectively.
In the reduction, the two delta functions in \eqref{eq:single-soft-heavy-propagator-eom} enforce $\mathsf a=\mathsf b$ and $\eta_1=\eta_2$. Contracting the hard line AB in diagram (b) thus yields the topology of diagram (d). To isolate the unsuppressed oscillatory contribution, we take C on the SK branch opposite to that of A and B, $\mathsf c=-\mathsf a$. 

Including both cubic interactions at A and both mixing interactions at C, and summing over the three hard-leg assignments gives
\begin{equation}
T_{(b)}^{123|4}\simeq
-\frac{(1-c)\lambda}{\mu}
\left[3+(1-c)\frac{\lambda-\mu}{\lambda+\mu}\right]
T_{(d)}^{123|4},
\label{eq:single-soft-b}
\end{equation}
where the two terms in brackets correspond to the $\xi^2\widetilde\sigma$ and $(\partial\xi)^2\widetilde\sigma$ interactions at vertex A, respectively. The EOM reduction merges vertices A and B while retaining the sum over the three choices of the hard external leg originally attached to vertex B. For the $\xi^2\widetilde\sigma$ interaction, these choices give equal contributions, yielding the factor of $3$. For the derivative interaction, the individual contributions depend on the hard-momentum configuration, but this additional shape dependence cancels in the sum, giving the second term.\footnote{For a fixed assignment, the additional momentum factor is $2(k_i k_j-\mathbf k_i\cdot\mathbf k_j)/k_{123}^2$, where $\mathbf k_i$ and $\mathbf k_j$ are the hard momenta attached to vertex A. Momentum conservation gives
\[
\sum_{1\leq i<j\leq3}
\frac{2(k_i k_j-\mathbf k_i\cdot\mathbf k_j)}{k_{123}^2}
=1-\frac{k_4^2}{k_{123}^2}
\simeq1
\]
in the single-soft limit.} 

\paragraph{Diagram class (e).}
We now turn to diagram class (e), where vertex A contains the
$(\partial\xi)^2\widetilde\sigma^\dagger\widetilde\sigma$ interaction,
while the mixing insertions at B and C are attached to the hard leg $k_3$
and the soft leg $k_4$, respectively, as shown in
figure~\ref{fig:four-point-diagrams}. Each mixing insertion admits both
$\xi\widetilde\sigma$ and $\dot\xi\widetilde\sigma$ interactions, or their
Hermitian conjugates. 

We illustrate the calculation with the $\xi\widetilde\sigma$
interaction at B and the $\xi\widetilde\sigma^\dagger$ interaction
at C. Using the EOMs and IBP, this contribution
can be reduced as
\begin{equation}
\begin{aligned}
&\int d\eta_1\,a^4(\eta_1)
\partial_\nu K_{\mathsf a}(k_1;\eta_1)
\partial^\nu K_{\mathsf a}(k_2;\eta_1)
\mathcal G_{\mathsf a}^{\xi\widetilde\sigma}(k_3;\eta_1)
\mathcal G_{\mathsf a}^{\xi\widetilde\sigma^\dagger}(k_4;\eta_1)
\\
\simeq\,\,&
\frac{i\alpha}{2\Lambda}
\int d\eta_1\,a^4(\eta_1)(-\eta_1)^{i\lambda}
\prod_{m=1}^{3}K_{\mathsf a}(k_m;\eta_1)
\mathcal G_{\mathsf a}^{\xi\widetilde\sigma^\dagger}(k_4;\eta_1)
\\
&-
\frac{3-2i\mu}{2}
\int d\eta_1\,a^3(\eta_1)
\partial_{\eta_1}\!\left[
K_{\mathsf a}(k_1;\eta_1)K_{\mathsf a}(k_2;\eta_1)
\right]
\mathcal G_{\mathsf a}^{\xi\widetilde\sigma}(k_3;\eta_1)
\mathcal G_{\mathsf a}^{\xi\widetilde\sigma^\dagger}(k_4;\eta_1)
+\mathcal B_{(e)},
\end{aligned}
\label{eq:single-soft-e-reduction}
\end{equation}
where $\mathcal B_{(e)}$ is the
boundary term generated by IBP, which does not contribute to the oscillatory signal considered in the single-soft limit.
The first term has the same integral form as diagram class (d). The reduction also leaves a second term containing both mixed propagators, which still involves three time integrations when their convolution definitions are substituted.

Including both mixing interactions at B and C, and summing over
the SK branches, both heavy-field orientations, and the three
choices of the hard external leg attached to B, we obtain the unsuppressed oscillatory contribution
\begin{equation}
T_{(e)}^{123|4}\simeq
(1-c)(\lambda-\mu)
\left[
\frac{1-c}{\lambda+\mu}
+c\sum_{j=1}^{3}
\frac{1-2r_j}{\lambda+\mu-2\lambda r_j}
\right]
T_{(d)}^{123|4},
\label{eq:single-soft-e}
\end{equation}
where the first term in brackets is independent of the
hard-triangle shape, while the second retains its dependence
on $r_j$ through the hard mixed-propagator integral.

\paragraph{Diagram class (c).}
Finally, we consider diagram class (c), where both cubic vertices A and B
contain the $\dot\xi\widetilde\sigma^\dagger\widetilde\sigma$ interaction.
In the configuration shown in figure~\ref{fig:four-point-diagrams},
the mixing insertions at C and D are attached to the hard leg $k_2$
and the soft leg $k_4$, respectively.

As in (b), applying the EOM and IBP to the heavy-field propagator
connecting A and B reduces the two cubic-vertex integrals to a single
integral. This integral retains both mixed propagators, together with
$K_{\mathsf a}'(k_1;\eta_1)K_{\mathsf a}(k_3;\eta_1)$, and can be evaluated
in the same manner as for (e). Including both mixing interactions at
C and D, and summing over the SK branches, both heavy-field orientations,
and the six assignments of the hard external legs gives
\begin{equation}
T_{(c)}^{123|4}\simeq
\frac{2(1-c)^2\lambda^2}{\mu}
\left[
\frac{2(1-c)}{\lambda+\mu}
+c\sum_{j=1}^{3}
\frac{1-r_j}{\lambda+\mu-2\lambda r_j}
\right]
T_{(d)}^{123|4}.
\label{eq:single-soft-c}
\end{equation}
Similar to (e), the coefficient multiplying $T_{(d)}^{123|4}$ in~\eqref{eq:single-soft-c}
contains a shape-independent term and a term depending on the
hard-triangle ratios $r_j$.

\paragraph{Total signal.}
Combining diagram classes (b)--(e) and using $\sum_{j=1}^3r_j=1$, the total oscillatory contribution in the external single-soft limit is
\begin{align}
T_\xi^{123|4}\simeq{}&
\frac{\pi c^2\alpha^2}{4\Lambda^4 k_1^2k_2^2k_3^2k_4^3}
\sqrt{\frac{\lambda}{\mu}}\,
\frac{P^{-3/2}}{\lambda+\mu}
\Bigg\{
\frac{2(1-c)\lambda(\lambda-\mu)}{\lambda+\mu}
\left[1-\frac{(1-c)\lambda^2}{\mu^2}\right]
\sum_{j=1}^{3}
\frac{r_j(1-2r_j)}{\lambda+\mu-2\lambda r_j}
\notag\\
&+\left[1-\frac{(1-c)\lambda}{\mu}\right]
\left[1-\frac{2(1-c)\lambda^2}{\mu(\lambda+\mu)}\right]
\Bigg\}
\cos\!\left[(\lambda-\mu)\ln P-\delta_0\right].
\label{eq:single-soft-total}
\end{align}
All four diagram classes oscillate at the same frequency $\lambda-\mu$ as the leading local signal in the collapsed limit~\eqref{eq:collapsed-total-clock}. In the external single-soft limit, however, the oscillation acquires a constant phase shift $-\delta_0$. The same phase shift appears in the leading squeezed bispectrum of appendix~\ref{app:bispectrum}.\footnote{Here we compare the leading terms in the two soft limits, evaluated in the stationary-phase approximation for $\mu\gg1$ and $\lambda-\mu\gg1$.}
For the equilateral configuration of the three hard momenta,
$k_1=k_2=k_3\equiv k$, the ratios become $r_j=1/3$ and the result simplifies to
\begin{equation}
\begin{aligned}
T_{\xi,\mathrm{eq}}^{123|4}\simeq{}&
\frac{\pi c^2\alpha^2}{4\Lambda^4 k^6k_4^3}
\sqrt{\frac{\lambda}{\mu}}\,
\frac{P^{-3/2}}{\lambda+\mu}
\cos\!\left[(\lambda-\mu)\ln P-\delta_0\right]
\\
&\times\left[
1-\frac{(1-c)\lambda(3\lambda+5\mu)}{\mu(\lambda+3\mu)}
+\frac{8(1-c)^2\lambda^3}{\mu(\lambda+\mu)(\lambda+3\mu)}
\right],
\end{aligned}
\label{eq:single-soft-total-equilateral}
\end{equation}
\nopagebreak
where $P=3k/k_4$.

\subsection{Clock signals in the curvature trispectrum}
\label{sec:parameter-dependence}

In the preceding two subsections we computed the connected four-point function
of the inflaton fluctuation $\xi$ in the collapsed and external single-soft
limits. We first discuss the constraints on the model parameters and then examine the mass and momentum dependence of the resulting clock signals.

\subsubsection{Constraints on the model parameters}

The validity of the effective field theory (EFT) on the rolling inflaton background constrains the chemical potential. On this background, each additional power of $(\partial\phi)^2/\Lambda^4$ contributes a factor of magnitude $\dot\phi_0^2/\Lambda^4$. Requiring this ratio to be smaller than unity gives $\Lambda>\dot{\phi}_0^{1/2}$. Since $\lambda=\dot\phi_0/\Lambda$, the chemical potential is bounded by $\lambda<\dot{\phi}_0^{1/2}$, with $\dot{\phi}_0^{1/2}\simeq60H$ fixed by the observed amplitude of the curvature power spectrum~\cite{BodasKumarSundrum:2021Scalar}.

The heavy-field background $\widetilde\chi_0(t)$ modifies the slow-roll equation for the inflaton background $\phi_0(t)$. In units of $H=1$, the equation becomes
\begin{equation}
3\dot\phi_0\left(1+\frac{2c|\widetilde\chi_0|^2}{\Lambda^2}\right)+V'(\phi_0)\simeq0 .
\end{equation}
We require the fractional correction to the slow-roll term $3\dot\phi_0$ to be small. When $\lambda$ is large compared with both $M_{\mathrm{eff}}$ and $H$, the background solution~\eqref{eq:background-solution} gives $|\widetilde\chi_0|\simeq|\alpha|/\lambda^2$, and this requirement reduces parametrically to
\begin{equation}
\frac{|c|\,|\alpha|^2}{\Lambda^2\lambda^4}\ll1 .
\label{eq:slow-roll-background-bound}
\end{equation}

For the inflaton fluctuation $\xi$, the heavy-field background induces the following corrections to the kinetic and mass terms, respectively,
\begin{equation}
\frac{(1-c)|\widetilde\chi_0|^2}{\Lambda^2}(\partial\xi)^2,
\qquad
-\frac{\alpha}{\Lambda^2}\operatorname{Re}\!\left(e^{-i\lambda t}\widetilde\chi_0\right)\xi^2 .
\label{eq:inflaton-diagonal-quadratic-terms}
\end{equation}
Since $\widetilde\chi_0\propto\alpha$, both coefficients are of order $\alpha^2$, while the quadratic mixing is linear in $\alpha$. A single additional insertion of either diagonal term, or two additional mixing insertions, therefore gives a correction of relative order $\alpha^2$ to both the power spectrum of $\xi$ and its connected four-point function $T_\xi$. When $\lambda$ is large compared with both $M_{\mathrm{eff}}$ and $H$, requiring these corrections to remain subleading in both correlators gives the parametric condition\footnote{For $\lambda\gg M_{\mathrm{eff}}$, the choice $\alpha/\Lambda=0.1\lambda$ gives a percent-level estimate for the correction to the inflaton power spectrum~\cite{BodasKumarSundrum:2021Scalar}. However, this estimate breaks down near $M_{\mathrm{eff}}=\lambda$, where $\lambda^2$ no longer dominates the denominator of~\eqref{eq:background-solution}. For $c=1$ and $\lambda/H=40$, the peak correction in this region exceeds $30\%$ even at order $\alpha^2$. Corrections to the three- and four-point functions can be larger still.}
\begin{equation}
\frac{\alpha^2}{\Lambda^2\lambda^2}\ll 1 .
\label{eq:quadratic-insertion-bound}
\end{equation}
For $|c|\lesssim1$, this gives a stronger bound on $\alpha/\Lambda$ than~\eqref{eq:slow-roll-background-bound} at large $\lambda/H$.

\subsubsection{Signal amplitudes and oscillations in momentum space}\label{sec:clock-amplitudes-and-oscillations}

To relate the inflaton four-point function to observations of primordial non-Gaussianity,
we express the signals in terms of the primordial curvature perturbation
$\zeta$. We denote its connected trispectrum by
\begin{equation}
T_\zeta(\{\mathbf k_i\})\equiv
\big\langle\zeta_{\mathbf k_1}\zeta_{\mathbf k_2}
\zeta_{\mathbf k_3}\zeta_{\mathbf k_4}\big\rangle'_{\!c}.
\label{eq:curvature-trispectrum}
\end{equation}
In spatially flat gauge, the linear relation between the curvature and
inflaton perturbations is $\zeta=-\xi/\dot\phi_0$ in our units $H=1$.
The corresponding clock contributions thus satisfy
$T_\zeta=T_\xi/\dot\phi_0^4$.

We denote the curvature power spectrum by
$P_\zeta(k)\equiv\langle\zeta_{\mathbf k}\zeta_{-\mathbf k}\rangle'$
and the dimensionless curvature power spectrum by
$\mathcal P_\zeta\equiv k^3P_\zeta(k)/(2\pi^2)$.
We write the connected trispectrum in terms of the dimensionless shape
$\mathcal T_\zeta$ as~\cite{Stefanyszyn:2023qov,Qin:2025xct}
\begin{equation}
T_\zeta(\{\mathbf k_i\})
=(2\pi)^6\mathcal P_\zeta^3
\frac{(k_T/4)^3}{(k_1k_2k_3k_4)^3}\,
\mathcal T_\zeta(\{\mathbf k_i\}),
\qquad k_T\equiv\sum_{i=1}^4 k_i .
\label{eq:dimensionless-curvature-trispectrum}
\end{equation}

We first consider the amplitudes of the clock signals that oscillate at frequency $\lambda-\mu$.\footnote{The $\lambda-\mu$ oscillation generally dominates in both configurations. For $\mu\gg1$ and $\lambda-\mu\gg1$, the other oscillatory components are exponentially suppressed (see appendices~\ref{app:local-nonlocal-clock-signals} and~\ref{app:general-c-clock-signals}).} At leading order in the collapsed limit, the local signal takes the form
\begin{equation}
\mathcal T_\zeta^{12|34}
=t_{\mathrm{osc}}^{12|34}\,\frac{8R^{3/2}}{(1+R)^3}\,
\cos\!\big[(\lambda-\mu)|\ln R|+\delta_{\mathrm{coll}}\big].
\label{eq:shape-difference-frequency-collapsed}
\end{equation}
In the external single-soft limit, we take the equilateral configuration of the three hard momenta, $k_1=k_2=k_3\equiv k$, so that $P=3k/k_4$. The corresponding signal takes the form
\begin{equation}
\mathcal T_\zeta^{123|4}
=t_{\mathrm{osc}}^{123|4}\,P^{-3/2}\,
\cos\!\big[(\lambda-\mu)\ln P+\delta_{\mathrm{soft}}\big].
\label{eq:shape-difference-frequency-single-soft}
\end{equation}
These expressions define the nonnegative amplitudes $t_{\mathrm{osc}}^{12|34}$ and $t_{\mathrm{osc}}^{123|4}$ and their respective phases.
For $\mu\gg1$ and $\lambda-\mu\gg1$, substituting~\eqref{eq:collapsed-total-clock} and~\eqref{eq:single-soft-total-equilateral} into~\eqref{eq:dimensionless-curvature-trispectrum} gives
\begin{equation}
 t_{\mathrm{osc}}^{12|34}\simeq
 \frac{\pi c^2\lambda^2}{16\mu}\left(\frac{\alpha}{\Lambda}\right)^2
 \left[1-\frac{2(1-c)\lambda^2}{\mu(\lambda+\mu)}\right]^2
\label{eq:mass-amplitude-collapsed}
\end{equation}
and
\begin{equation}
\begin{aligned}
 t_{\mathrm{osc}}^{123|4}\simeq{}&
 \frac{16\pi c^2\lambda^2}{27(\lambda+\mu)}\left(\frac{\alpha}{\Lambda}\right)^2
 \sqrt{\frac{\lambda}{\mu}}\left|1-\frac{(1-c)\lambda(3\lambda+5\mu)}{\mu(\lambda+3\mu)}
 +\frac{8(1-c)^2\lambda^3}{\mu(\lambda+\mu)(\lambda+3\mu)}\right| .
\end{aligned}
\label{eq:mass-amplitude-single-soft}
\end{equation}

\begin{figure}[!htbp]
\centering
\includegraphics[width=\linewidth,clip]{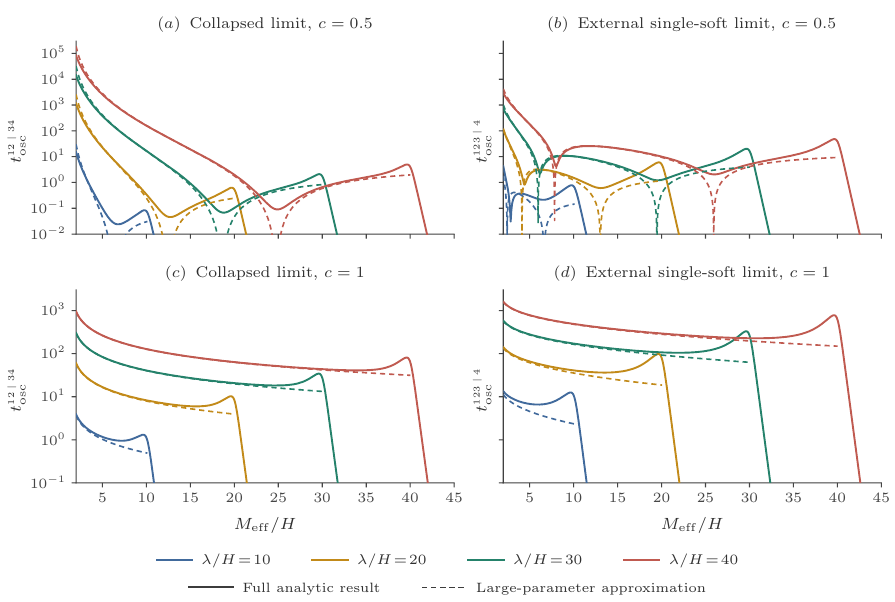}
\caption{Mass dependence of the clock-signal amplitudes in the collapsed (left) and external single-soft (right) limits. All curves show the amplitude of the $\lambda-\mu$ oscillation at leading order in the corresponding soft limit, with $k_1=k_2=k_3$ in the right panels. The solid curves retain the full dependence on $\lambda$ and $\mu$ and are obtained from~\eqref{eq:b-collapsed-local} on the left and~\eqref{eq:app-external-soft-total-signal}--\eqref{eq:app-external-soft-total-coefficient} on the right. For $\mu<\lambda$, the dashed curves show the corresponding large-parameter approximations~\eqref{eq:mass-amplitude-collapsed} and~\eqref{eq:mass-amplitude-single-soft}, derived for $\mu\gg1$ and $\lambda-\mu\gg1$.}
\label{fig:clock-amplitudes-mass-scan}
\end{figure}

Figure~\ref{fig:clock-amplitudes-mass-scan} shows these amplitudes as functions of $M_{\mathrm{eff}}/H$ for $c=0.5,1$ and $\lambda/H=10,20,30,40$, taking $\alpha/\Lambda=0.05\lambda$.\footnote{For masses well below $M_{\mathrm{eff}}=\lambda$, the fractional correction to $\mathcal P_\zeta$ stays below one percent. Even near the threshold, it remains below $10\%$ for all parameter choices shown in figure~\ref{fig:clock-amplitudes-mass-scan}.}

Consider first $c=1$, shown in the lower panels of figure~\ref{fig:clock-amplitudes-mass-scan}. At fixed $\lambda$ and for $1\ll\mu\ll\lambda$, the collapsed amplitude falls as $1/\mu$, and the external single-soft amplitude falls more slowly, as $1/\sqrt{\mu}$. The large-parameter approximation breaks down near the resonance threshold $\mu=\lambda$, where its validity condition $\lambda-\mu\gg1$ fails. As the threshold is approached from below, the dashed curves continue to decrease, while the solid curves turn upward, reach a local peak, and then fall rapidly. In both panels, the peaks grow higher and move to larger masses as the chemical potential increases. Thus, increasing the chemical potential both extends the mass range over which the signals escape exponential suppression and increases their amplitudes.

For $c=0.5$, cancellations between contributions from different diagrams produce pronounced dips below threshold. For $\lambda/H=40$, for example, the collapsed amplitude has one such dip near $M_{\mathrm{eff}}/H=25$, while the external single-soft amplitude has two, near $8$ and $26$. Their positions are well described by the zeros of~\eqref{eq:mass-amplitude-collapsed} and~\eqref{eq:mass-amplitude-single-soft}, respectively.\footnote{The zero of~\eqref{eq:mass-amplitude-collapsed} also appears in the squeezed bispectrum~\eqref{eq:app-bispectrum-large-parameter-signal}, accounting for the dip at nearly the same mass in figure~\ref{fig:squeezed-bispectrum-mass-scan}. As discussed in appendix~\ref{app:bispectrum}, this common zero can be traced to the diagrammatic correspondence between the squeezed bispectrum and the collapsed trispectrum.} The full analytic result gives slightly shifted, nonzero minima. Their depths are sensitive to subleading terms in the large-parameter expansion because the leading contributions cancel. Partial cancellation between diagrams can also weaken the signals at higher masses. In this mass range, both amplitudes in figure~\ref{fig:clock-amplitudes-mass-scan} are substantially smaller for $c=0.5$ than for $c=1$ at the same chemical potential.

\begin{figure}
\centering
\includegraphics[width=\linewidth]{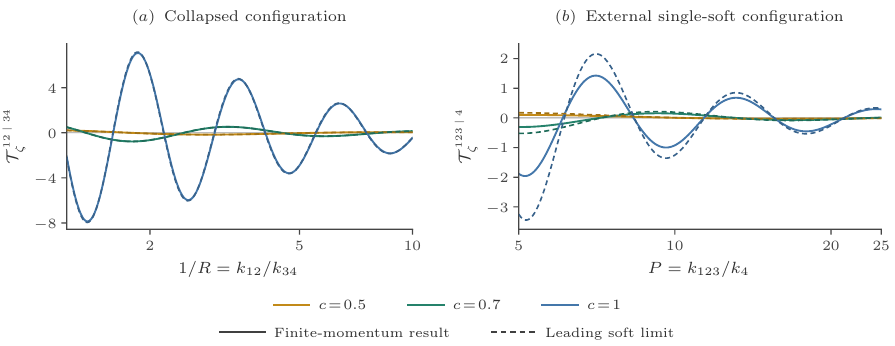}
\newsavebox{\momentumScanFootnoteMark}\sbox{\momentumScanFootnoteMark}{\small\footnotemark}\caption[Oscillatory part of the dimensionless shape $\mathcal T_\zeta$ as a function of the momentum ratio.]{Oscillatory part of the dimensionless shape $\mathcal T_\zeta$ as a function of the momentum ratio. In both panels we fix the bare mass $M/H=10$, the chemical potential $\lambda/H=20$, and the coupling $\alpha/\Lambda=0.05\lambda$. In the collapsed configuration (a), we vary $1/R=k_{12}/k_{34}>1$ at fixed $k_{34}/k_s=10$, with $k_1=k_2$ and $k_3=k_4$. In the external single-soft configuration (b), we vary $P=k_{123}/k_4$ with $k_1=k_2=k_3$.\protect\usebox{\momentumScanFootnoteMark} The solid curves show the numerical results at finite momentum ratios. The dashed curves follow from the leading soft expressions~\eqref{eq:b-collapsed-local} and~\eqref{eq:b-collapsed-nonlocal} for panel~(a) and~\eqref{eq:app-external-soft-total-signal} for panel~(b).}

\label{fig:clock-signals-momentum-scan}
\end{figure}

\footnotetext{For the finite-momentum calculation in panel (b), we take $-\mathbf k_4$ as the polar axis and choose the three hard momenta to have the same polar angle and azimuthal separations of $120^\circ$.}
Figure~\ref{fig:clock-signals-momentum-scan} shows the momentum dependence of the clock signals for three values of $c$.\footnote{{In each panel,} both the soft-limit expressions and the finite-momentum calculation include {all oscillatory components generated by the corresponding heavy-field propagator}. However, the $\lambda-\mu$ term dominates so strongly that plotting it alone produces no visible change in any of the curves.} In both panels, the oscillations are periodic in the logarithm of the momentum ratio, with an envelope that decreases as the ratio increases. At fixed $M$, increasing $c$ lowers $M_{\mathrm{eff}}$ according to~\eqref{eq:effective-mass} and hence increases the frequency $\lambda-\mu$. The oscillations are therefore more closely spaced along the logarithmic momentum axis for larger $c$, as seen in both panels. The amplitudes also depend directly on $c$ through the interaction vertices. For the values shown, both signals become progressively weaker as $c$ decreases from $1$ to $0.7$ and then to $0.5$, with contributions from different diagrams partially canceling in the latter two cases. At $c=0$, the cancellation is complete and both clock signals vanish.

In the collapsed configuration, the leading soft curves are nearly indistinguishable from the finite-momentum curves throughout the scan. Although the late-time expansion in section~\ref{sec:direct-scalar-exchange} assumes a deep collapsed limit, this agreement is already reached at $k_{34}/k_s=10$ for the parameters shown. In the external single-soft configuration, the leading soft result captures the peak positions well but overestimates the heights of the first few peaks, most visibly for $c=1$. Most of this difference comes from replacing $k_T=k_{123}+k_4$ by $k_{123}$ in the normalization factor $k_T^{-3}$ in~\eqref{eq:dimensionless-curvature-trispectrum}. Normalizing the leading soft result with the exact $k_T$ is equivalent to multiplying the dashed curves in figure~\ref{fig:clock-signals-momentum-scan}(b) by $[P/(1+P)]^3$. With this factor restored, the curves closely follow the solid curves.

\section{The collapsed signal in the original field variables}
\label{sec:original}
\label{sec:original-collapsed}

To clarify the physical mechanism of the model, we return to the
original field $\chi$, taking the collapsed signal as a concrete example.
In this description, the inflaton--current coupling
$-i\partial_\nu\phi(\chi\partial^\nu\chi^\dagger
-\chi^\dagger\partial^\nu\chi)/\Lambda$ remains explicit.
Together with the calculation in the rotated variables in
section~\ref{sec:local-clock}, this provides the basis for comparing the
two descriptions in section~\ref{sec:resonance-field-descriptions}.
Agreement between the two calculations also serves as a consistency check.

We use the same parameter regime and momentum hierarchy as in
section~\ref{sec:local-clock}. Expanding the original
Lagrangian~\eqref{eq:original-lagrangian} around the constant
background~\eqref{eq:background-solution}, with $\chi=\chi_0+\sigma$,
we take the free part to be
\begin{equation}
\mathcal L_0^{\mathrm{orig}}
=-\frac12(\partial\xi)^2-|\partial\sigma|^2
-\bigl(M_{\mathrm{eff}}^2-\lambda^2\bigr)|\sigma|^2
+i\lambda\bigl(\sigma\dot\sigma^\dagger-\sigma^\dagger\dot\sigma\bigr),
\label{eq:original-free-lagrangian}
\end{equation}
with the same free-field normalization as in
section~\ref{sec:background-modes} and the quadratic mixing treated
perturbatively. The free heavy-field EOM is
\begin{equation}
\left[
(\partial_t+i\lambda)^2+3(\partial_t+i\lambda)
+\frac{k^2}{a^2}+M_{\mathrm{eff}}^2
\right]\sigma_{\mathbf k}(t)=0.
\label{eq:original-free-mode-eom}
\end{equation}
The combination $e^{i\lambda t}\sigma_{\mathbf k}(t)$ therefore satisfies
the standard mode equation for a scalar of mass $M_{\mathrm{eff}}$.
Using the mode function $h_k$ introduced in
section~\ref{sec:background-modes}, we write the original-field mode
expansions as
\begin{equation}
\begin{aligned}
\sigma_{\mathbf k}(t)
&=e^{-i\lambda t}\bigl[h_k(t)\hat a_{\mathbf k}
+h_k^*(t)\hat b_{-\mathbf k}^\dagger\bigr],\qquad
(\sigma^\dagger)_{\mathbf k}(t)
=e^{i\lambda t}\bigl[h_k(t)\hat b_{\mathbf k}
+h_k^*(t)\hat a_{-\mathbf k}^\dagger\bigr],
\end{aligned}
\label{eq:original-mode-expansions}
\end{equation}
where $h_k(t)\equiv h_k(\eta(t))$ is given in~\eqref{eq:bd-mode-functions}.
The free heavy-field propagator consequently takes the form
\begin{equation}
D_{\mathsf a\mathsf b}^{\mathrm{orig}}(k;t_1,t_2)
=e^{-i\lambda(t_1-t_2)}D_{\mathsf a\mathsf b}(k;t_1,t_2),
\label{eq:original-heavy-propagator}
\end{equation}
where $D_{\mathsf a\mathsf b}$ is defined in~\eqref{eq:heavy-propagator}.
For the opposite heavy-field orientation, the sign of $\lambda$ in the
phase factor is reversed. The inflaton mode function $u_k$
in~\eqref{eq:bd-mode-functions}, and hence the external propagators
$K_{\mathsf a}$ in~\eqref{eq:external-propagators}, remain unchanged.

The relevant quadratic mixing and cubic interactions are
\begin{align}
\mathcal L_{\mathrm{mix}}^{\mathrm{orig}}
&=\frac{\chi_0}{\Lambda}
\left(2c\lambda\dot\xi\,\sigma^\dagger
-i\partial_\nu\xi\,\partial^\nu\sigma^\dagger\right)
+\mathrm{h.c.},
\label{eq:original-mixing-interactions}\\
\mathcal L_3^{\mathrm{orig}}
&=\left[
-\frac{c\chi_0}{\Lambda^2}(\partial\xi)^2\sigma^\dagger
-\frac{i}{\Lambda}\partial_\nu\xi\,\sigma\partial^\nu\sigma^\dagger
+\mathrm{h.c.}
\right]
+\frac{2c\lambda}{\Lambda}\dot\xi\,\sigma^\dagger\sigma .
\label{eq:original-cubic-interactions}
\end{align}
Unlike the interactions in section~\ref{sec:interaction-vertices},
these vertices contain no explicit oscillatory phases; the corresponding
time dependence is instead encoded in the free heavy-field modes.

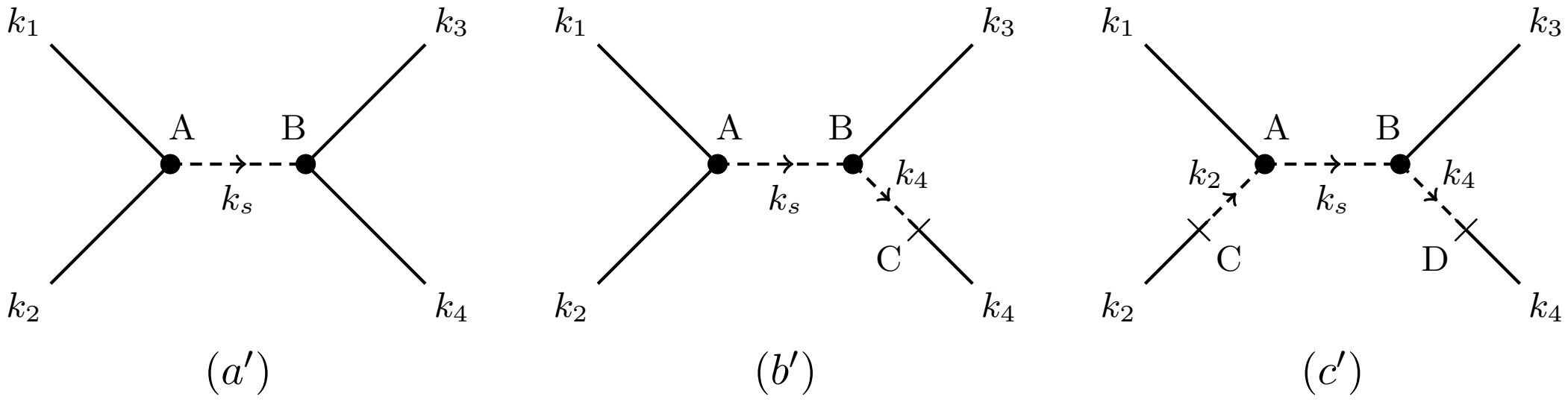
\begin{figure}[!htbp]
\centering
\input{figures/current/original_collapsed_diagrams.tex}
\caption{Diagram classes contributing to the collapsed clock signal in
terms of the original field $\chi$. Solid and dashed lines denote
$\xi$ and $\sigma$, respectively, and crosses denote quadratic mixing.
In $(a')$, both cubic vertices contain $(\partial\xi)^2\sigma$ or its
Hermitian conjugate. In $(b')$, A contains this interaction and B admits
either of the two interactions involving $\sigma^\dagger\sigma$ in
\eqref{eq:original-cubic-interactions}; in $(c')$, both A and B admit
these two interactions. Each panel includes the corresponding interaction
choices, SK branch assignments, both heavy-field orientations, and all
mixing placements within the $12|34$ channel. Arrows indicate the heavy-field orientation. Only one orientation and
momentum assignment are displayed.}
\label{fig:original-collapsed-diagrams}

\end{figure}

The contributions of interest fall into the three diagram classes
shown in figure~\ref{fig:original-collapsed-diagrams}: direct exchange,
exchange with one mixing insertion, and exchange with two mixing
insertions. The diagram classes $(a')$--$(c')$ have the same topologies as
$(a)$--$(c)$ in section~\ref{sec:local-clock}, respectively, but involve
different interactions. We denote their clock contributions by $T_{(a')}^{12|34}$, $T_{(b')}^{12|34}$, and $T_{(c')}^{12|34}$,
respectively.

As an example, we evaluate the $(+,-)$ contribution to $(a')$
with $(\partial\xi)^2\sigma$ at A and
$(\partial\xi)^2\sigma^\dagger$ at B:
\begin{align}
T_{(a'),+-}^{12|34,\rightarrow}
={}&\frac{4c^2|\chi_0|^2}{\Lambda^4}
\int_{-\infty}^{0}d\eta_1\,d\eta_2\,
a^4(\eta_1)a^4(\eta_2)
D_{+-}^{\mathrm{orig}}(k_s;\eta_1,\eta_2)
\notag\\
&\times
\partial_\nu K_+(k_1;\eta_1)\partial^\nu K_+(k_2;\eta_1)
\partial_\rho K_-(k_3;\eta_2)\partial^\rho K_-(k_4;\eta_2),
\label{eq:original-direct-integral}
\end{align}
where each derivative contraction is $O(\eta^2)$ at late times,
so the corresponding vertex integrand behaves as
$(-\eta)^{-1/2}$ in magnitude and is integrable at $\eta=0$.
Thus the late-time convergence is manifest in the original integral.

Retaining the unsuppressed late-time branch of the heavy mode,
we find the same stationary points as
in~\eqref{eq:direct-nonderivative-saddles},
$x_{1*}=x_{2*}=\lambda-\mu$, where $x_1=-k_{12}\eta_1$
and $x_2=-k_{34}\eta_2$.
Evaluating the two vertex integrals in the stationary-phase approximation
and using $\chi_0\simeq-\alpha/[(\lambda-\mu)(\lambda+\mu)]$ gives
\begin{equation}
T_{(a'),+-}^{12|34,\rightarrow}
\simeq
\frac{\pi c^2\alpha^2}{256\mu\Lambda^4}
\frac{(k_{12}k_{34})^{3/2}}{\prod_{i=1}^{4}k_i^3}
\frac{(\lambda-\mu)^2}{(\lambda+\mu)^2}
R^{i(\lambda-\mu)}.
\label{eq:original-direct-saddle-result}
\end{equation}
Summing over the SK branches and both heavy-field orientations
then gives the leading local clock signal,
\begin{equation}
T_{(a')}^{12|34}\simeq
\frac{\pi c^2\alpha^2}{128\mu\Lambda^4}
\frac{(k_{12}k_{34})^{3/2}}{\prod_{i=1}^4 k_i^3}
\frac{(\lambda-\mu)^2}{(\lambda+\mu)^2}
\cos\!\big[(\lambda-\mu)\ln R\big].
\label{eq:original-direct-clock}
\end{equation}

For the contributions with mixing insertions, the
$\partial_\nu\xi\,\partial^\nu\sigma^\dagger$ mixing in
\eqref{eq:original-mixing-interactions} reduces by IBP to the free
inflaton EOM and a boundary term, which vanishes after SK
branch summation in the late-time limit. The remaining quadratic mixing is therefore $\dot\xi\sigma^\dagger$
and its Hermitian conjugate. At cubic vertices attached to mixing insertions, the $\partial_\nu\xi\,(\sigma\partial^\nu\sigma^\dagger-\sigma^\dagger\partial^\nu\sigma)$ and $\dot\xi\,\sigma^\dagger\sigma$ interactions in~\eqref{eq:original-cubic-interactions} both contribute.
Following section~\ref{sec:scalar-exchange-mixing},
we use the EOM and IBP to reduce these local clock contributions in diagram $(b')$ and $(c')$ to the direct-exchange form. Normalizing the resulting integrals to the direct exchange integral in $(a')$, we define
\begin{equation}
\mathcal M'_{\partial\xi}\simeq\frac{2\lambda}{\mu},
\qquad
\mathcal M'_{\dot\xi}\simeq
-\frac{2c\lambda^2}{\mu(\lambda-\mu)},
\label{eq:original-relative-vertex-coefficients}
\end{equation}
where the two coefficients correspond to the
$\partial_\nu\xi(\sigma\partial^\nu\sigma^\dagger
-\sigma^\dagger\partial^\nu\sigma)$
and $\dot\xi\sigma^\dagger\sigma$ interactions, respectively,
each combined with the quadratic mixing.
The contributions of diagram classes $(b')$ and $(c')$ are then
\begin{align}
T_{(b')}^{12|34}
&\simeq
2\bigl(\mathcal M'_{\partial\xi}+\mathcal M'_{\dot\xi}\bigr)
T_{(a')}^{12|34},
\label{eq:original-single-mixing-clock}\\
T_{(c')}^{12|34}
&\simeq
\bigl(\mathcal M'_{\partial\xi}+\mathcal M'_{\dot\xi}\bigr)^2
T_{(a')}^{12|34}.
\label{eq:original-double-mixing-clock}
\end{align}

Combining the three diagram classes, the total local clock signal is
\begin{equation}
\begin{aligned}
T_{\xi,\mathrm{orig}}^{12|34}
&\simeq
\bigl[1+\mathcal M'_{\partial\xi}+\mathcal M'_{\dot\xi}\bigr]^2
T_{(a')}^{12|34}
\\
&\simeq
\frac{\pi c^2\alpha^2}{128\mu\Lambda^4}
\frac{(k_{12}k_{34})^{3/2}}{\prod_{i=1}^{4}k_i^3}
\left[1-\frac{2(1-c)\lambda^2}{\mu(\lambda+\mu)}\right]^2
\cos\!\left[(\lambda-\mu)\ln R\right].
\end{aligned}
\label{eq:original-total-clock}
\end{equation}
This reproduces the result in section~\ref{sec:local-clock}.
The field redefinition redistributes contributions among the diagram classes, while leaving their sum unchanged.

The overall factor $c^2$ in~\eqref{eq:original-total-clock} follows directly from the original-field interactions. At each side of the exchange diagram, the heavy field connects to the external inflaton pair either through the $(\partial\xi)^2\sigma^\dagger$ vertex or through a cubic vertex containing two heavy-field fluctuations together with a $\dot\xi\sigma^\dagger$ mixing insertion. Both the direct coupling and the mixing insertion are proportional to $c$, so the two sides supply the overall factor $c^2$.

At $c=0$, both couplings vanish. The remaining derivative mixing, $\partial_\nu\xi\,\partial^\nu\sigma^\dagger$ and its Hermitian conjugate, is proportional to the free inflaton EOM after IBP, with boundary terms treated as above. Once this redundant mixing is removed, every remaining interaction involving the heavy field contains at least two heavy-field fluctuations. With only external inflaton legs, the heavy-field lines therefore necessarily form a loop. Within the approximations adopted here, the absence of the heavy-field clock signal thus holds to all orders at tree level. The cancellation found in section~\ref{sec:local-clock} is an explicit realization of this general result.

\section{Chemical potential and resonant production}
\label{sec:chemical-potential-resonance}

The agreement between the two field descriptions motivates a closer examination of the relation between the scalar chemical potential and resonant particle production. By tracing the underlying particle processes, we identify the sources of exponential suppression in the four-point function and explain how the chemical potential alleviates this suppression. This picture also provides a basis for comparing the scalar mechanism with a helical chemical potential for a massive vector.

\subsection{Resonance in the two field descriptions}
\label{sec:resonance-field-descriptions}

In the original Lagrangian~\eqref{eq:original-lagrangian},
the rolling inflaton couples to the heavy-field current through
$i\lambda(\chi\dot\chi^\dagger-\chi^\dagger\dot\chi)$.
The quadratic heavy-field Hamiltonian thus takes the chemical-potential form
$H_{\sigma,0}-\lambda Q$, where $Q$ is the $U(1)$ charge of the heavy
complex scalar and $H_{\sigma,0}$ is its free Hamiltonian with mass
$M_{\mathrm{eff}}$.
Then the field redefinition $\chi=e^{-i\phi/\Lambda}\widetilde\chi$
in~\eqref{eq:field-redefinition} removes the current coupling and gives
the rotated Lagrangian~\eqref{eq:rotated-lagrangian}, whose interactions
contain explicit oscillatory factors $e^{\pm i\lambda t}$.
The chemical-potential description is thus mapped to a periodically driven
theory, making the connection to resonance manifest~\cite{BodasKumarSundrum:2021Scalar}.

This rearrangement of the action changes how the background phase $\lambda t$ enters
the calculation. At fixed $M_{\mathrm{eff}}$, the $\sigma$ and $\sigma^\dagger$
modes in~\eqref{eq:original-mode-expansions} acquire the additional phases
$e^{\mp i\lambda t}$ relative to those without a chemical potential.
These phases enter the time integrals through the
propagators~\eqref{eq:original-heavy-propagator}.
In the rotated variables, the free modes of $\widetilde\sigma$ and $\widetilde\sigma^\dagger$ retain the standard
massive-scalar form~\eqref{eq:bd-mode-functions}, while the corresponding
oscillatory phases enter through the interaction vertices.

Despite these differences in the propagators and interaction vertices, both descriptions yield the same resonance conditions.
For the signal in the collapsed limit, consider a vertex
producing a heavy quantum together with the inflaton pair carrying
momenta $k_1$ and $k_2$. The relevant late-time mode function in the
original variables carries the phase $e^{i(\mu-\lambda)t}$.
In the rotated variables, the same phase is obtained by combining the
heavy-field factor $e^{i\mu t}$ with the coupling $e^{-i\lambda t}$.
Including the inflaton pair, the stationary-phase condition is therefore
\begin{equation}
\left.\frac{d}{dt}\left[(\mu-\lambda)t+k_{12}\eta(t)\right]\right|_{t=t_*}=0,
\qquad
\lambda=\mu+\frac{k_{12}}{a(t_*)}.
\label{eq:chemical-potential-resonance-condition}
\end{equation}
Without a chemical potential, this production channel cannot satisfy the
resonance condition, and the corresponding vertex integral is exponentially
suppressed. For $\lambda>\mu$, however, the rolling background supplies
the energy needed for resonant production. The integral then admits a real
stationary point within the integration domain, removing this exponential
suppression.

\subsection{Particle production and exponential suppression}
\label{sec:particle-processes-suppression}

We now turn to a systematic analysis of how exponential suppression arises
in the four-point function and how the chemical potential alleviates this
suppression. We first consider vertices on opposite SK branches, taking
$T_{(a_1),+-}^{12|34,\rightarrow}$ in
section~\ref{sec:direct-scalar-exchange} as an example.
The relevant term in the in-in expansion is
\begin{equation}
{}_{\mathrm{BD}}\langle0|
\bigl(U^{(1)}\bigr)^\dagger O(t_f)U^{(1)}
|0\rangle_{\mathrm{BD},c}',
\qquad
U^{(1)}\equiv-i\int_{-\infty}^{t_f}dt\,H_I(t),
\label{eq:opposite-branch-state-evolution}
\end{equation}
where $O(t_f)\equiv\prod_{i=1}^{4}\xi_{\mathbf k_i}(t_f)$ is the four-point
observable, $H_I$ is the interaction Hamiltonian, and $t_f\to\infty$ is the
final observation time. The full free BD vacuum is
$|0\rangle_{\mathrm{BD}}=|0\rangle_{\xi,\mathrm{BD}}
\otimes|0\rangle_{\widetilde\sigma,\mathrm{BD}}$.
For the chosen diagram and external momenta, the first-order contribution
$U_{\mathrm X}^{(1)}$ at vertex $\mathrm X=\mathrm A,\mathrm B$ produces the
state $|\psi_{\mathrm X}\rangle\equiv U_{\mathrm X}^{(1)}|0\rangle_{\mathrm{BD}}
=|\psi_{\mathrm X}\rangle_\xi\otimes|\psi_{\mathrm X}\rangle_{\widetilde\sigma}$.
Since $O(t_f)$ acts only on the inflaton sector, the heavy-field states
enter through their overlap:
\begin{equation}
\langle\psi_{\mathrm B}|O(t_f)\otimes\mathbf1_{\widetilde\sigma}
|\psi_{\mathrm A}\rangle
={}_\xi\langle\psi_{\mathrm B}|O(t_f)|\psi_{\mathrm A}\rangle_\xi\,
{}_{\widetilde\sigma}\langle\psi_{\mathrm B}|
\psi_{\mathrm A}\rangle_{\widetilde\sigma}.
\label{eq:light-heavy-state-factorization}
\end{equation}
To make the matching of the heavy-field states explicit, we expand them
in the late-time number basis,
\begin{equation}
|\psi_{\mathrm X}\rangle_{\widetilde\sigma}
=\sum_{n,\bar n=0}^{\infty}
\psi^{\mathrm X}_{n,\bar n}|n,\bar n\rangle_L,
\qquad \mathrm X=\mathrm A,\mathrm B,
\label{eq:heavy-final-state-expansion}
\end{equation}
where $n$ and $\bar n$ count particles of momentum $\mathbf k_s$ and
antiparticles of momentum $-\mathbf k_s$, respectively, and
$\psi^{\mathrm X}_{n,\bar n}$ are the expansion coefficients.
Number-state orthogonality then gives
\begin{equation}
\begin{aligned}
{}_{\widetilde\sigma}\langle\psi_{\mathrm B}|
\psi_{\mathrm A}\rangle_{\widetilde\sigma}
&=\sum_{\substack{m,\bar m\\n,\bar n}}
\bigl(\psi^{\mathrm B}_{m,\bar m}\bigr)^*
\psi^{\mathrm A}_{n,\bar n}
\underbrace{{}_L\langle m,\bar m|n,\bar n\rangle_L}
_{\delta_{mn}\delta_{\bar m\bar n}}
\\
&=\sum_{n,\bar n}
\bigl(\psi^{\mathrm B}_{n,\bar n}\bigr)^*
\psi^{\mathrm A}_{n,\bar n}.
\end{aligned}
\label{eq:heavy-final-state-matching}
\end{equation}
The Kronecker deltas require the same heavy-field final state on both
branches, while the light-field states are connected by the matrix
element of $O(t_f)$.

To describe how the interaction acts on these number states, we express
the heavy field in terms of late-time creation and annihilation operators:
\begin{equation}
\widetilde\sigma_{\mathbf k_s}(t)\simeq
f_{k_s}(t)\,\hat a_{L,\mathbf k_s}
+f_{k_s}^*(t)\,\hat b^\dagger_{L,-\mathbf k_s},
\label{eq:late-time-particle-operators}
\end{equation}
where $f_{k_s}(\eta)=(-\eta)^{3/2}(-k_s\eta/2)^{i\mu}/\sqrt{2\mu}$
is the normalized positive-frequency late-time mode. The operators
$\hat a_{L,\mathbf k_s}$ and $\hat b^\dagger_{L,-\mathbf k_s}$ annihilate
a particle of momentum $\mathbf k_s$ and create an antiparticle of
momentum $-\mathbf k_s$, respectively.
To express the initial BD vacuum in the same particle basis, we use the
Bogoliubov relation
\begin{equation}
h_{k_s}\simeq A f_{k_s}+B f_{k_s}^*,
\qquad |A|^2-|B|^2=1,
\qquad \left|\frac BA\right|=e^{-\pi\mu}.
\label{eq:late-time-bogoliubov-coefficients}
\end{equation}
The Bogoliubov coefficients $A$ and $B$ determine the expansion of the BD vacuum in the late-time number basis,
\begin{equation}
|0\rangle_{\widetilde\sigma,\mathrm{BD}}
=\frac1{|A|}\sum_{n=0}^{\infty}
\left(\frac{B^*}{A^*}\right)^n|n,n\rangle_L,
\label{eq:bd-late-time-number-state}
\end{equation}
where $|n,n\rangle_L$ contains $n$ particle--antiparticle pairs.
Each additional pair brings a suppression factor $e^{-\pi\mu}$ in the magnitude of
its BD expansion coefficient.

\begin{figure}[!htbp]
\centering
\input{figures/current/opposite_branch_suppression.tex}
\caption{Particle paths for
$T_{(a_1),+-}^{12|34,\rightarrow}$.
The two sides contribute to $|\psi_{\mathrm A}\rangle$ and
$|\psi_{\mathrm B}\rangle$ in~\eqref{eq:light-heavy-state-factorization};
the $\mathrm B$ side is conjugated in the matrix element.
Each path is labeled by the creation or annihilation operator followed by the resonance condition at that vertex, with
$a_{\mathrm X}\equiv a(t_{\mathrm X})$ for $\mathrm X=\mathrm A,\mathrm B$.
The suppression factors beside the initial states follow from the
coefficients in the BD expansion~\eqref{eq:bd-late-time-number-state}.
The boxes give the suppression factors from the individual vertex time integrals.
The factors below the horizontal line are the products of the BD and vertex factors from both sides.
In each brace, the upper and lower entries correspond to $\lambda>\mu$ and $0\leq\lambda<\mu$, respectively.
All suppression factors are given at leading exponential order for
large mass, away from $\lambda\simeq\mu$.}
\label{fig:opposite-branch-suppression}
\end{figure}
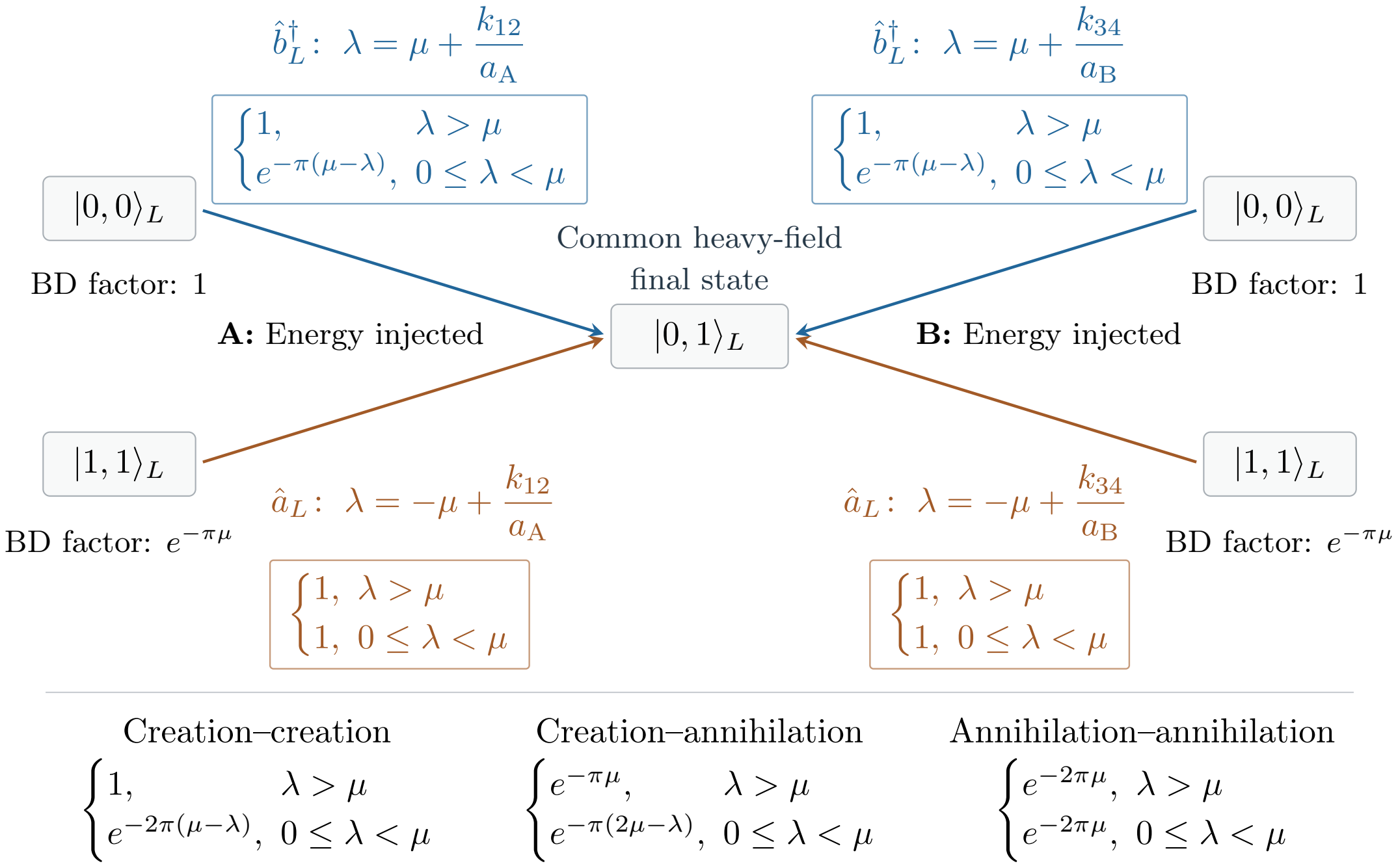

For the chosen contribution, vertex $\mathrm A$ contains
$e^{-i\lambda t_{\mathrm A}}\xi^2\widetilde\sigma$, while vertex $\mathrm B$
contains its Hermitian conjugate, as in~\eqref{eq:direct-cubic-interactions}.
At vertex $\mathrm A$, the two terms in the field
expansion~\eqref{eq:late-time-particle-operators} create an antiparticle or
annihilate a particle. To compare these actions for the same heavy-field
final state, we write, suppressing the momentum labels,
\begin{equation}
\hat b_L^\dagger|n,n\rangle_L=\sqrt{n+1}\,|n,n+1\rangle_L,
\qquad
\hat a_L|n+1,n+1\rangle_L=\sqrt{n+1}\,|n,n+1\rangle_L.
\label{eq:particle-paths-common-final-state}
\end{equation}
Both processes reach $|n,n+1\rangle_L$, but annihilation starts with one
additional particle--antiparticle pair in the BD expansion. Its initial-state
coefficient therefore carries an additional suppression factor $e^{-\pi\mu}$
in magnitude. Figure~\ref{fig:opposite-branch-suppression} illustrates these
particle paths using the lowest occupation states and displays the suppression
factors from the BD coefficients and the vertex time integrals.

The vertex time integrals provide the second source of exponential suppression.
For the chosen $+-$ contribution, the background supplies energy $\lambda$
at both vertices.\footnote{On the time-ordered ($+$) branch, where interactions
act on the ket, the phases $e^{-i\lambda t}$ and $e^{i\lambda t}$ correspond
to energy supplied by and returned to the background, respectively.
These assignments are reversed on the anti-time-ordered ($-$) branch,
where interactions act on the bra; see ref.~\cite{BodasKumarSundrum:2021Scalar}.}
At vertex $\mathrm A$, resonant creation of an antiparticle of energy $\mu$
and an inflaton pair requires $\lambda=\mu+k_{12}/a_{\mathrm A}$.
For $\lambda>\mu$, the resonance condition can be satisfied within
the integration domain, and thus the corresponding time integral is not suppressed. For $0\leq\lambda<\mu$, the energy deficit $\mu-\lambda$
gives a suppression factor $e^{-\pi(\mu-\lambda)}$ in the corresponding time integral.\footnote{The full analytic calculation in
appendix~\ref{app:local-nonlocal-clock-signals} reproduces the exponential
suppression factors inferred from this physical picture.}
In the annihilation path, the inflaton pair receives energy $\mu$ from the
annihilated particle and energy $\lambda$ from the background. The condition
$\lambda+\mu=k_{12}/a_{\mathrm A}$ can therefore be satisfied in both regions.
The corresponding time integral contributes no exponential suppression, while the initial pair carries
the suppression factor $e^{-\pi\mu}$ from the BD expansion.
The same reasoning applies at vertex $\mathrm B$, with $k_{12}$ replaced by
$k_{34}$.

The product of the initial-state and vertex suppression factors from
both sides gives the combined suppression shown in the bottom row. For $\lambda>\mu$, the
creation--creation contribution is unsuppressed, whereas paths involving
annihilation retain the suppression from the BD expansion coefficients.
At $\lambda=0$, creation and annihilation each carry $e^{-\pi\mu}$ per
side, originating from the vertex integral and the BD state, respectively.
All three combinations therefore have the same exponential suppression factor
$e^{-2\pi\mu}$.

\begin{figure}[!htbp]
\centering
\input{figures/current/same_branch_suppression.tex}
\caption{Particle paths contributing to the clock signal of
$T_{(a_1),++}^{12|34,\rightarrow}$ for $R>1$.
The two interactions act on the ket, and the resulting heavy-field state
is matched to the BD bra. The notation, suppression-factor conventions,
and approximations are as in figure~\ref{fig:opposite-branch-suppression}.}
\label{fig:same-branch-suppression}
\end{figure}
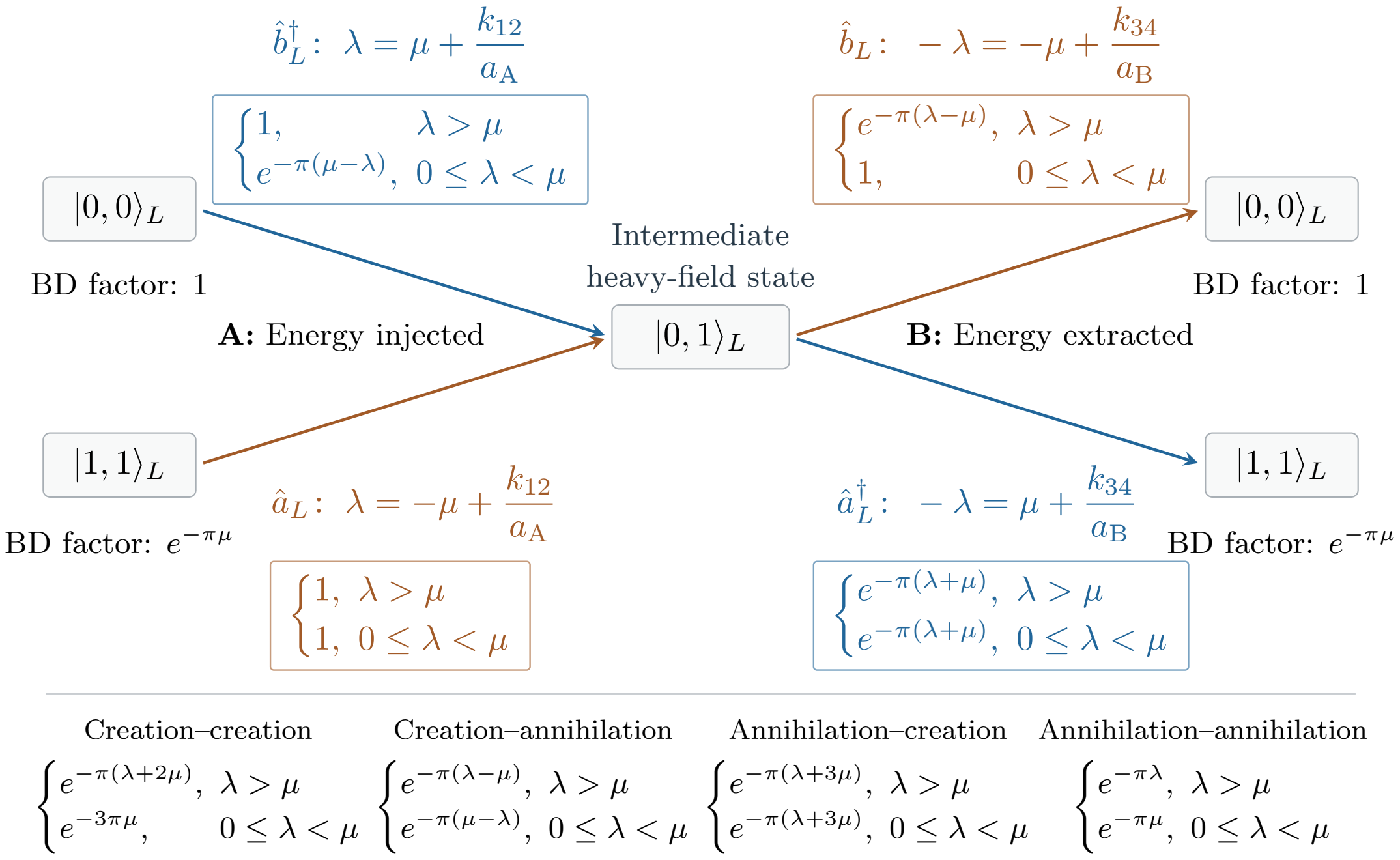

We next consider two vertices on the same SK branch. For the $++$
contribution, both interactions act on the ket, while the bra remains in
the BD state. In the $--$ contribution, both interactions act on the bra.
The $++$ term in the in-in expansion is
\begin{equation}
{}_{\mathrm{BD}}\langle0|O(t_f)U^{(2)}|0\rangle_{\mathrm{BD},c}',
\qquad
U^{(2)}\equiv-\int_{-\infty}^{t_f}dt_2
\int_{-\infty}^{t_2}dt_1\,H_I(t_2)H_I(t_1),
\label{eq:same-branch-state-evolution}
\end{equation}
where $t_1$ and $t_2$ denote the earlier and later interaction times,
respectively.
We again take the interaction
$e^{-i\lambda t_{\mathrm A}}\xi^2\widetilde\sigma$ at vertex $\mathrm A$ and
$e^{i\lambda t_{\mathrm B}}\xi^2\widetilde\sigma^\dagger$ at vertex $\mathrm B$.
For $R>1$, the clock contribution of the chosen diagram can be extracted from
\begin{equation}
{}_{\mathrm{BD}}\langle0|
O(t_f)\,U_{\mathrm B}^{(1)}U_{\mathrm A}^{(1)}
|0\rangle_{\mathrm{BD},c}',
\label{eq:same-branch-factorized-state-evolution}
\end{equation}
with the first-order evolution operators defined as
in~\eqref{eq:opposite-branch-state-evolution}.\footnote{For the chosen diagram and $R>1$,
appendix~\ref{app:local-nonlocal-clock-signals} shows that
the time-ordered expression in~\eqref{eq:same-branch-state-evolution}
and the factorized expression
in~\eqref{eq:same-branch-factorized-state-evolution}
differ only by terms without a clock signal.}
The operator product produces the state
$|\phi\rangle\equiv U_{\mathrm B}^{(1)}U_{\mathrm A}^{(1)}|0\rangle_{\mathrm{BD}}$,
whose product-state components we write as
$|\phi\rangle_\xi\otimes|\phi\rangle_{\widetilde\sigma}$.
The interaction at vertex $\mathrm A$ produces the intermediate states in
\eqref{eq:particle-paths-common-final-state}. At vertex $\mathrm B$, the second
interaction acts through antiparticle annihilation or particle creation:
\begin{equation}
\widetilde\sigma^\dagger(t_{\mathrm B})|n,n+1\rangle_L
\simeq\sqrt{n+1}\left[
f_{k_s}(t_{\mathrm B})|n,n\rangle_L
+f_{k_s}^*(t_{\mathrm B})|n+1,n+1\rangle_L
\right],
\label{eq:same-branch-second-vertex-action}
\end{equation}
where the momentum labels are suppressed as in~\eqref{eq:particle-paths-common-final-state}.
The final states $|n,n\rangle_L$ and $|n+1,n+1\rangle_L$ select the
corresponding components of the BD expansion~\eqref{eq:bd-late-time-number-state}
through the inner product
${}_{\widetilde\sigma,\mathrm{BD}}\langle0|\phi\rangle_{\widetilde\sigma}$.
As in~\eqref{eq:heavy-final-state-matching}, this inner product enforces
heavy-field final-state matching.
Figure~\ref{fig:same-branch-suppression} illustrates the four combinations of
creation and annihilation generated by the two interactions, using the
lowest occupation states. The $|1,1\rangle_L$ component of either the
initial BD ket or the matching BD bra carries a suppression factor
$e^{-\pi\mu}$ relative to $|0,0\rangle_L$, according to
\eqref{eq:bd-late-time-number-state}.
With both interactions acting on the ket, the background now supplies
energy $\lambda$ at vertex $\mathrm A$ and extracts the same amount at
vertex $\mathrm B$.

The creation--annihilation path begins and ends in $|0,0\rangle_L$,
so it carries no exponential suppression from the BD expansion coefficients.
When $\lambda>\mu$, the injected energy allows resonant creation at
vertex $\mathrm A$, but the energy \(\mu\) released by annihilation at vertex \(\mathrm B\) is insufficient to return \(\lambda\) to the background.
The time integral at vertex $\mathrm B$ is therefore suppressed by
$e^{-\pi(\lambda-\mu)}$.
When $0\leq\lambda<\mu$, annihilation at vertex $\mathrm B$ can be
resonant, while creation at vertex $\mathrm A$ has an energy deficit
$\mu-\lambda$, so its time integral is suppressed by $e^{-\pi(\mu-\lambda)}$.
The contribution from this path is therefore exponentially suppressed
in both regions.

The annihilation--annihilation path shown in figure~\ref{fig:same-branch-suppression}
allows both vertices to be resonant for $0\leq\lambda<\mu$.
It nevertheless inherits a suppression factor $e^{-\pi\mu}$ from the coefficient
of $|1,1\rangle_L$ in the BD expansion~\eqref{eq:bd-late-time-number-state}.
For $\lambda>\mu$, annihilation at vertex $\mathrm B$ again releases
energy $\mu$, insufficient to return $\lambda$ to the background.
Its time integral is therefore suppressed by $e^{-\pi(\lambda-\mu)}$,
which combines with the initial-state factor $e^{-\pi\mu}$ to give
$e^{-\pi\lambda}$ overall.

The remaining two paths involve creation at vertex $\mathrm B$,
requiring energy $\mu$ to create the heavy particle and energy $\lambda$
to be returned to the background, so the vertex time integral is
suppressed by $e^{-\pi(\lambda+\mu)}$.
These paths also carry suppression from the BD expansion coefficients
and are therefore more strongly suppressed.

\subsection{Comparison with a helical chemical potential}
\label{sec:helical-chemical-potential-comparison}

The preceding analysis distinguishes two sources of exponential suppression:
the BD expansion coefficients and the vertex time integrals.
Using this distinction, we now compare our scalar model with the
massive-vector exchange studied in ref.~\cite{QinXianyu:2023Helical},
where a helical chemical potential enhances the tree-level four-point signal.
This comparison highlights the different mechanisms through which the
chemical potential enhances particle production in the two models.

In the vector model, an axion-type coupling
$\phi F_{\mu\nu}\widetilde F^{\mu\nu}$ generates the vector chemical potential,
where $F_{\mu\nu}$ is the field strength and $\widetilde F^{\mu\nu}$ its dual.
The transverse modes satisfy
\begin{equation}
v_{h,k}''+
\left[k^2+2h\,a\kappa k+a^2m_V^2\right]v_{h,k}=0,
\label{eq:helical-vector-mode}
\end{equation}
where $h=\pm1$, $m_V$ is the vector mass, and
$\kappa\equiv\dot\phi_0/\Lambda_V$, with $\Lambda_V$ the coupling scale
in the normalization of ref.~\cite{QinXianyu:2023Helical}.
The late-time expansion is
\begin{equation}
v_{h,k}\simeq A_h f_k^{(V)}+B_h f_k^{(V)*},
\qquad
f_k^{(V)}(\eta)
=\frac{(-\eta)^{1/2}(-k\eta)^{i\nu}}{\sqrt{2\nu}},
\qquad
\nu\equiv\sqrt{m_V^2-\frac14}>0,
\label{eq:helical-vector-late-time-modes}
\end{equation}
with $|A_h|^2-|B_h|^2=1$.
At fixed $m_V$, the asymptotic frequency $\nu$ is independent of $\kappa$, while the Bogoliubov coefficients $A_h$ and $B_h$ depend on it.

The normalized modes in ref.~\cite{QinXianyu:2023Helical} give
\begin{equation}
\left|\frac{B_h}{A_h}\right|^2
=
e^{-2\pi\nu}
\frac{\cosh[\pi(\nu-h\kappa)]}
     {\cosh[\pi(\nu+h\kappa)]}.
\label{eq:helical-vector-pair-coefficients}
\end{equation}
As in~\eqref{eq:bd-late-time-number-state}, this ratio determines the
relative suppression for each additional pair in the BD expansion,
now pairing vector quanta of opposite momenta and the same helicity.
For $\kappa>0$, the enhanced helicity $h=-1$ has
$|B_-/A_-|\simeq e^{-\pi(\nu-\kappa)}$ when $\nu-\kappa\gg1$,
instead of $e^{-\pi\nu}$ at zero chemical potential.
The relative coefficient for each additional pair is therefore
exponentially enhanced by $e^{\pi\kappa}$, alleviating the suppression
of the higher-particle-number components.

We next examine the vertex time integrals.
In the collapsed late-time limit, the vector modes oscillate with
frequency $\nu$, and the exchange couplings in
ref.~\cite{QinXianyu:2023Helical} contain no additional rapid oscillatory phase.
The annihilation condition remains $E_{\mathrm{light}}=\nu$, where
$E_{\mathrm{light}}$ is the total physical energy of the external scalar pair.
The corresponding creation process has no driving frequency to balance
$\nu+E_{\mathrm{light}}$.
These resonance conditions therefore remain unchanged as $\kappa$ is varied.

In the vector model, the chemical potential changes the Bogoliubov coefficients that enter both the local and nonlocal parts of the propagator. Both signals can therefore be exponentially enhanced for the favored helicity.
In our scalar model, by contrast, these coefficients remain unchanged at fixed $\mu$, and resonant production instead removes the exponential suppression of the relevant vertex integrals.
This makes the leading local signal unsuppressed for $\lambda>\mu$,
but the nonlocal signal retains the factor $|B/A|=e^{-\pi\mu}$,
corresponding to the relative suppression of each additional
particle--antiparticle pair in the BD expansion~\eqref{eq:bd-late-time-number-state}.

\usetikzlibrary{arrows.meta}
\begingroup

\section{Formal verification of the clock signals in Lean}
\label{sec:lean}

We use Lean to verify the clock signals from soft heavy-field exchange
in the collapsed and external single-soft limits of the trispectrum
and in the squeezed limit of the bispectrum.\footnote{The accompanying Lean code is available on GitHub as \href{https://github.com/xingkaizhang77-sketch/scalar-trispectrum-lean/releases/tag/v1.0.1}{\emph{Cosmological Collider Signals from Scalar Exchange}~v1.0.1}. The main theorem
is \texttt{MWZ.ScalarExchange.clock\_signals}.} For finite $\lambda$ and
$\mu$, we recover~\mbox{\eqref{eq:b-collapsed-local}\,$+$\,\eqref{eq:b-collapsed-nonlocal}},
\eqref{eq:app-external-soft-total-signal} and~\eqref{eq:app-bispectrum-total-signal}
at leading order in the soft momentum. Their large-parameter limits give~\eqref{eq:collapsed-total-clock},
\eqref{eq:single-soft-total} and~\eqref{eq:app-bispectrum-large-parameter-signal},
respectively.

\subsection{From the action to the time integrals}
\label{sec:lean-action}

Figure~\ref{fig:lean-action} summarizes the derivation from the action to the time integrals.
Lean first verifies that the field redefinition maps the original action~\eqref{eq:original-lagrangian} to the rotated action~\eqref{eq:rotated-lagrangian}.
It then checks the expressions for the free SK propagators in~\eqref{eq:contour-propagators}--\eqref{eq:external-propagators} and the interaction vertices in~\eqref{eq:mixing-interactions}--\eqref{eq:quartic-interactions}.
Finally, it constructs the tree-level SK integrals by performing Wick contractions in the Dyson expansion, retaining terms of order $\alpha^2/\Lambda^4$ for the trispectrum and $\alpha^2/\Lambda^3$ for the bispectrum.

\begin{figure}
\centering
\normalcolor
\input{figures/current/lean-action.tex}

\caption{From the action to the tree-level SK integrals. The pale yellow box marks the starting point and the gold arrows indicate the inputs at each step. Blue boxes show intermediate results and green boxes show the outputs of each stage.}
\label{fig:lean-action}
\end{figure}
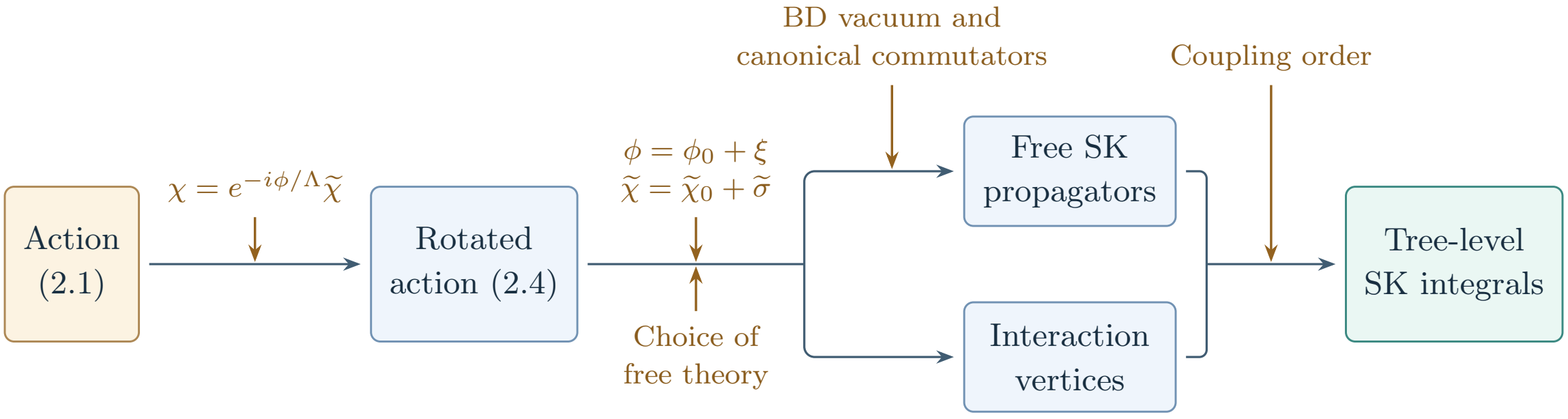

\subsection{From the time integrals to the clock signals}
\label{sec:lean-integrals}

Figure~\ref{fig:lean-signals} summarizes the derivation of the clock signals from the tree-level SK integrals.
For each channel and soft limit, Lean first identifies the integrals in which an internal heavy-field propagator carries the specified soft momentum.
We apply the boundary prescriptions at fixed nonzero momenta and then extract the target oscillations at leading order in the soft momentum.
Lean verifies that the resulting signals agree with the expressions in appendices~\ref{app:local-nonlocal-clock-signals}--\ref{app:bispectrum}.
Finally, it checks the leading terms as $\lambda,\mu\to\infty$ with $0<\mu/\lambda<1$ fixed.

\begin{figure}
\centering
\normalcolor
\input{figures/current/lean-signals.tex}

\caption{From the tree-level SK integrals to the clock signals at finite $\lambda$ and $\mu$ and their leading large-parameter limits. The color coding is the same as in figure~\ref{fig:lean-action}. The \emph{target oscillations} are the contributions from the soft heavy-field propagator that are periodic in the logarithms of momentum ratios. For the \emph{boundary prescriptions}, we use the BD $i\epsilon$ prescription in the infinite past and, where necessary, take the late-time finite parts of the vertex integrals as in appendix~\ref{sec:app-late-time-integrals}.}
\label{fig:lean-signals}
\end{figure}
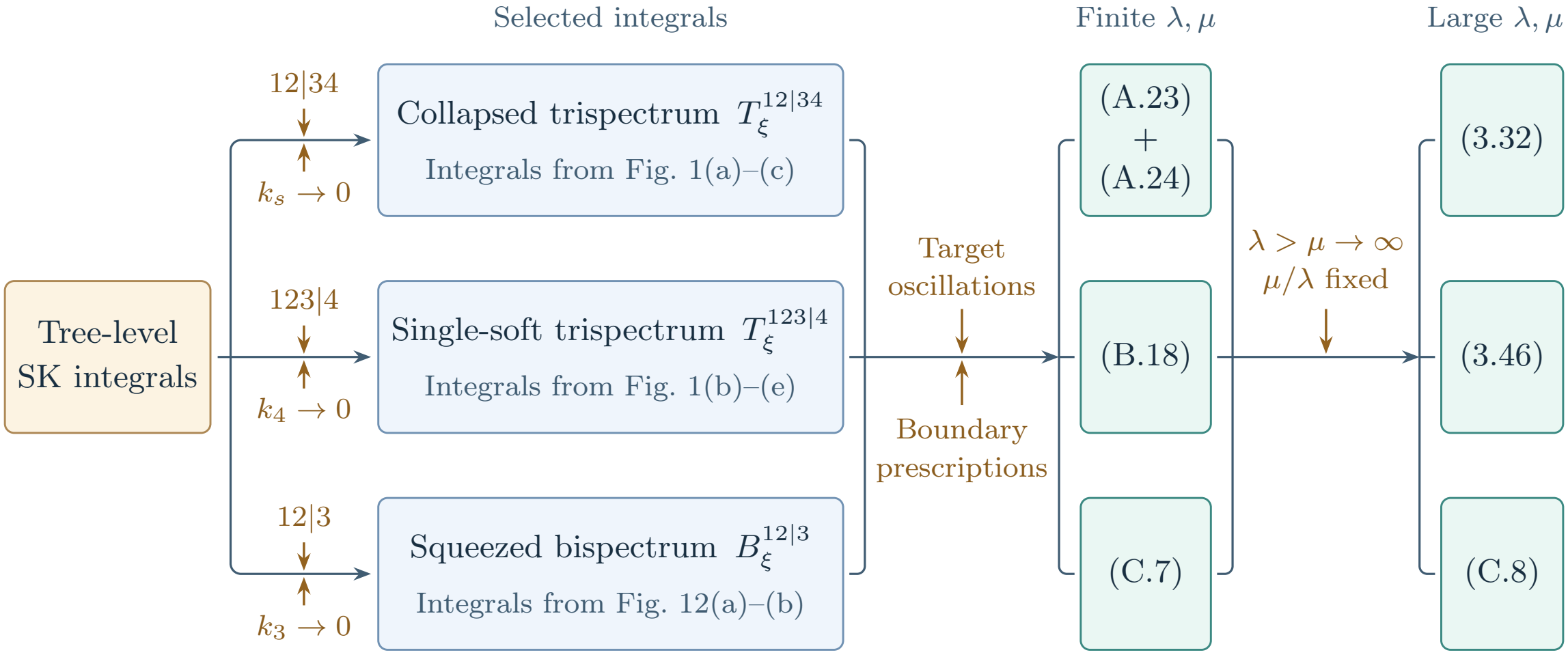
\par\endgroup

\section{Conclusions and outlook}
\label{sec:conclusions}

We have studied the clock signals of a heavy complex scalar in the primordial trispectrum. The rolling inflaton generates a chemical potential for the heavy scalar, facilitating resonant particle production in the presence of a linear $U(1)$-breaking term. In the collapsed and external single-soft limits, the leading signals oscillate in $\ln(k_{34}/k_{12})$ and $\ln(k_{123}/k_4)$, respectively, with a common frequency $\lambda-\mu$. For $\lambda>\mu$, both signals are free of exponential suppression. A further advantage of this model is its parametrically large signal-to-background ratio, which could improve the prospects for detecting heavy particles. We estimate that the EFT background induced by the same heavy scalar is typically suppressed by $\mathcal O(\lambda^{-5})$ relative to the leading clock signal in the trispectrum.\footnote{This estimate assumes $\lambda>\mu\gg1$ and $\lambda^2-M_{\mathrm{eff}}^2\sim\lambda^2$, with fixed nonzero $c$ and fixed momentum ratios. Even at the dips in figure~\ref{fig:clock-amplitudes-mass-scan}, the background remains parametrically suppressed. For $c=0.5$, the background-to-signal ratio scales as $\lambda^{-3}$ and $\lambda^{-4}$ at the zeros of~\eqref{eq:mass-amplitude-collapsed} and~\eqref{eq:mass-amplitude-single-soft}, respectively.}

Determining the size of these oscillations requires summing all tree diagrams at the same order in the couplings. For general $c$, the four-point function receives contributions at order $\alpha^2/\Lambda^4$ from diagrams with two, three, and four vertices. In both soft limits, these contributions can partially cancel, reducing the oscillation amplitude. We find a related effect in the squeezed bispectrum. There, the three-vertex diagram contributes at the same order as the two-vertex exchange and reduces the leading oscillation amplitude over much of the mass range we examined. {In each of the three configurations, the clock-signal amplitude can dip sharply as the effective mass varies, making the heavy scalar harder to detect near these minima. In particular, the dips in the collapsed trispectrum and the squeezed bispectrum occur at nearly the same effective mass.}

We showed how the same resonance appears in the two descriptions. In the original variables, the heavy-field modes carry the phase associated with the chemical potential, whereas in the rotated variables this phase appears in the interaction vertices. We also identified two sources of exponential suppression, one in the vertex time integrals and the other in the coefficients of the Bunch--Davies state in the late-time particle basis. For $\lambda>\mu$, the chemical potential removes the vertex suppression through resonant particle production, leaving the leading local signal unsuppressed. The nonlocal signal remains suppressed by $e^{-\pi\mu}$ because it requires an additional particle--antiparticle pair in the initial state.

{An open question is how best to disentangle the effective mass of the heavy scalar from the chemical potential.} In principle, the oscillations of the nonlocal signal in the soft internal momentum allow a direct determination of $\mu$. Their exponential suppression, however, makes such a measurement challenging. {The dominant clock signals in both soft limits of the trispectrum and in the squeezed bispectrum share the frequency $\lambda-\mu$. It would be interesting to investigate to what extent a joint analysis of their amplitudes and phases can lift this degeneracy. The dependence of the external single-soft amplitude on the hard-triangle shape may provide additional information. Going beyond the soft limits could further constrain the two parameters (see section~5 of ref.~\cite{BodasKumarSundrum:2021Scalar} for a related discussion of the bispectrum).} The full shape would also provide a basis for constructing templates for observational searches over a wider range of momentum configurations.

{Our experience with Lean raises a broader question. How much of a derivation belongs in a physics paper? In the present case, readers can use the accompanying proofs to check that the predicted clock signals follow from the stated assumptions without having to enumerate the diagrams or evaluate the time integrals themselves. More generally, machine-checkable proofs could give authors greater freedom to focus on the steps that illuminate the physics, while allowing readers to explore the derivation in as much detail as they wish.}

\acknowledgments
We thank Zhehan Qin, Xiangwei Wang and Yunke Zhao for helpful discussions. We acknowledge the use of ARC~\cite{MaWangZhang:2026ARC} and OpenAI Codex for assistance with some calculations and manuscript preparation. YM is supported by the Hong Kong PhD Fellowship Scheme (HKPFS) of the Research Grants Council (RGC) of Hong Kong. YW and XZ are supported in part by the RGC Research Fellow Grant RFS2425-6S02.

\appendix\section{Local and nonlocal clock signals in the collapsed trispectrum}
\label{app:local-nonlocal-clock-signals}

We use the momentum conventions of section~\ref{sec:local-clock}. In the collapsed limit, we calculate both the local and nonlocal clock signals to leading order in the soft internal momentum $k_s$. We retain both late-time branches of the exchanged heavy field and evaluate the vertex integrals without assuming $\mu\gg1$ or $|\lambda\pm\mu|\gg1$. In subsection~\ref{sec:app-late-time-integrals} we consider $c=1$, where only diagram $(a_1)$ contributes. In subsection~\ref{sec:app-b-collapsed} we include all contributions from diagram classes $(a)$--$(c)$ for general $c$.

\subsection{Collapsed signals at \texorpdfstring{$c=1$}{c=1}}
\label{sec:app-late-time-integrals}

For diagram \((a_1)\), the late-time propagator in~\eqref{eq:heavy-propagator-local-nonlocal} separates the local and nonlocal contributions. We write \(R\equiv k_{34}/k_{12}\) and \(X\equiv k_s^2/(k_{12}k_{34})\), and define \(w_\pm\equiv\lambda\pm\mu\), allowing \(\lambda\) to lie on either side of \(\mu\). For the orientation shown in diagram \((a_1)\), the interactions at vertices \(\mathrm A\) and \(\mathrm B\) are proportional to \((-\eta_1)^{i\lambda}\xi^2\widetilde\sigma\) and \((-\eta_2)^{-i\lambda}\xi^2\widetilde\sigma^\dagger\), respectively. This orientation gives the four oscillatory structures
\begin{equation}
R^{iw_-},\qquad
R^{iw_+},\qquad
R^{i\lambda}X^{i\mu},\qquad
R^{i\lambda}X^{-i\mu}.
\label{eq:app-clock-structures}
\end{equation}
The first two arise from \(D_{+-}^{\mathrm{loc}}\), while the last two arise from \(D_{+-}^{\mathrm{nonloc}}\). 

As discussed in section~\ref{sec:direct-scalar-exchange}, the late-time divergences cancel upon summing all contributions at the same perturbative order. Below, we evaluate the finite parts of the vertex integrals by analytic continuation, with the BD \(i\epsilon\) prescription in the infinite past. Using the integration variables introduced for~\eqref{eq:direct-nonderivative-integral}, each nonderivative vertex involves an integral of the form
\begin{equation}
\int_0^\infty dx\,
x^{-5/2+iw}
\left(1+i\mathsf a x-\frac{x^2}{4}\right)e^{-i\mathsf a x}
=e^{-i\mathsf a\pi/4+\mathsf a\pi w/2}\,
\mathcal J(w),
\qquad \mathsf a=\pm1,
\label{eq:app-vertex-integral}
\end{equation}
where
\begin{equation}
\mathcal J(w)
=-\frac14\frac{iw+5/2}{iw-3/2}
\Gamma\!\left(\frac12+iw\right).
\label{eq:app-vertex-gamma}
\end{equation}
This result includes contributions from all three terms in the external-leg polynomial, whereas the main-text calculation keeps only the quadratic term. The squared modulus is
\begin{equation}
|\mathcal J(w)|^2
=\frac{\pi}{16\cosh(\pi w)}\frac{w^2+25/4}{w^2+9/4}
\simeq\frac{\pi}{8}e^{-\pi|w|},
\qquad |w|\gg1.
\label{eq:app-vertex-modulus}
\end{equation}
In the large-frequency limit \(|w|\gg1\), the squared modulus \(|\mathcal J(w)|^2\) therefore decays exponentially as \(e^{-\pi|w|}\).

We also define the complex coefficient entering the nonlocal terms,
\begin{equation}
\mathcal J_\times
\equiv 2^{-2i\mu}\frac{\Gamma(-i\mu)}{\Gamma(i\mu)}
\mathcal J(w_+)\mathcal J(w_-)^*.
\label{eq:app-nonlocal-coefficient}
\end{equation}
For \(|w_\pm|\gg1\), its magnitude is
\begin{equation}
|\mathcal J_\times|
=|\mathcal J(w_+)|\,|\mathcal J(w_-)|
\simeq\frac{\pi}{8}e^{-\frac{\pi}{2}(|w_+|+|w_-|)}
=\frac{\pi}{8}e^{-\pi\max\{\lambda,\mu\}}.
\label{eq:app-nonlocal-modulus}
\end{equation}

Finally, we define the common prefactor
\begin{equation}
\mathcal N\equiv
\frac{\alpha^2(k_{12}k_{34})^{3/2}}
{32\mu\Lambda^4\prod_{i=1}^4k_i^3\,(1-e^{-2\pi\mu})}.
\label{eq:app-common-prefactor}
\end{equation}

\subsubsection*{Contributions from opposite SK branches}
\label{sec:app-opposite-branches}

With one vertex on each SK branch, the time integrals for the \(+-\) and \(-+\) contributions factorize and can be evaluated using~\eqref{eq:app-vertex-integral}.

With \(\widetilde\sigma\) at vertex \(\mathrm A\) and \(\widetilde\sigma^\dagger\) at vertex \(\mathrm B\), the \(+-\) clock contribution is
\begin{equation}
\begin{aligned}
T_{(a_1),+-}^{12|34,\rightarrow}
={}&
\mathcal N e^{\pi(\lambda-\mu)}
\Bigl[
|\mathcal J(w_-)|^2R^{iw_-}
+|\mathcal J(w_+)|^2R^{iw_+}
\\
&\qquad
+R^{i\lambda}
\bigl(
\mathcal J_\times X^{i\mu}
+\mathcal J_\times^*X^{-i\mu}
\bigr)
\Bigr].
\end{aligned}
\label{eq:app-opposite-plus-minus}
\end{equation}
For the same heavy-field orientation, the \(-+\) contribution follows from the \(+-\) result by complex conjugation and the replacement \(\lambda\to-\lambda\) at fixed \(\mu\). Using~\eqref{eq:app-opposite-plus-minus}, we obtain
\begin{equation}
T_{(a_1),-+}^{12|34,\rightarrow}(\lambda)
=
\left[
T_{(a_1),+-}^{12|34,\rightarrow}(-\lambda)
\right]^*
= e^{-2\pi\lambda}
T_{(a_1),+-}^{12|34,\rightarrow}(\lambda).
\label{eq:app-opposite-minus-plus}
\end{equation}

The contributions with the reversed heavy-field orientation follow from
\begin{equation}
T_{(a_1),\mathsf a\mathsf b}^{12|34,\leftarrow}
=
\left(
T_{(a_1),-\mathsf a,-\mathsf b}^{12|34,\rightarrow}
\right)^*.
\label{eq:app-reversed-orientation}
\end{equation}
These relations determine all opposite-branch contributions.

The exponential suppression can be read directly from the analytic vertex integrals. Combining the explicit exponential in~\eqref{eq:app-vertex-integral} with the large-\(|w|\) behavior in~\eqref{eq:app-vertex-modulus}, the magnitude of a vertex time integral contains the factor
\begin{equation}
\exp\!\left[\frac{\pi}{2}\bigl(\mathsf a w-|w|\bigr)\right].
\label{eq:app-vertex-suppression}
\end{equation}
For \(\mathsf a=+1\), the integral is unsuppressed when \(w>0\), whereas it carries \(e^{-\pi|w|}\) when \(w<0\). Thus, the creation integral with \(w=w_-\) becomes unsuppressed for \(\lambda>\mu\), while the annihilation integral with \(w=w_+\) is unsuppressed in both parameter regions.

Combining these vertex factors with the late-time propagator coefficients gives the suppression factors summarized in table~\ref{tab:app-opposite-suppression}.

\begin{table}[htbp]
\centering
\renewcommand{\arraystretch}{1.25}
\begin{tabular}{c|cccc}
\hline
& \(R^{iw_-}\) & \(R^{iw_+}\) & \(R^{i\lambda}X^{i\mu}\) & \(R^{i\lambda}X^{-i\mu}\)
\\ \hline
\(\lambda>\mu\)
& \(1\) & \(e^{-2\pi\mu}\) & \(e^{-\pi\mu}\) & \(e^{-\pi\mu}\)
\\[2pt]
\(0\leq\lambda<\mu\)
& \(e^{-2\pi(\mu-\lambda)}\) & \(e^{-2\pi\mu}\)
& \(e^{-\pi(2\mu-\lambda)}\) & \(e^{-\pi(2\mu-\lambda)}\)
\\ \hline
\end{tabular}
\caption{Leading exponential suppression factors of the four terms in~\eqref{eq:app-opposite-plus-minus}, for \(\mu\gg1\) and \(|\lambda-\mu|\gg1\). Algebraic prefactors are omitted.}
\label{tab:app-opposite-suppression}
\end{table}

The columns correspond to the creation--creation, annihilation--annihilation, and two mixed paths in figure~\ref{fig:opposite-branch-suppression}, respectively. They reproduce the suppression factors inferred from the particle processes in section~\ref{sec:particle-processes-suppression}. For \(\lambda>\mu\), the creation--creation term is unsuppressed, while the nonlocal terms retain \(e^{-\pi\mu}\). At \(\lambda=0\), all four terms carry \(e^{-2\pi\mu}\).

\subsubsection*{Contributions from the same SK branch}
\label{sec:app-same-branch}

We next consider the \(++\) and \(--\) contributions. For \(R>1\), we decompose \(D_{++}\) as
\begin{equation}
D_{++}(\eta_1,\eta_2)
=D_{+-}(\eta_1,\eta_2)
+\theta(\eta_1-\eta_2)
\left[D_{-+}(\eta_1,\eta_2)-D_{+-}(\eta_1,\eta_2)\right].
\label{eq:app-same-propagator-large-R}
\end{equation}
The nonlocal terms cancel in \(D_{-+}^{\mathrm{nonloc}}-D_{+-}^{\mathrm{nonloc}}\), while the local terms \(D_{-+}^{\mathrm{loc}}-D_{+-}^{\mathrm{loc}}\) give a time-ordered correction whose expansion in \(R^{-1}\) contains no oscillatory powers. The clock contribution therefore follows from the factorized term, consistent with the signal cutting rule discussed in refs.~\cite{TongWangZhu:2022CuttingRule,QinXianyu:2023Helical}.

In the factorized \(D_{+-}(\eta_1,\eta_2)\) term, each vertex time is integrated independently over \((-\infty,t_f)\). The resulting contribution corresponds to the in-in expression in eq.~\eqref{eq:same-branch-factorized-state-evolution}, involving the operator product \(U_{\mathrm B}^{(1)}U_{\mathrm A}^{(1)}\). Using~\eqref{eq:app-vertex-integral}, we obtain
\begin{equation}
\begin{aligned}
T_{(a_1),++}^{12|34,\rightarrow}
={}&i\mathcal N\Bigl[
|\mathcal J(w_-)|^2R^{iw_-}
+e^{-2\pi\mu}|\mathcal J(w_+)|^2R^{iw_+}
\\
&\qquad
+R^{i\lambda}\bigl(
\mathcal J_\times X^{i\mu}
+e^{-2\pi\mu}\mathcal J_\times^*X^{-i\mu}
\bigr)\Bigr],
\qquad R>1.
\end{aligned}
\label{eq:app-same-plus-plus}
\end{equation}

For \(R<1\), the corresponding decomposition is
\begin{equation}
D_{++}(\eta_1,\eta_2)
=D_{-+}(\eta_1,\eta_2)
+\theta(\eta_2-\eta_1)
\left[D_{+-}(\eta_1,\eta_2)-D_{-+}(\eta_1,\eta_2)\right].
\label{eq:app-same-propagator-small-R}
\end{equation}
The time-ordered correction now has an expansion in \(R\) without clock terms. The clock contribution follows from the \(R>1\) result in~\eqref{eq:app-same-plus-plus} by replacing \(R\to R^{-1}\) and \(\lambda\to-\lambda\) at fixed \(\mu\):
\begin{equation}
T_{(a_1),++}^{12|34,\rightarrow}(\lambda,R)
=
T_{(a_1),++}^{12|34,\rightarrow}(-\lambda,R^{-1}),
\qquad R<1.
\label{eq:app-same-small-R}
\end{equation}
For the same heavy-field orientation, the \(--\) contribution follows by complex conjugation and the replacement \(\lambda\to-\lambda\) at fixed \(\mu\):
\begin{equation}
T_{(a_1),--}^{12|34,\rightarrow}(\lambda,R)
=
\left[
T_{(a_1),++}^{12|34,\rightarrow}(-\lambda,R)
\right]^*.
\label{eq:app-same-minus-minus}
\end{equation}
The reversed heavy-field orientation is obtained using~\eqref{eq:app-reversed-orientation}.

The large-frequency limits in~\eqref{eq:app-vertex-modulus} and~\eqref{eq:app-nonlocal-modulus} give the suppression factors listed in table~\ref{tab:app-same-suppression}. For the \(++\), \(R>1\) contribution, the four columns correspond to the creation--annihilation, annihilation--creation, annihilation--annihilation, and creation--creation paths in figure~\ref{fig:same-branch-suppression}, respectively. They reproduce the combined suppression factors obtained in section~\ref{sec:particle-processes-suppression} from the BD expansion coefficients and the vertex time integrals.

\begin{table}[htbp]
\centering
\renewcommand{\arraystretch}{1.25}
\begin{tabular}{c|cccc}
\hline
& \(R^{iw_-}\) & \(R^{iw_+}\) & \(R^{i\lambda}X^{i\mu}\) & \(R^{i\lambda}X^{-i\mu}\)
\\ \hline
\(\lambda>\mu\)
& \(e^{-\pi(\lambda-\mu)}\) & \(e^{-\pi(\lambda+3\mu)}\)
& \(e^{-\pi\lambda}\) & \(e^{-\pi(\lambda+2\mu)}\)
\\[2pt]
\(0\leq\lambda<\mu\)
& \(e^{-\pi(\mu-\lambda)}\) & \(e^{-\pi(\lambda+3\mu)}\)
& \(e^{-\pi\mu}\) & \(e^{-3\pi\mu}\)
\\ \hline
\end{tabular}
\caption{Leading exponential suppression factors of the four terms in~\eqref{eq:app-same-plus-plus}, for \(\mu\gg1\) and \(|\lambda-\mu|\gg1\). Algebraic prefactors are omitted.}
\label{tab:app-same-suppression}
\end{table}

\subsubsection*{Summed signals}
\label{sec:app-summed-signals}

Summing over all four SK assignments and both heavy-field orientations gives the local contribution
\begin{equation}
\begin{aligned}
T_{(a_1)}^{12|34,\mathrm{loc}}
=2\mathcal N\Bigl\{&
|\mathcal J(w_-)|^2
\Bigl[
\bigl(e^{\pi w_-}+e^{-\pi w_+}\bigr)\cos(w_-\ln R)
\\
&\hspace{28mm}
-\bigl(1-e^{-2\pi\mu}\bigr)\sin(w_-|\ln R|)
\Bigr]
\\
+{}&
|\mathcal J(w_+)|^2
\Bigl[
\bigl(e^{\pi w_-}+e^{-\pi w_+}\bigr)\cos(w_+\ln R)
\\
&\hspace{28mm}
+\bigl(1-e^{-2\pi\mu}\bigr)\sin(w_+|\ln R|)
\Bigr]
\Bigr\}.
\end{aligned}
\label{eq:app-summed-local}
\end{equation}
The cosine terms come from opposite SK branches, while the sine terms come from the same-branch contributions. The absolute value of $\ln R$ combines the expressions for $R>1$ and $R<1$, making the symmetry under exchange of the two external pairs manifest.\footnote{The apparent cusp at $R=1$ arises from joining the factorized results for $R>1$ and $R<1$. Although the time-ordered corrections carry no clock signal, they cancel this cusp in the full correlator (see also ref.~\cite{TongWangZhu:2022CuttingRule}).} The nonlocal contribution is
\begin{equation}
\begin{aligned}
T_{(a_1)}^{12|34,\mathrm{nonloc}}
={}&4\mathcal N\cos(\lambda\ln R)
\\
&\times\operatorname{Re}\!\left[
\Bigl(e^{\pi w_-}+e^{-\pi w_+}+i\bigl(1-e^{-2\pi\mu}\bigr)\Bigr)
\mathcal J_\times X^{i\mu}
\right].
\end{aligned}
\label{eq:app-summed-nonlocal}
\end{equation}

For $\lambda>\mu\gg1$ with $\lambda-\mu\gg1$, the large-frequency limits in~\eqref{eq:app-vertex-modulus} and~\eqref{eq:app-nonlocal-modulus} give
\begin{equation}
\begin{aligned}
T_{(a_1)}^{12|34,\mathrm{loc}}
\simeq &\frac{\pi\mathcal N}{4}\Bigl\{
\bigl(1+e^{-2\pi\lambda}\bigr)
\Bigl[\cos(w_-\ln R)
+e^{-2\pi\mu}\cos(w_+\ln R)\Bigr]
\\
&-\bigl(1-e^{-2\pi\mu}\bigr)
\Bigl[e^{-\pi(\lambda-\mu)}\sin(w_-|\ln R|)
-e^{-\pi(\lambda+\mu)}\sin(w_+|\ln R|)\Bigr]
\Bigr\}.
\end{aligned}
\label{eq:app-summed-local-large-frequency}
\end{equation}
For $\lambda>\mu$, the leading local term proportional to $\cos[(\lambda-\mu)\ln R]$ is unsuppressed and comes from opposite SK branches, reproducing the stationary-phase result~\eqref{eq:direct-nonderivative-clock-result}. The remaining local terms, including all same-branch contributions, are exponentially suppressed, consistent with the energy considerations in section~\ref{sec:particle-processes-suppression}.

The nonlocal contribution becomes
\begin{equation}
\begin{aligned}
T_{(a_1)}^{12|34,\mathrm{nonloc}}
\simeq{}&\frac{\pi\mathcal N}{2}\cos(\lambda\ln R)
\\
&\times\operatorname{Re}\!\left\{
\left[
 e^{-\pi\mu}\bigl(1+e^{-2\pi\lambda}\bigr)
+i\,e^{-\pi\lambda}\bigl(1-e^{-2\pi\mu}\bigr)
\right]
\frac{\mathcal J_\times}{|\mathcal J_\times|}X^{i\mu}
\right\}.
\end{aligned}
\label{eq:app-summed-nonlocal-large-frequency}
\end{equation}
Here $\mathcal J_\times/|\mathcal J_\times|$ retains the phase defined by~\eqref{eq:app-nonlocal-coefficient}. All nonlocal contributions are exponentially suppressed. For $\lambda>\mu$, the least suppressed contribution comes from opposite SK branches and carries a factor $e^{-\pi\mu}$. For $0\leq\lambda<\mu$, the same-branch contribution carries this factor and dominates the sum, as follows from~\eqref{eq:app-summed-nonlocal} and~\eqref{eq:app-nonlocal-modulus}. The full SK sum therefore confirms the nonlocal suppression discussed in section~\ref{sec:direct-scalar-exchange}.

\subsection{Collapsed signals for general \texorpdfstring{$c$}{c}}
\label{sec:app-b-collapsed}

Following section~\ref{sec:scalar-exchange-mixing}, we use the EOMs and IBP to reduce the clock contributions from diagrams $(b)$ and $(c)$ to the direct-exchange integral. For each hard internal line, the same-branch propagators $D_{++}$ and $D_{--}$ satisfy an inhomogeneous equation. Its delta-function source sets the two vertex times equal. In diagram $(b)$, this merges B with C. In diagram $(c)$, it merges A with C and B with D. The reduction itself requires neither $\mu\gg1$ nor $|\lambda\pm\mu|\gg1$. Taking these limits simply gives shorter expressions for the coefficients multiplying the direct-exchange integral.

Corresponding to the coefficients in section~\ref{sec:local-clock}, we introduce $\widehat{\mathcal C}_{\xi^2}(w_\pm)$, $\widehat{\mathcal C}_{(\partial\xi)^2}(w_\pm)$, $\widehat{\mathcal M}_{\xi}(w_\pm)$, and $\widehat{\mathcal M}_{\dot\xi}(w_\pm)$, where the hats denote exact expressions obtained without large-parameter approximations. Here $w_\pm=\lambda\pm\mu$ correspond to the two late-time branches $(-\eta)^{\Delta_\pm}$ of the heavy-field mode function, where $\Delta_\pm\equiv 3/2\pm i\mu$. At $w=w_-$, their large-parameter limits reproduce the coefficients in~\eqref{eq:direct-vertex-coefficients}, \eqref{eq:single-mixing-nonderivative-clock-result}, and~\eqref{eq:mixed-derivative-ratio}. Normalizing the vertex integrals to that of the $\xi^2\widetilde\sigma$ interaction in~\eqref{eq:app-vertex-integral}, we obtain
\begin{equation}
\begin{aligned}
\widehat{\mathcal C}_{\xi^2}(w_\pm)&=1,
&\qquad\widehat{\mathcal C}_{(\partial\xi)^2}(w_\pm)
&=-\frac{(1-c)\chi_0^*}{\alpha}\left(w_\pm^2+\frac94\right),
\\
\widehat{\mathcal M}_\xi(w_\pm)&=\frac{2i(1-c)\lambda}{\Delta_\pm},
&\qquad\widehat{\mathcal M}_{\dot\xi}(w_\pm)
&=-\frac{2(1-c)^2\lambda^2\chi_0^*}{\alpha}
\frac{3/2-iw_\pm}{\Delta_\pm}.
\end{aligned}
\label{eq:b-vertex-coefficients}
\end{equation}
The $\widehat{\mathcal M}_\xi$ and $\widehat{\mathcal M}_{\dot\xi}$ coefficients include the two mixing placements within the external inflaton pair, as in the main text. For the Hermitian-conjugate interactions, the terms containing $(-\eta)^{\Delta_\mp}$ carry the complex-conjugate coefficients.

For compactness, we denote the sum of these coefficients by
\begin{equation}
\mathcal V_\pm
\equiv
\widehat{\mathcal C}_{\xi^2}(w_\pm)
+\widehat{\mathcal C}_{(\partial\xi)^2}(w_\pm)
+\widehat{\mathcal M}_\xi(w_\pm)
+\widehat{\mathcal M}_{\dot\xi}(w_\pm)
=c\left[1+\frac{2(1-c)\lambda^2}
{\Delta_\pm(\Delta_\pm-i\lambda)}\right],
\label{eq:b-vertex-multiplier}
\end{equation}
where the second equality uses the background solution~\eqref{eq:background-solution}. Combining the coefficients at both vertices generates diagram classes $(a)$, $(b)$, and $(c)$ through the $\widehat{\mathcal C}\widehat{\mathcal C}$, $\widehat{\mathcal C}\widehat{\mathcal M}$, and $\widehat{\mathcal M}\widehat{\mathcal M}$ terms, respectively.

With $\mathcal J$, $\mathcal J_\times$, and $\mathcal N$ as defined in~\eqref{eq:app-vertex-gamma}, \eqref{eq:app-nonlocal-coefficient}, and~\eqref{eq:app-common-prefactor}, respectively, the complete leading collapsed clock signal is $T_\xi^{12|34}=T_\xi^{12|34,\mathrm{loc}}+T_\xi^{12|34,\mathrm{nonloc}}$, with
\begin{equation}
\begin{aligned}
T_\xi^{12|34,\mathrm{loc}}
=2\mathcal N\sum_{\pm}
\left|\mathcal V_\pm\mathcal J(w_\pm)\right|^2
\Bigl[
&\bigl(e^{\pi w_-}+e^{-\pi w_+}\bigr)\cos(w_\pm\ln R)
\\
&\pm\bigl(1-e^{-2\pi\mu}\bigr)\sin(w_\pm|\ln R|)
\Bigr],
\end{aligned}
\label{eq:b-collapsed-local}
\end{equation}
and
\begin{equation}
T_\xi^{12|34,\mathrm{nonloc}}
=4\mathcal N\operatorname{Re}\!\left[
\Bigl(e^{\pi w_-}+e^{-\pi w_+}+i\bigl(1-e^{-2\pi\mu}\bigr)\Bigr)
\mathcal V_+\mathcal V_-^*\mathcal J_\times X^{i\mu}
\right]\cos(\lambda\ln R).
\label{eq:b-collapsed-nonlocal}
\end{equation}
These expressions include all SK branches and both heavy-field orientations. The absolute value $|\ln R|$ combines the local contributions for $R>1$ and $R<1$.

At $c=1$, $\mathcal V_\pm=1$, so~\eqref{eq:b-collapsed-local} and~\eqref{eq:b-collapsed-nonlocal} reduce to~\eqref{eq:app-summed-local} and~\eqref{eq:app-summed-nonlocal}, respectively. At $c=0$, both vertex factors vanish. For general $c$, the vertex factors $\mathcal V_\pm$ modify the algebraic prefactors while leaving the exponential suppression factors of both signals unchanged.

Figure~\ref{fig:collapsed-clock-components} shows the four clock amplitudes as functions of $M_{\rm eff}/H$ for $\lambda/H=40$ and $\alpha/\Lambda=0.05\lambda$. The blue curve shows the amplitude of the difference-frequency local component $R^{i(\lambda-\mu)}$. Below the threshold $\mu=\lambda$, this component escapes exponential suppression because the background supplies enough energy to satisfy the resonance condition~\eqref{eq:chemical-potential-resonance-condition}. Above threshold, the energy deficit $\mu-\lambda$ gives rise to the exponential suppression $e^{-\pi(\mu-\lambda)}$. 

The dashed gold curve, corresponding to the sum-frequency local component $R^{i(\lambda+\mu)}$, bends in the other direction. Below threshold, the leading contribution comes from opposite SK branches and carries $e^{-2\pi\mu}$. Above threshold, the same-branch contribution dominates and carries $e^{-\pi(\mu+\lambda)}$, giving a shallower slope at fixed $\lambda$.

The green curve and the open circles show the amplitudes of the nonlocal components $R^{i\lambda}X^{+i\mu}$ and $R^{i\lambda}X^{-i\mu}$, respectively. Both carry the same leading suppression $e^{-\pi\mu}$ on either side of the threshold. Equations~\eqref{eq:b-collapsed-local} and~\eqref{eq:b-collapsed-nonlocal} show that each nonlocal amplitude is the geometric mean of the two local amplitudes. The green curve and the open circles therefore coincide halfway between the blue and gold curves on the logarithmic scale.

In both panels, the difference-frequency local component $R^{i(\lambda-\mu)}$ dominates throughout the mass range shown. Below threshold, the ratio of its amplitude to each of the other three generally grows with mass. Above threshold, all four amplitudes have the same leading $e^{-\pi\mu}$ dependence at fixed $\lambda$, so their curves are nearly parallel on the logarithmic scale. In panel (b), partial cancellation between diagrams produces a dip in the difference-frequency amplitude for $c=0.5$. Even at this minimum, it remains well above the other three amplitudes.

\begin{figure}
\centering
\input{figures/current/collapsed_clock_component_amplitudes.tex}
\caption{Mass dependence of the four clock amplitudes at leading order in the collapsed limit, obtained from~\eqref{eq:b-collapsed-local} and~\eqref{eq:b-collapsed-nonlocal}. For each component of the dimensionless shape $\mathcal T_\zeta^{12|34}$ defined in~\eqref{eq:dimensionless-curvature-trispectrum}, $t_{\rm osc}^{12|34}$ denotes the oscillation amplitude after the common factor $8R^{3/2}/(1+R)^3$ is removed, as in~\eqref{eq:shape-difference-frequency-collapsed}. The two nonlocal components have equal amplitudes, so the open circles lie on the green curve.}
\label{fig:collapsed-clock-components}
\end{figure}
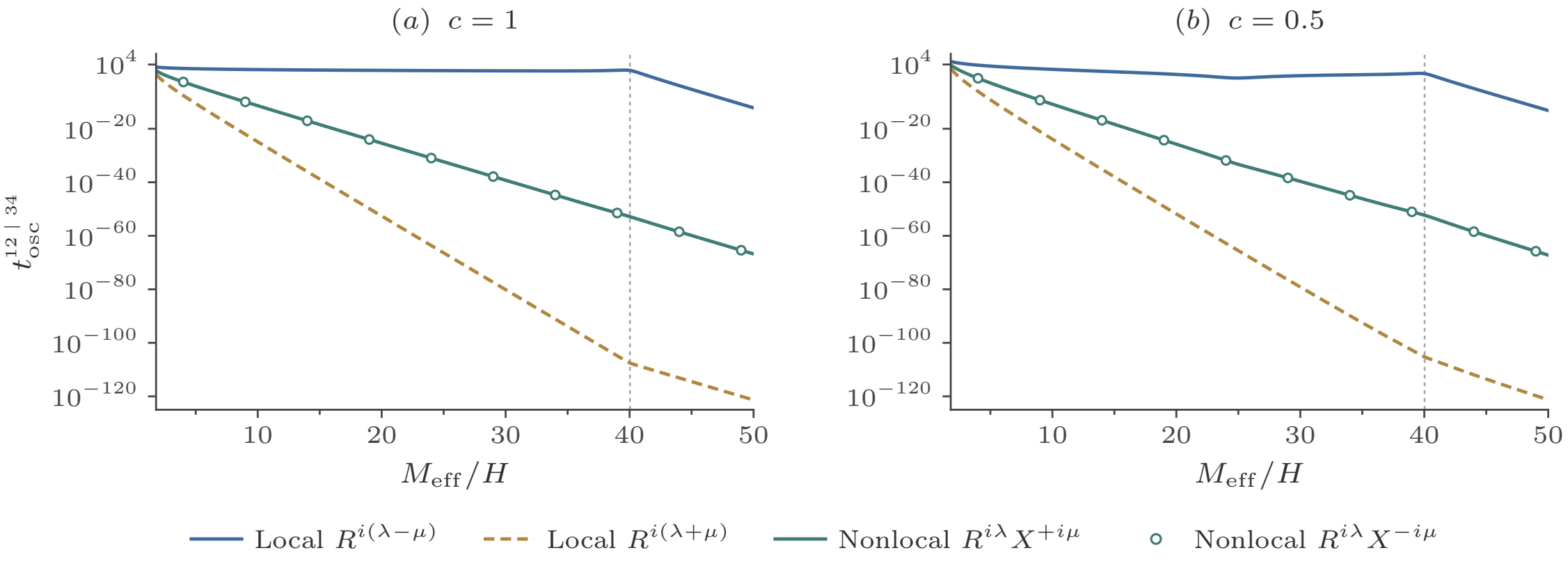\section{Trispectrum oscillations in the external single-soft limit}
\label{app:general-c-clock-signals}

We consider the oscillatory signal in the external single-soft limit of section~\ref{sec:single-soft}. We take $P=k_{123}/k_4$ to be large at fixed hard-momentum ratios $r_j=k_j/k_{123}$. For general $c$, we first evaluate the two-vertex diagram $(d)$ in subsection~\ref{sec:app-external-single-soft-c1}. In subsection~\ref{sec:app-external-single-soft-general-c} we include the three-vertex diagrams $(b)$ and $(e)$ and the four-vertex diagram $(c)$ to obtain the total signal.

\subsection{The two-vertex diagram}
\label{sec:app-external-single-soft-c1}

In diagram $(d)$, the quartic interaction $\xi^3\widetilde\sigma$ at vertex A couples to the soft external leg through the $\xi\widetilde\sigma^\dagger$ and $\dot\xi\widetilde\sigma^\dagger$ mixing interactions at vertex B, as in~\eqref{eq:single-soft-d-integral}. We first evaluate the contribution from $\xi\widetilde\sigma^\dagger$. By the signal cutting rule used in appendix~\ref{sec:app-late-time-integrals}, the factorized Wightman terms of the soft heavy-field propagator give the oscillatory part of the mixed propagator~\eqref{eq:mixed-propagator-definition},
\begin{equation}
\begin{aligned}
\left.\mathcal G_{\mathsf a}^{\xi\widetilde\sigma^\dagger}(k_4;\eta_1)\right|_{\mathrm{osc}}
\simeq \frac{\alpha}{\Lambda}
\int_{-\infty}^{0}\frac{d\eta_2}{(-\eta_2)^{4+i\lambda}}
\Big[&h_{k_4}^{*}(\eta_1)h_{k_4}(\eta_2)K_-(k_4;\eta_2)\\
&-h_{k_4}(\eta_1)h_{k_4}^{*}(\eta_2)K_+(k_4;\eta_2)\Big].
\end{aligned}
\label{eq:app-d-soft-mixing-integral}
\end{equation}
Here $\big|_{\mathrm{osc}}$ denotes the part of the mixed propagator that produces oscillations in $\ln P$. The two terms come from the $-$ and $+$ SK branches at B, respectively. As in section~\ref{sec:single-soft}, the heavy-field mode is in its late-time regime at the quartic vertex A, whereas this need not be the case at the mixing vertex B. We therefore use the late-time expansion~\eqref{eq:heavy-mode-late-time} for $h_{k_4}(\eta_1)$ and its conjugate, and retain the full Hankel mode~\eqref{eq:bd-mode-functions} in the $\eta_2$ integral. We denote the dimensionless coefficients of the two late-time powers by $g_+^{\xi\widetilde\sigma^\dagger}$ and $g_-^{\xi\widetilde\sigma^\dagger}$,
\begin{equation}
\left.\mathcal G_{\mathsf a}^{\xi\widetilde\sigma^\dagger}(k_4;\eta_1)\right|_{\mathrm{osc}}
\simeq \frac{\alpha}{\Lambda}\,k_4^{-3/2+i\lambda}(-\eta_1)^{3/2}
\left[g_+^{\xi\widetilde\sigma^\dagger}(-k_4\eta_1)^{i\mu}+g_-^{\xi\widetilde\sigma^\dagger}(-k_4\eta_1)^{-i\mu}\right].
\label{eq:app-d-soft-mixing-expansion}
\end{equation}
Both coefficients are independent of the SK index $\mathsf a$ at vertex A. We treat the two endpoints of~\eqref{eq:app-d-soft-mixing-integral} as in appendix~\ref{sec:app-late-time-integrals}. For $\eta_2\to-\infty$, we use the BD $i\epsilon$ prescription. For $\eta_2\to0^-$, we define the finite parts of the integrals by analytic continuation. This gives
\begin{equation}
g_\pm^{\xi\widetilde\sigma^\dagger}=-\frac{i\,2^{iw_\mp}\Gamma(\mp i\mu)}{\sqrt{2\pi}\,\Gamma(-i\lambda)}
\cosh\!\left(\frac{\pi w_\mp}{2}-\frac{i\pi}{4}\right)
\frac{\Gamma(\tfrac12-iw_+)\Gamma(\tfrac12-iw_-)}{(\tfrac32+iw_+)(\tfrac32+iw_-)},
\quad w_\pm=\lambda\pm\mu .
\label{eq:app-d-soft-mixing-coefficients}
\end{equation}

We now include the derivative mixing $\dot\xi\widetilde\sigma^\dagger$ at vertex B. As in section~\ref{sec:single-soft}, IBP relates its oscillatory contribution to that of $\xi\widetilde\sigma^\dagger$, with relative coefficient $-(1-c)$ after including the couplings. For each late-time power in~\eqref{eq:app-d-soft-mixing-expansion}, the two soft mixing coefficients therefore satisfy
\begin{equation}
g_\pm^{\dot\xi\widetilde\sigma^\dagger}=-(1-c)\,g_\pm^{\xi\widetilde\sigma^\dagger}.
\label{eq:app-d-derivative-mixing-coefficients}
\end{equation}
Their sum gives $c\,g_\pm^{\xi\widetilde\sigma^\dagger}$.

At the quartic vertex A, the interaction phase $(-\eta_1)^{i\lambda}$ combines with the late-time powers $(-\eta_1)^{3/2\pm i\mu}$ in~\eqref{eq:app-d-soft-mixing-expansion} to give $(-\eta_1)^{3/2+iw_\pm}$. Using $x=-k_4\eta_1$ as in section~\ref{sec:single-soft}, we write the hard vertex integral in the form
\begin{equation}
\int_0^\infty dx\,x^{-5/2+iw_\pm}e^{-i\mathsf a Px}
\prod_{j=1}^{3}(1+i\mathsf a P r_jx),\qquad \mathsf a=\pm1 .
\label{eq:app-d-hard-vertex-integral}
\end{equation}
With $Px=-k_{123}\eta_1$, integrating each power of $x$ as in~\eqref{eq:app-vertex-integral} gives a common factor $P^{3/2-iw_\pm}$. Here the polynomial is cubic, and its coefficients depend on the hard-triangle shape. After the SK sum, the hard-vertex integral takes the form $r_1r_2r_3P^{3/2-iw_\pm}\mathcal Q_\pm^{\xi^3\widetilde\sigma}$, where
\begin{equation}
\mathcal Q_\pm^{\xi^3\widetilde\sigma}
=2\sinh\!\left(\frac{\pi w_\pm}{2}-\frac{i\pi}{4}\right)
\Gamma\!\left(\tfrac12+iw_\pm\right)
\left[\tfrac12+iw_\pm+\sum_{j=1}^{3}\frac{1}{r_j}+\frac{1}{(iw_\pm-\tfrac32)r_1r_2r_3}\right].
\label{eq:app-d-hard-vertex-factor}
\end{equation}
At fixed $\lambda$ and $\mu$, all three terms in brackets contribute at the same order in the soft momentum.

Combining the soft mixing contribution from~\eqref{eq:app-d-soft-mixing-coefficients} and~\eqref{eq:app-d-derivative-mixing-coefficients} with the quartic-vertex factor~\eqref{eq:app-d-hard-vertex-factor} gives the complex coefficient of each frequency in diagram $(d)$,
\begin{equation}
\mathcal A_\pm^{(d)}=c\,g_\pm^{\xi\widetilde\sigma^\dagger}\,\mathcal Q_\pm^{\xi^3\widetilde\sigma}.
\label{eq:app-d-frequency-coefficient}
\end{equation}
Adding the conjugate heavy-field orientation gives the oscillatory signal at leading order in the external single-soft limit,
\begin{equation}
T_{(d)}^{123|4}\simeq \frac{\alpha^2}{4\Lambda^4(k_1k_2k_3)^2k_4^3}
\sum_{\pm}\big|\mathcal A_\pm^{(d)}\big|\,P^{-3/2}
\cos\!\left[w_\pm\ln P-\arg\mathcal A_\pm^{(d)}\right].
\label{eq:app-d-external-soft-signal}
\end{equation}

In the large-parameter limit $\mu\gg1$ and $\lambda-\mu\gg1$, the two soft coefficients have exponentially different magnitudes. From~\eqref{eq:app-d-soft-mixing-coefficients},
\begin{equation}
\left|\frac{g_+^{\xi\widetilde\sigma^\dagger}}{g_-^{\xi\widetilde\sigma^\dagger}}\right|=\sqrt{\frac{\cosh(\pi w_-)}{\cosh(\pi w_+)}}\simeq e^{-\pi\mu}.
\label{eq:app-d-soft-coefficient-ratio}
\end{equation}
For either frequency, the three terms in square brackets in~\eqref{eq:app-d-hard-vertex-factor} scale as $O(w_\pm)$, $O(1)$, and $O(w_\pm^{-1})$, respectively, at fixed $r_j$. The leading term is thus independent of the hard-triangle shape. Combining the hard-vertex factors in~\eqref{eq:app-d-hard-vertex-factor} with the soft mixing ratio~\eqref{eq:app-d-soft-coefficient-ratio}, we find, for $c\ne0$,
\begin{equation}
\left|\frac{\mathcal A_+^{(d)}}{\mathcal A_-^{(d)}}\right|
=\left|\frac{g_+^{\xi\widetilde\sigma^\dagger}}{g_-^{\xi\widetilde\sigma^\dagger}}\right|
\left|\frac{\mathcal Q_+^{\xi^3\widetilde\sigma}}{\mathcal Q_-^{\xi^3\widetilde\sigma}}\right|
\simeq \frac{w_+}{w_-}\,e^{-\pi\mu}.
\label{eq:app-d-frequency-coefficient-ratio}
\end{equation}
The difference-frequency oscillation therefore dominates. Applying Stirling's formula to the Gamma functions in $\mathcal A_-^{(d)}$ gives the amplitude and phase of this oscillation in~\eqref{eq:single-soft-d}.

\subsection{Three- and four-vertex diagrams}
\label{sec:app-external-single-soft-general-c}

Diagrams $(b)$, $(e)$, and $(c)$ each contain an interaction proportional to $1-c$ and therefore vanish at $c=1$.

In diagram $(b)$, the soft external leg $k_4$ attaches to vertex C through the same two quadratic interactions as at vertex B in diagram $(d)$. Following section~\ref{sec:single-soft}, we use IBP and the heavy-field propagator equation~\eqref{eq:single-soft-heavy-propagator-eom} to contract the hard line AB, yielding the topology of diagram $(d)$. Before A and B merge, any one of the hard external legs $k_1,k_2,k_3$ can attach to vertex B, with the other two attached to vertex A. Summing over these three assignments and using the relative coefficients in~\eqref{eq:b-vertex-coefficients}, we obtain
\begin{equation}
\mathcal A_\pm^{(b)}=
\frac{\widehat{\mathcal M}_{\xi}(w_\pm)}{2}
\left[3\widehat{\mathcal C}_{\xi^2}(w_\pm)+\widehat{\mathcal C}_{(\partial\xi)^2}(w_\pm)\right]\mathcal A_\pm^{(d)}.
\label{eq:app-b-frequency-coefficient}
\end{equation}
The two terms in brackets come from the $\xi^2\widetilde\sigma$ and $(\partial\xi)^2\widetilde\sigma$ interactions at A, respectively.
The oscillatory contribution from diagram $(b)$ is therefore
\begin{equation}
T_{(b)}^{123|4}\simeq \frac{\alpha^2}{4\Lambda^4(k_1k_2k_3)^2k_4^3}
\sum_{\pm}\big|\mathcal A_\pm^{(b)}\big|\,P^{-3/2}
\cos\!\left[w_\pm\ln P-\arg\mathcal A_\pm^{(b)}\right].
\label{eq:app-b-external-soft-signal}
\end{equation}

We next consider diagram $(e)$, in which the quartic vertex $(\partial\xi)^2\widetilde\sigma^\dagger\widetilde\sigma$ at A connects to the hard mixing vertex B and the soft mixing vertex C. At each mixing vertex, we include the derivative and nonderivative interactions. Using the EOMs and IBP as in section~\ref{sec:single-soft}, we reduce the time integral for diagram $(e)$ to two terms. For each frequency $w_\pm$, the first term is proportional to the corresponding integral in diagram $(d)$. The second retains both mixed propagators and therefore still involves integrations over the times at A, B, and C, as in~\eqref{eq:single-soft-e-reduction}. Summing over the SK branches and the three choices of hard leg at B then gives
\begin{equation}
\mathcal A_\pm^{(e)}
=(1-c)\left[3c+\widehat{\mathcal C}_{(\partial\xi)^2}(w_\pm)\right]\mathcal A_\pm^{(d)}
-c^2(1-c)\,g_\pm^{\xi\widetilde\sigma^\dagger}\Delta_\pm\mathcal I_\pm .
\label{eq:app-e-frequency-coefficient}
\end{equation}
In the second term, the integration at the soft vertex C gives $c\,g_\pm^{\xi\widetilde\sigma^\dagger}$, as in~\eqref{eq:app-d-soft-mixing-coefficients}--\eqref{eq:app-d-derivative-mixing-coefficients}. The remaining double time integral over A and B defines $\mathcal I_\pm$. For each choice of the hard leg $k_j$ at B, let $k_i$ and $k_\ell$ denote the two legs at A. Then
\begin{equation}
\begin{aligned}
\mathcal I_\pm={}&16i(k_1k_2k_3)^2 k_{123}^{3/2+iw_\pm}
\sum_{\mathsf a=\pm1}\mathsf a\sum_{j=1}^{3}
\int_{-\infty}^{0}d\eta_1\,a^4(\eta_1)(-\eta_1)^{\Delta_\pm}
\\[-2pt]
&\qquad\times
\frac{d}{dt}\!\left[K_{\mathsf a}(k_i;\eta_1)K_{\mathsf a}(k_\ell;\eta_1)\right]
\frac{\Lambda}{\alpha}\,\mathcal G_{\mathsf a}^{\xi\widetilde\sigma}(k_j;\eta_1),
\end{aligned}
\label{eq:app-e-hard-mixed-integral}
\end{equation}
where $\eta_1$ is the time at A and the integration over the time at B is contained in the mixed propagator $\mathcal G_{\mathsf a}^{\xi\widetilde\sigma}$.

Adding the conjugate orientation gives the oscillatory signal at leading order in the external single-soft limit,
\begin{equation}
T_{(e)}^{123|4}\simeq \frac{\alpha^2}{4\Lambda^4(k_1k_2k_3)^2 k_4^3}
\sum_{\pm}\big|\mathcal A_\pm^{(e)}\big|\,P^{-3/2}
\cos\!\left[w_\pm\ln P-\arg\mathcal A_\pm^{(e)}\right].
\label{eq:app-e-external-soft-signal}
\end{equation}

Finally, in the four-vertex diagram $(c)$, the hard line AB connects two cubic $\dot\xi\widetilde\sigma^\dagger\widetilde\sigma$ vertices. The mixing vertex C carries a hard external leg $k_j$, and D carries the soft leg $k_4$. As in $(b)$, we use the EOM and IBP to contract AB. This merges the two cubic vertices and gives the reduced diagram the topology of $(e)$.

Including both mixing interactions at C and D and summing over the six assignments of the hard external legs, we obtain the same two integral structures as in $(e)$, with different coefficients. With $\widehat{\mathcal M}_{\dot\xi}(w_\pm)$ as defined in~\eqref{eq:b-vertex-coefficients}, the coefficient of each frequency is
\begin{equation}
\mathcal A_\pm^{(c)}
=2(1-c)\,\widehat{\mathcal M}_{\dot\xi}(w_\pm)\,\mathcal A_\pm^{(d)}
-\frac{c^2(1-c)^2\lambda^2}{\Delta_\pm}\,g_\pm^{\xi\widetilde\sigma^\dagger}\,\mathcal I_\pm .
\label{eq:app-c-frequency-coefficient}
\end{equation}
Adding the conjugate heavy-field orientation gives the oscillatory contribution from diagram $(c)$ at leading order in the external single-soft limit,
\begin{equation}
T_{(c)}^{123|4}\simeq \frac{\alpha^2}{4\Lambda^4(k_1k_2k_3)^2 k_4^3}
\sum_{\pm}\big|\mathcal A_\pm^{(c)}\big|\,P^{-3/2}
\cos\!\left[w_\pm\ln P-\arg\mathcal A_\pm^{(c)}\right].
\label{eq:app-c-external-soft-signal}
\end{equation}

All four diagram classes contribute to the same two oscillations with frequencies $w_\pm=\lambda\pm\mu$. For each frequency, their complex coefficients add to give $\mathcal A_\pm=\mathcal A_\pm^{(d)}+\mathcal A_\pm^{(b)}+\mathcal A_\pm^{(e)}+\mathcal A_\pm^{(c)}$. The total oscillatory signal at leading order in the external single-soft limit is therefore
\begin{equation}
T_\xi^{123|4}\simeq \frac{\alpha^2}{4\Lambda^4(k_1k_2k_3)^2 k_4^3}
\sum_{\pm}\big|\mathcal A_\pm\big|\,P^{-3/2}
\cos\!\left[w_\pm\ln P-\arg\mathcal A_\pm\right],
\label{eq:app-external-soft-total-signal}
\end{equation}
where
\begin{equation}
\begin{aligned}
\mathcal A_\pm=c^2g_\pm^{\xi\widetilde\sigma^\dagger}\Bigg\{&
\mathcal Q_\pm^{\xi^3\widetilde\sigma}
+(1-c)\left[\left(4+\frac{3i\lambda}{\Delta_\pm}\right)\mathcal Q_\pm^{\xi^3\widetilde\sigma}
-\Delta_\pm\mathcal I_\pm\right]\\
&+(1-c)^2\left[\frac{4\lambda^2}{\Delta_\pm(\Delta_\pm-i\lambda)}\mathcal Q_\pm^{\xi^3\widetilde\sigma}
-\frac{\lambda^2}{\Delta_\pm}\mathcal I_\pm\right]\Bigg\}.
\end{aligned}
\label{eq:app-external-soft-total-coefficient}
\end{equation}
The hard-triangle dependence enters through $\mathcal Q_\pm^{\xi^3\widetilde\sigma}$ and $\mathcal I_\pm$. The overall factor $c^2$ makes the cancellation at $c=0$ explicit for each frequency. At $c=1$, only diagram $(d)$ contributes and~\eqref{eq:app-external-soft-total-signal} reduces to~\eqref{eq:app-d-external-soft-signal}. For $\mu\gg1$ and $\lambda-\mu\gg1$, the difference-frequency term in~\eqref{eq:app-external-soft-total-signal} reproduces~\eqref{eq:single-soft-total}.\section{Bispectrum oscillations in the squeezed limit}
\label{app:bispectrum}

\begin{figure}
\centering
\input{figures/current/squeezed_bispectrum_diagrams.tex}
\caption{Solid and dashed lines denote the inflaton and heavy field, respectively. The arrows point from $\widetilde\sigma$ to $\widetilde\sigma^\dagger$. Crosses denote quadratic mixing. Diagram $(b)$ also includes the assignment $k_1\leftrightarrow k_2$.}
\label{fig:squeezed-bispectrum-diagrams}
\end{figure}
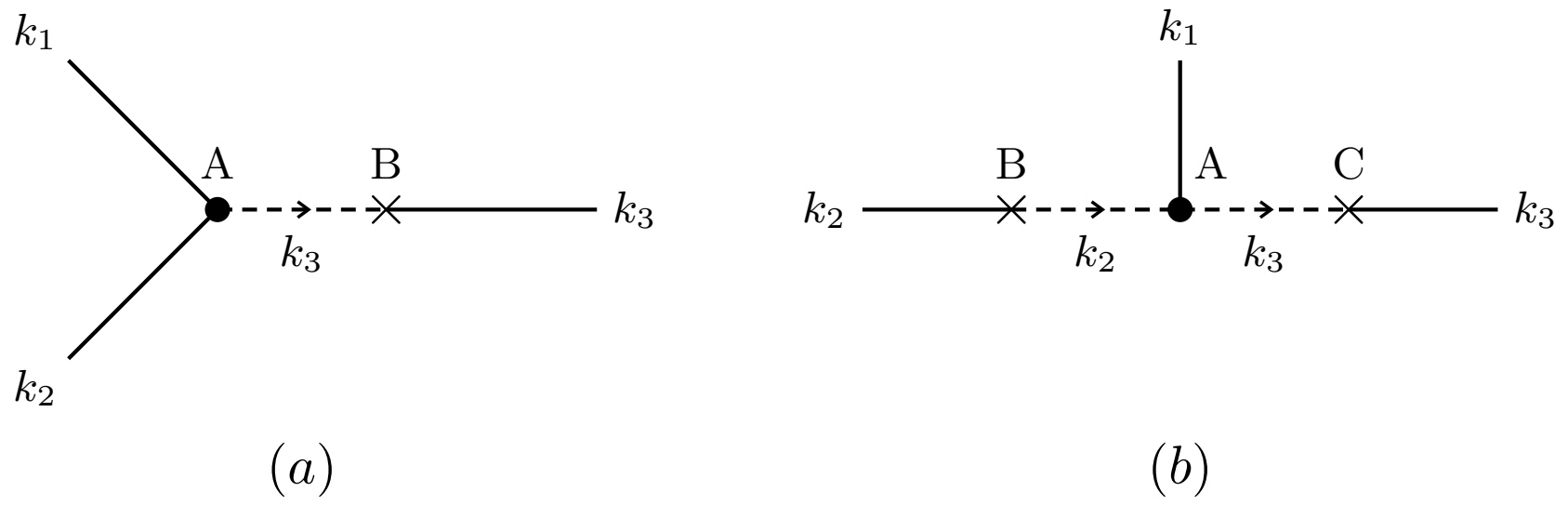

We write the connected inflaton bispectrum as $B_\xi(k_1,k_2,k_3)\equiv\langle\xi_{\mathbf k_1}\xi_{\mathbf k_2}\xi_{\mathbf k_3}\rangle'_c$. In the squeezed limit $p\equiv k_{12}/k_3\gg1$, we evaluate the oscillatory signal to leading order in the soft momentum $k_3$. At order $\alpha^2/\Lambda^3$, the two tree diagrams in figure~\ref{fig:squeezed-bispectrum-diagrams} contribute to this signal.

In diagram $(a)$, the two hard external legs meet at a cubic vertex, and the exchanged heavy field couples to the soft external leg through quadratic mixing. In diagram $(b)$, the cubic vertex $\dot\xi\widetilde\sigma^\dagger\widetilde\sigma$ connects to two quadratic mixing vertices, one attached to the hard leg $k_2$ and the other to the soft leg $k_3$. We note that the two diagrams in figure~\ref{fig:squeezed-bispectrum-diagrams} have exactly the same structure on the $k_1,k_2$ side as the four-point exchange diagrams in figure~\ref{fig:four-point-diagrams}(a)--(c). On this side, we can therefore use the same vertex integrals and relative coefficients as in the collapsed limit.

We begin with the two-vertex diagram $(a)$. Consider first the nonderivative interactions $\xi^2\widetilde\sigma$ at the cubic vertex and $\xi\widetilde\sigma^\dagger$ at the mixing vertex. For the heavy-field orientation shown in diagram $(a)$, the oscillatory contribution from these two interactions is
\begin{equation}
-\frac{i\alpha}{\Lambda^2}
\sum_{\mathsf a=\pm1}\mathsf a
\int_{-\infty}^{0}d\eta\,a^4(\eta)(-\eta)^{i\lambda}
K_{\mathsf a}(k_1;\eta)K_{\mathsf a}(k_2;\eta)
\left.\mathcal G_{\mathsf a}^{\xi\widetilde\sigma^\dagger}(k_3;\eta)\right|_{\mathrm{osc}},
\label{eq:app-bispectrum-nonderivative}
\end{equation}
where $\mathcal G_{\mathsf a}^{\xi\widetilde\sigma^\dagger}$ is the mixed propagator defined in~\eqref{eq:mixed-propagator-definition}. Reversing the arrow gives the complex conjugate of~\eqref{eq:app-bispectrum-nonderivative}.

We now include the derivative interactions at both vertices. At the soft vertex, adding the $\dot\xi\widetilde\sigma^\dagger$ mixing gives $c\,g_\pm^{\xi\widetilde\sigma^\dagger}$ for each late-time branch, as in~\eqref{eq:app-d-derivative-mixing-coefficients}. At the hard vertex, adding the $(\partial\xi)^2\widetilde\sigma$ interaction multiplies the $\xi^2\widetilde\sigma$ integral by the sum of the two relative coefficients in~\eqref{eq:b-vertex-coefficients}. Since $k_1\simeq k_2\simeq k_{12}/2$ in the squeezed limit, this integral is given by~\eqref{eq:app-vertex-integral}. Summing over the remaining SK index $\mathsf a$ in~\eqref{eq:app-bispectrum-nonderivative}, we obtain the complex coefficient of each oscillation in diagram $(a)$,
\begin{equation}
\mathcal A_{3,\pm}^{(a)}
=c\,g_\pm^{\xi\widetilde\sigma^\dagger}
\left[\widehat{\mathcal C}_{\xi^2}(w_\pm)+\widehat{\mathcal C}_{(\partial\xi)^2}(w_\pm)\right]
\left[-2i\sinh\!\left(\frac{\pi w_\pm}{2}-\frac{i\pi}{4}\right)\right]
\mathcal J(w_\pm).
\label{eq:app-bispectrum-a-coefficient}
\end{equation}
Adding the conjugate heavy-field orientation gives the squeezed-limit signal from diagram $(a)$,
\begin{equation}
B_{(a)}^{12|3}\simeq
\frac{\alpha^2 k_{12}^3}{2\Lambda^3(k_1k_2k_3)^3}
\sum_{\pm}\big|\mathcal A_{3,\pm}^{(a)}\big|\,p^{-3/2}
\cos\!\left[w_\pm\ln p-\arg\mathcal A_{3,\pm}^{(a)}\right].
\label{eq:app-bispectrum-a-signal}
\end{equation}

We now turn to the three-vertex diagram $(b)$, which contributes at the same order in the couplings, $\alpha^2/\Lambda^3$. Since $k_1\simeq k_2$ in the squeezed limit, we can use the EOM and IBP as in appendix~\ref{sec:app-b-collapsed} to contract the hard line AB. This merges the cubic vertex A with the hard mixing vertex B, giving the two-vertex topology of diagram $(a)$.

At the soft mixing vertex C, the two quadratic interactions give the same coefficient $c\,g_\pm^{\xi\widetilde\sigma^\dagger}$ as in diagram $(a)$. For each frequency $w_\pm$, the reduced hard vertex integral is proportional to the $\xi^2\widetilde\sigma$ vertex integral in~\eqref{eq:app-vertex-integral}. The two mixing interactions at B give the relative coefficients $\widehat{\mathcal M}_{\xi}$ and $\widehat{\mathcal M}_{\dot\xi}$ in~\eqref{eq:b-vertex-coefficients}, each of which already includes the two assignments of the hard external legs. The complex coefficient of each oscillation is therefore
\begin{equation}
\mathcal A_{3,\pm}^{(b)}
=c\,g_\pm^{\xi\widetilde\sigma^\dagger}
\left[\widehat{\mathcal M}_{\xi}(w_\pm)+\widehat{\mathcal M}_{\dot\xi}(w_\pm)\right]
\left[-2i\sinh\!\left(\frac{\pi w_\pm}{2}-\frac{i\pi}{4}\right)\right]
\mathcal J(w_\pm).
\label{eq:app-bispectrum-b-coefficient}
\end{equation}
Adding the conjugate heavy-field orientation gives the squeezed-limit signal from diagram $(b)$,
\begin{equation}
B_{(b)}^{12|3}\simeq
\frac{\alpha^2 k_{12}^3}{2\Lambda^3(k_1k_2k_3)^3}
\sum_{\pm}\big|\mathcal A_{3,\pm}^{(b)}\big|\,p^{-3/2}
\cos\!\left[w_\pm\ln p-\arg\mathcal A_{3,\pm}^{(b)}\right].
\label{eq:app-bispectrum-b-signal}
\end{equation}

The complex coefficient of each oscillation is the sum of the contributions in~\eqref{eq:app-bispectrum-a-coefficient} and~\eqref{eq:app-bispectrum-b-coefficient}. At the hard vertex, the two cubic interactions in diagram $(a)$ and the two mixing contributions in diagram $(b)$ together give the same vertex factor $\mathcal V_\pm$ as in the collapsed trispectrum, see~\eqref{eq:b-vertex-multiplier}. The total coefficient is therefore
\begin{equation}
\mathcal A_{3,\pm}
=\mathcal A_{3,\pm}^{(a)}+\mathcal A_{3,\pm}^{(b)}
=c\,g_\pm^{\xi\widetilde\sigma^\dagger}\,\mathcal V_\pm
\left[-2i\sinh\!\left(\frac{\pi w_\pm}{2}-\frac{i\pi}{4}\right)\right]
\mathcal J(w_\pm),
\label{eq:app-bispectrum-total-coefficient}
\end{equation}
which carries an overall factor of $c^2$. One power of $c$ comes from the soft mixing vertex and the other from the hard-vertex factor $\mathcal V_\pm$ in~\eqref{eq:b-vertex-multiplier}.

With these coefficients, the total oscillatory signal at leading order in the squeezed limit is
\begin{equation}
B_\xi^{12|3}\simeq
\frac{\alpha^2 k_{12}^3}{2\Lambda^3(k_1k_2k_3)^3}
\sum_{\pm}\big|\mathcal A_{3,\pm}\big|\,p^{-3/2}
\cos\!\left[w_\pm\ln p-\arg\mathcal A_{3,\pm}\right].
\label{eq:app-bispectrum-total-signal}
\end{equation}

The two oscillations in~\eqref{eq:app-bispectrum-total-signal} share the same $p^{-3/2}$ envelope. After the SK sum, the hard vertex in~\eqref{eq:app-bispectrum-total-coefficient} carries no exponential suppression. The exponential factors in table~\ref{tab:app-bispectrum-exponential-factors} therefore follow from the soft mixing coefficients in~\eqref{eq:app-d-soft-mixing-coefficients}.

\begin{table}[htbp]
\centering
\renewcommand{\arraystretch}{1.25}
\begin{tabular}{c|ccc}
\hline
Parameter regime & $\lvert\mathcal A_{3,-}\rvert$ & $\lvert\mathcal A_{3,+}\rvert$ & $\lvert\mathcal A_{3,+}/\mathcal A_{3,-}\rvert$
\\ \hline
$\lambda>\mu$ & $1$ & $e^{-\pi\mu}$ & $e^{-\pi\mu}$
\\[2pt]
$\mu>\lambda$ & $e^{-\pi(\mu-\lambda)}$ & $e^{-\pi\mu}$ & $e^{-\pi\lambda}$
\\ \hline
\end{tabular}
\caption{Leading exponential factors in the amplitudes of the difference- and sum-frequency oscillations in~\eqref{eq:app-bispectrum-total-signal} and in their ratio, for $\lambda,\mu,|\lambda-\mu|\gg1$. An entry of $1$ denotes an exponentially unsuppressed amplitude.}
\label{tab:app-bispectrum-exponential-factors}
\end{table}

The difference-frequency oscillation dominates at exponential order on either side of $\mu=\lambda$. For $\lambda>\mu$, the chemical potential allows this signal to remain exponentially unsuppressed. For $\mu>\lambda$, both oscillations are suppressed, but the suppression of the dominant signal is governed by the gap $\mu-\lambda$.

In the unsuppressed regime, we take $\mu\gg1$ and $\lambda-\mu\gg1$ as in section~\ref{sec:single-soft}. Applying Stirling's formula to the Gamma functions in~\eqref{eq:app-bispectrum-total-coefficient} and expanding $\mathcal V_-$ in the same limit gives
\begin{equation}
\begin{aligned}
B_\xi^{12|3}\simeq{}&
\frac{\pi c^2\alpha^2 k_{12}^{3}}{8\Lambda^3(k_1k_2k_3)^3}
\sqrt{\frac{\lambda}{\mu}}\,
\frac{p^{-3/2}}{\lambda^2-\mu^2}
\left[1-\frac{2(1-c)\lambda^2}{\mu(\lambda+\mu)}\right]
\\[-2pt]
&\qquad{}\times\cos\!\left[(\lambda-\mu)\ln p-\delta_0\right].
\end{aligned}
\label{eq:app-bispectrum-large-parameter-signal}
\end{equation}
The phase shift $-\delta_0$, defined in~\eqref{eq:single-soft-phase}, is the same as in the external single-soft trispectrum.

As in section~\ref{sec:clock-amplitudes-and-oscillations}, we use $\zeta=-\xi/\dot\phi_0$ to express the signal in terms of the curvature perturbation. Following ref.~\cite{BodasKumarSundrum:2021Scalar}, we normalize the curvature bispectrum by the power spectrum and denote the result by $\mathcal B_\zeta$. In the squeezed limit,
\begin{equation}
\mathcal B_\zeta(k_1,k_2,k_3)\simeq
\frac{5}{12}\,\frac{\langle\zeta_{\mathbf k_1}\zeta_{\mathbf k_2}\zeta_{\mathbf k_3}\rangle'_c}{P_\zeta(k_1)P_\zeta(k_3)},
\qquad k_1\simeq k_2\gg k_3 .
\label{eq:app-normalized-curvature-bispectrum}
\end{equation}
The difference-frequency contribution to $\mathcal B_\zeta$ takes the form
\begin{equation}
\mathcal B_\zeta(k_1,k_2,k_3)\supset
-2\,|f_{\mathrm{oscil}}|\left(\frac{p}{2}\right)^{-3/2}
\cos\!\left[w_-\ln p-\arg\mathcal A_{3,-}\right],
\label{eq:app-bispectrum-difference-frequency}
\end{equation}
where~\eqref{eq:app-bispectrum-total-signal} gives
\begin{equation}
|f_{\mathrm{oscil}}|=\frac{5}{3\sqrt{2}}\,\lambda\left(\frac{\alpha}{\Lambda}\right)^2\big|\mathcal A_{3,-}\big| .
\label{eq:app-bispectrum-oscillation-amplitude}
\end{equation}

\begin{figure}[htbp]
\centering
\includegraphics[width=0.78\linewidth]{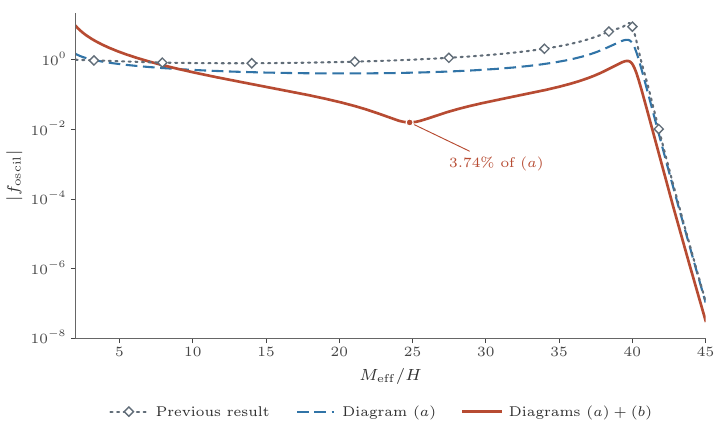}
\caption{Mass dependence of the squeezed bispectrum for $\lambda/H=40$, $c=0.5$, and $\alpha/\Lambda=0.1\lambda$. The gray dotted curve reproduces the corresponding curve in figure~3 of ref.~\cite{BodasKumarSundrum:2021Scalar}. Open diamonds mark values taken from the published figure. The dashed blue and solid red curves show the difference-frequency amplitude from diagram $(a)$ alone and from diagrams $(a)+(b)$, respectively.}
\label{fig:squeezed-bispectrum-mass-scan}
\end{figure}

To assess the size of the oscillatory signal in the squeezed bispectrum, we plot its amplitude as a function of $M_{\mathrm{eff}}/H$ in figure~\ref{fig:squeezed-bispectrum-mass-scan}. We evaluate $\lvert f_{\mathrm{oscil}}\rvert$ for diagram $(a)$ alone using~\eqref{eq:app-bispectrum-a-signal} and for the sum of diagrams $(a)$ and $(b)$ using~\eqref{eq:app-bispectrum-total-signal}, retaining the full dependence on $\lambda$ and $\mu$ in both cases.

The gray and blue curves both describe diagram $(a)$. We reproduce the corresponding curve in figure~3 of ref.~\cite{BodasKumarSundrum:2021Scalar} by replacing $\chi_0$ in~\eqref{eq:background-solution} with $\lvert\chi_0\rvert$ and evaluating the amplitude at $p=10$.\footnote{In the notation of ref.~\cite{BodasKumarSundrum:2021Scalar}, we evaluate the modulus of the normalized $I_{+-}+I_{++}$ contribution at $p=10$. For the same couplings, this finite-$p$ modulus and the amplitude of the $w_-$ term in the squeezed expansion agree to within a few percent over most of the mass range shown. Increasing $p$ to $100$ generally improves the agreement, bringing the difference below $1\%$ except in narrow intervals at low mass and near the threshold $\mu=\lambda$.} For the blue curve, we keep the phase of $\chi_0$ and extract the amplitude of the $w_-$ oscillation in~\eqref{eq:app-bispectrum-a-signal}. The difference between the two curves arises mainly from the phase of $\chi_0$, which must be retained because it fixes the relative phase between the derivative and nonderivative couplings at each vertex.

The contributions from diagrams $(a)$ and $(b)$ partially cancel over much of the mass range in figure~\ref{fig:squeezed-bispectrum-mass-scan}. As in the collapsed trispectrum (figure~\ref{fig:clock-amplitudes-mass-scan}), the cancellation is particularly pronounced near $M_{\mathrm{eff}}/H=25$, where diagram $(a)$ alone gives $\lvert f_{\mathrm{oscil}}\rvert\simeq0.43$, but the sum gives only $0.016$. The full signal there is thus at the $10^{-2}$ level, compared with the order-unity amplitude in the previous estimate. Near $M_{\mathrm{eff}}/H=40$, the full signal peaks at $\lvert f_{\mathrm{oscil}}\rvert\simeq0.93$, about an order of magnitude below the peak value of $11.4$ in ref.~\cite{BodasKumarSundrum:2021Scalar}. For the parameters in figure~\ref{fig:squeezed-bispectrum-mass-scan}, the full tree-level amplitude can thus be one to two orders of magnitude smaller than the previous estimate in the high-mass regime of interest.

\bibliographystyle{JHEP}
\bibliography{references}

\end{document}

%% file: figures/current/four_point_diagrams.tex
\begin{tikzpicture}[x=1cm,y=1cm,
  light/.style={line width=0.8pt},
  heavy/.style={line width=0.8pt,dash pattern=on 3pt off 2pt},
  vertex/.style={circle,fill=black,inner sep=1.8pt},
  vertexlabel/.style={font=\footnotesize,inner sep=1pt},   mix/.style={inner sep=0pt,font=\large},
  momentum/.style={font=\footnotesize,inner sep=1pt},
  panel/.style={font=\normalsize}]
\def\ExchangeLength{1.2}
\def\LegLength{1.5}
\def\MixFraction{0.55}
\pgfmathsetmacro{\HalfExchange}{\ExchangeLength/2}
\pgfmathsetmacro{\PanelELightLength}{\LegLength/sqrt(2)}
\pgfmathsetmacro{\MixedHeavyLength}{\MixFraction*\LegLength}
\pgfmathsetmacro{\MixedLightLength}{(1-\MixFraction)*\LegLength}
\begin{scope}
  \coordinate (L) at (-\HalfExchange,0); \coordinate (R) at (\HalfExchange,0);
  \draw[light] (L)--++(135:\LegLength); \draw[light] (L)--++(225:\LegLength);
  \draw[light] (R)--++(45:\LegLength); \draw[light] (R)--++(-45:\LegLength);
  \draw[heavy] (L)--(R);
  \node[vertex] at (L) {}; \node[vertex] at (R) {};   \node[vertexlabel,above=5pt,xshift=3pt] at (L) {$\mathrm{A}$}; \node[vertexlabel,above=5pt,xshift=-3pt] at (R) {$\mathrm{B}$};
  \path (L) ++(135:\LegLength) node[momentum,above left=1pt] {$k_1$};
  \path (L) ++(225:\LegLength) node[momentum,below left=1pt] {$k_2$};
  \path (R) ++(45:\LegLength) node[momentum,above right=1pt] {$k_3$};
  \path (R) ++(-45:\LegLength) node[momentum,below right=1pt] {$k_4$};
  \path (L)--node[momentum,midway,below=4pt] {$k_s$} (R);
  \node[panel] at (0,-1.85) {$(a)$};
\end{scope}
\begin{scope}[xshift=4.85cm]
  \coordinate (L) at (-\HalfExchange,0); \coordinate (R) at (\HalfExchange,0);
  \path (R) ++(-45:\MixedHeavyLength) coordinate (M);
  \draw[light] (L)--++(135:\LegLength); \draw[light] (L)--++(225:\LegLength);
  \draw[light] (R)--++(45:\LegLength); \draw[light] (M)--++(-45:\MixedLightLength);
  \draw[heavy] (L)--(R); \draw[heavy] (R)--(M);
  \node[vertex] at (L) {}; \node[vertex] at (R) {};   \node[vertexlabel,above=5pt,xshift=3pt] at (L) {$\mathrm{A}$}; \node[vertexlabel,above=5pt,xshift=-3pt] at (R) {$\mathrm{B}$};
  \node[mix] at (M) {$\times$};
  \node[vertexlabel,below left=3pt] at (M) {$\mathrm{C}$};
  \path (L) ++(135:\LegLength) node[momentum,above left=1pt] {$k_1$};
  \path (L) ++(225:\LegLength) node[momentum,below left=1pt] {$k_2$};
  \path (R) ++(45:\LegLength) node[momentum,above right=1pt] {$k_3$};
  \path (R) ++(-45:\LegLength) node[momentum,below right=1pt] {$k_4$};
  \path (L)--node[momentum,midway,below=4pt] {$k_s$} (R);
  \path (R)--node[momentum,midway,above right=1pt] {$k_4$} (M);
  \node[panel] at (0,-1.85) {$(b)$};
\end{scope}
\begin{scope}[xshift=9.7cm]
  \coordinate (L) at (-\HalfExchange,0); \coordinate (R) at (\HalfExchange,0);
  \path (L) ++(225:\MixedHeavyLength) coordinate (ML);
  \path (R) ++(-45:\MixedHeavyLength) coordinate (MR);
  \draw[light] (L)--++(135:\LegLength); \draw[light] (R)--++(45:\LegLength);
  \draw[light] (ML)--++(225:\MixedLightLength); \draw[light] (MR)--++(-45:\MixedLightLength);
  \draw[heavy] (ML)--(L); \draw[heavy] (L)--(R); \draw[heavy] (R)--(MR);
  \node[vertex] at (L) {}; \node[vertex] at (R) {};   \node[vertexlabel,above=5pt,xshift=3pt] at (L) {$\mathrm{A}$}; \node[vertexlabel,above=5pt,xshift=-3pt] at (R) {$\mathrm{B}$};
  \node[mix] at (ML) {$\times$}; \node[mix] at (MR) {$\times$};
  \node[vertexlabel,below right=3pt] at (ML) {$\mathrm{C}$}; \node[vertexlabel,below left=3pt] at (MR) {$\mathrm{D}$};
  \path (L) ++(135:\LegLength) node[momentum,above left=1pt] {$k_1$};
  \path (L) ++(225:\LegLength) node[momentum,below left=1pt] {$k_2$};
  \path (R) ++(45:\LegLength) node[momentum,above right=1pt] {$k_3$};
  \path (R) ++(-45:\LegLength) node[momentum,below right=1pt] {$k_4$};
  \path (L)--node[momentum,midway,below=4pt] {$k_s$} (R);
  \path (ML)--node[momentum,midway,above left=1pt] {$k_2$} (L);
  \path (R)--node[momentum,midway,above right=1pt] {$k_4$} (MR);
  \node[panel] at (0,-1.85) {$(c)$};
\end{scope}
\begin{scope}[xshift=1.55cm,yshift=-3.8cm]
  \coordinate (V) at (-\HalfExchange,0); \coordinate (M) at (\HalfExchange,0);
  \draw[light] (V)--++(135:\LegLength); \draw[light] (V)--++(180:\LegLength);
  \draw[light] (V)--++(225:\LegLength); \draw[light] (M)--++(0:\LegLength);
  \draw[heavy] (V)--(M);
  \node[vertex] at (V) {}; \node[mix] at (M) {$\times$};
  \node[vertexlabel,above=5pt] at (V) {$\mathrm{A}$}; \node[vertexlabel,above=5pt] at (M) {$\mathrm{B}$};
  \path (V) ++(135:\LegLength) node[momentum,above left=1pt] {$k_1$};
  \path (V) ++(180:\LegLength) node[momentum,left=2pt] {$k_2$};
  \path (V) ++(225:\LegLength) node[momentum,below left=1pt] {$k_3$};
  \path (M) ++(0:\LegLength) node[momentum,right=2pt] {$k_4$};
  \path (V)--node[momentum,midway,below=4pt] {$k_4$} (M);
  \node[panel] at (0,-1.85) {$(d)$};
\end{scope}
\begin{scope}[xshift=7.55cm,yshift=-3.8cm]
  \coordinate (V) at (0,0);
  \coordinate (ML) at (-\ExchangeLength,0); \coordinate (MR) at (\ExchangeLength,0);
  \draw[light] (V)--++(90:\PanelELightLength); \draw[light] (V)--++(270:\PanelELightLength);
  \draw[light] (ML)--++(180:\PanelELightLength); \draw[light] (MR)--++(0:\PanelELightLength);
  \draw[heavy] (ML)--(V); \draw[heavy] (V)--(MR);
  \node[vertex] at (V) {};
  \node[mix] at (ML) {$\times$}; \node[mix] at (MR) {$\times$};
  \node[vertexlabel,above=5pt] at (0.22,0) {$\mathrm{A}$}; \node[vertexlabel,above=5pt] at (ML) {$\mathrm{B}$}; \node[vertexlabel,above=5pt] at (MR) {$\mathrm{C}$};
  \path (V) ++(90:\PanelELightLength) node[momentum,above=2pt] {$k_1$};
  \path (V) ++(270:\PanelELightLength) node[momentum,below=2pt] {$k_2$};
  \path (ML) ++(180:\PanelELightLength) node[momentum,left=2pt] {$k_3$};
  \path (MR) ++(0:\PanelELightLength) node[momentum,right=2pt] {$k_4$};
  \path (ML)--node[momentum,midway,below=4pt] {$k_3$} (V);
  \path (V)--node[momentum,midway,below=4pt] {$k_4$} (MR);
  \node[panel] at (0,-1.85) {$(e)$};
\end{scope}
\begin{scope}[xshift=0.65cm]
\draw[light] (-1.1,-6.3)--(-0.35,-6.3);
\node[anchor=west] at (-0.2,-6.3) {$\xi$};
\draw[heavy] (1.6,-6.3)--(2.55,-6.3);
\node[anchor=west] at (2.7,-6.3) {$\widetilde\sigma$};
\node[mix] at (6.1,-6.3) {$\times$};
\node[anchor=west] at (6.4,-6.3) {quadratic mixing};
\end{scope}
\end{tikzpicture}

%% file: figures/current/direct_interaction_assignments.tex
\begin{tikzpicture}[x=1cm,y=1cm,
 light/.style={line width=0.65pt},
 heavy/.style={line width=0.65pt,dash pattern=on 2.6pt off 1.8pt,
 postaction={decorate},decoration={markings,mark=at position 0.54 with
 {\draw[solid,line width=0.65pt,line cap=butt,line join=miter]
 (-2.2pt,1.6pt)--(0,0)--(-2.2pt,-1.6pt);}}},
 vertex/.style={circle,fill=black,inner sep=1.4pt},
 vertexlabel/.style={font=\scriptsize,inner sep=1pt},  operator/.style={font=\scriptsize,inner sep=1.5pt},
 momentum/.style={font=\scriptsize,inner sep=1pt},
 panel/.style={font=\small}]
\begin{scope}[xshift=0.0cm]

\coordinate (L) at (-0.45,0); \coordinate (R) at (0.45,0);
\draw[light] (L)--(-1.35,0.9);
\draw[light] (L)--(-1.35,-0.9);
\draw[light] (R)--(1.35,0.9);
\draw[heavy] (L)--(R);
\node[vertex] at (L) {}; \node[vertex] at (R) {}; \node[vertexlabel,above=4pt,xshift=3pt] at (L) {$\mathrm{A}$}; \node[vertexlabel,above=4pt,xshift=-3pt] at (R) {$\mathrm{B}$};
\node[momentum,above left=0.5pt,xshift=0.5pt,yshift=-0.5pt] at (-1.35,0.9) {$k_1$};
\node[momentum,below left=0.5pt,xshift=0.5pt,yshift=0.5pt] at (-1.35,-0.9) {$k_2$};
\node[momentum,above right=0.5pt,xshift=-0.5pt,yshift=-0.5pt] at (1.35,0.9) {$k_3$};
\node[momentum,below right=0.5pt,xshift=-0.5pt,yshift=0.5pt] at (1.35,-0.9) {$k_4$};
\node[momentum,below] at (0,-0.09) {$k_s$};
\node[operator,anchor=east] at (-0.64,0) {$\xi^2\widetilde\sigma$};
\draw[light] (R)--(1.35,-0.9);
\node[operator,anchor=west] at (0.64,0) {$\xi^2\widetilde\sigma^\dagger$};
\node[panel] at (0,-1.75) {$(a_1)$};
\end{scope}
\begin{scope}[xshift=3.8cm]

\coordinate (L) at (-0.45,0); \coordinate (R) at (0.45,0);
\draw[light] (L)--(-1.35,0.9);
\draw[light] (L)--(-1.35,-0.9);
\draw[light] (R)--(1.35,0.9);
\draw[heavy] (L)--(R);
\node[vertex] at (L) {}; \node[vertex] at (R) {}; \node[vertexlabel,above=4pt,xshift=3pt] at (L) {$\mathrm{A}$}; \node[vertexlabel,above=4pt,xshift=-3pt] at (R) {$\mathrm{B}$};
\node[momentum,above left=0.5pt,xshift=0.5pt,yshift=-0.5pt] at (-1.35,0.9) {$k_1$};
\node[momentum,below left=0.5pt,xshift=0.5pt,yshift=0.5pt] at (-1.35,-0.9) {$k_2$};
\node[momentum,above right=0.5pt,xshift=-0.5pt,yshift=-0.5pt] at (1.35,0.9) {$k_3$};
\node[momentum,below right=0.5pt,xshift=-0.5pt,yshift=0.5pt] at (1.35,-0.9) {$k_4$};
\node[momentum,below] at (0,-0.09) {$k_s$};
\node[operator,anchor=east] at (-0.64,0) {$\xi^2\widetilde\sigma$};
\draw[light] (R)--(1.35,-0.9);
\node[operator,anchor=west] at (0.64,0) {$(\partial\xi)^2\widetilde\sigma^\dagger$};
\node[panel] at (0,-1.75) {$(a_2)$};
\end{scope}
\begin{scope}[xshift=7.6cm]

\coordinate (L) at (-0.45,0); \coordinate (R) at (0.45,0);
\draw[light] (L)--(-1.35,0.9);
\draw[light] (L)--(-1.35,-0.9);
\draw[light] (R)--(1.35,0.9);
\draw[heavy] (L)--(R);
\node[vertex] at (L) {}; \node[vertex] at (R) {}; \node[vertexlabel,above=4pt,xshift=3pt] at (L) {$\mathrm{A}$}; \node[vertexlabel,above=4pt,xshift=-3pt] at (R) {$\mathrm{B}$};
\node[momentum,above left=0.5pt,xshift=0.5pt,yshift=-0.5pt] at (-1.35,0.9) {$k_1$};
\node[momentum,below left=0.5pt,xshift=0.5pt,yshift=0.5pt] at (-1.35,-0.9) {$k_2$};
\node[momentum,above right=0.5pt,xshift=-0.5pt,yshift=-0.5pt] at (1.35,0.9) {$k_3$};
\node[momentum,below right=0.5pt,xshift=-0.5pt,yshift=0.5pt] at (1.35,-0.9) {$k_4$};
\node[momentum,below] at (0,-0.09) {$k_s$};
\node[operator,anchor=east] at (-0.64,0) {$(\partial\xi)^2\widetilde\sigma$};
\draw[light] (R)--(1.35,-0.9);
\node[operator,anchor=west] at (0.64,0) {$\xi^2\widetilde\sigma^\dagger$};
\node[panel] at (0,-1.75) {$(a_3)$};
\end{scope}
\begin{scope}[xshift=11.4cm]

\coordinate (L) at (-0.45,0); \coordinate (R) at (0.45,0);
\draw[light] (L)--(-1.35,0.9);
\draw[light] (L)--(-1.35,-0.9);
\draw[light] (R)--(1.35,0.9);
\draw[heavy] (L)--(R);
\node[vertex] at (L) {}; \node[vertex] at (R) {}; \node[vertexlabel,above=4pt,xshift=3pt] at (L) {$\mathrm{A}$}; \node[vertexlabel,above=4pt,xshift=-3pt] at (R) {$\mathrm{B}$};
\node[momentum,above left=0.5pt,xshift=0.5pt,yshift=-0.5pt] at (-1.35,0.9) {$k_1$};
\node[momentum,below left=0.5pt,xshift=0.5pt,yshift=0.5pt] at (-1.35,-0.9) {$k_2$};
\node[momentum,above right=0.5pt,xshift=-0.5pt,yshift=-0.5pt] at (1.35,0.9) {$k_3$};
\node[momentum,below right=0.5pt,xshift=-0.5pt,yshift=0.5pt] at (1.35,-0.9) {$k_4$};
\node[momentum,below] at (0,-0.09) {$k_s$};
\node[operator,anchor=east] at (-0.64,0) {$(\partial\xi)^2\widetilde\sigma$};
\draw[light] (R)--(1.35,-0.9);
\node[operator,anchor=west] at (0.64,0) {$(\partial\xi)^2\widetilde\sigma^\dagger$};
\node[panel] at (0,-1.75) {$(a_4)$};
\end{scope}
\end{tikzpicture}

%% file: figures/current/mixing_interaction_assignments.tex
\begin{tikzpicture}[x=1cm,y=1cm,
 light/.style={line width=0.65pt},
 heavy/.style={line width=0.65pt,dash pattern=on 2.6pt off 1.8pt,
 postaction={decorate},decoration={markings,mark=at position 0.54 with
 {\draw[solid,line width=0.65pt,line cap=butt,line join=miter]
 (-2.2pt,1.6pt)--(0,0)--(-2.2pt,-1.6pt);}}},
 vertex/.style={circle,fill=black,inner sep=1.4pt},
 vertexlabel/.style={font=\scriptsize,inner sep=1pt},  operator/.style={font=\scriptsize,inner sep=1.5pt},
 momentum/.style={font=\scriptsize,inner sep=1pt},
 panel/.style={font=\small}]
\begin{scope}[xshift=0.0cm]

\coordinate (L) at (-0.45,0); \coordinate (R) at (0.45,0);
\draw[light] (L)--(-1.35,0.9);
\draw[light] (L)--(-1.35,-0.9);
\draw[light] (R)--(1.35,0.9);
\draw[heavy] (L)--(R);
\node[vertex] at (L) {}; \node[vertex] at (R) {}; \node[vertexlabel,above=4pt,xshift=3pt] at (L) {$\mathrm{A}$}; \node[vertexlabel,above=4pt,xshift=-3pt] at (R) {$\mathrm{B}$};
\node[momentum,above left=0.5pt,xshift=0.5pt,yshift=-0.5pt] at (-1.35,0.9) {$k_1$};
\node[momentum,below left=0.5pt,xshift=0.5pt,yshift=0.5pt] at (-1.35,-0.9) {$k_2$};
\node[momentum,above right=0.5pt,xshift=-0.5pt,yshift=-0.5pt] at (1.35,0.9) {$k_3$};
\node[momentum,below right=0.5pt,xshift=-0.5pt,yshift=0.5pt] at (1.35,-0.9) {$k_4$};
\node[momentum,below] at (0,-0.09) {$k_s$};
\node[operator,anchor=east] at (-0.64,0) {$\xi^2\widetilde\sigma$};

\coordinate (M) at (1,-0.55);
\draw[heavy] (R)--(M); \draw[light] (M)--(1.35,-0.9);
\node[inner sep=0pt,font=\normalsize] at (M) {$\times$}; \node[vertexlabel,anchor=east] at (0.92,-0.72) {$\mathrm{C}$};
\node[operator,anchor=west] at (0.64,0.04)
 {$\dot\xi\widetilde\sigma^\dagger\widetilde\sigma$};
\node[operator,above right=3pt,xshift=-1pt,yshift=-6pt] at (M) {$\xi\widetilde\sigma^\dagger$};
\node[panel] at (0,-1.75) {$(b_1)$};
\end{scope}
\begin{scope}[xshift=3.8cm]

\coordinate (L) at (-0.45,0); \coordinate (R) at (0.45,0);
\draw[light] (L)--(-1.35,0.9);
\draw[light] (L)--(-1.35,-0.9);
\draw[light] (R)--(1.35,0.9);
\draw[heavy] (L)--(R);
\node[vertex] at (L) {}; \node[vertex] at (R) {}; \node[vertexlabel,above=4pt,xshift=3pt] at (L) {$\mathrm{A}$}; \node[vertexlabel,above=4pt,xshift=-3pt] at (R) {$\mathrm{B}$};
\node[momentum,above left=0.5pt,xshift=0.5pt,yshift=-0.5pt] at (-1.35,0.9) {$k_1$};
\node[momentum,below left=0.5pt,xshift=0.5pt,yshift=0.5pt] at (-1.35,-0.9) {$k_2$};
\node[momentum,above right=0.5pt,xshift=-0.5pt,yshift=-0.5pt] at (1.35,0.9) {$k_3$};
\node[momentum,below right=0.5pt,xshift=-0.5pt,yshift=0.5pt] at (1.35,-0.9) {$k_4$};
\node[momentum,below] at (0,-0.09) {$k_s$};
\node[operator,anchor=east] at (-0.64,0) {$\xi^2\widetilde\sigma$};

\coordinate (M) at (1,-0.55);
\draw[heavy] (R)--(M); \draw[light] (M)--(1.35,-0.9);
\node[inner sep=0pt,font=\normalsize] at (M) {$\times$}; \node[vertexlabel,anchor=east] at (0.92,-0.72) {$\mathrm{C}$};
\node[operator,anchor=west] at (0.64,0.04)
 {$\dot\xi\widetilde\sigma^\dagger\widetilde\sigma$};
\node[operator,above right=3pt,xshift=-1pt,yshift=-6pt] at (M) {$\dot\xi\widetilde\sigma^\dagger$};
\node[panel] at (0,-1.75) {$(b_2)$};
\end{scope}
\begin{scope}[xshift=7.6cm]

\coordinate (L) at (-0.45,0); \coordinate (R) at (0.45,0);
\draw[light] (L)--(-1.35,0.9);
\draw[light] (L)--(-1.35,-0.9);
\draw[light] (R)--(1.35,0.9);
\draw[heavy] (L)--(R);
\node[vertex] at (L) {}; \node[vertex] at (R) {}; \node[vertexlabel,above=4pt,xshift=3pt] at (L) {$\mathrm{A}$}; \node[vertexlabel,above=4pt,xshift=-3pt] at (R) {$\mathrm{B}$};
\node[momentum,above left=0.5pt,xshift=0.5pt,yshift=-0.5pt] at (-1.35,0.9) {$k_1$};
\node[momentum,below left=0.5pt,xshift=0.5pt,yshift=0.5pt] at (-1.35,-0.9) {$k_2$};
\node[momentum,above right=0.5pt,xshift=-0.5pt,yshift=-0.5pt] at (1.35,0.9) {$k_3$};
\node[momentum,below right=0.5pt,xshift=-0.5pt,yshift=0.5pt] at (1.35,-0.9) {$k_4$};
\node[momentum,below] at (0,-0.09) {$k_s$};
\node[operator,anchor=east] at (-0.64,0) {$(\partial\xi)^2\widetilde\sigma$};

\coordinate (M) at (1,-0.55);
\draw[heavy] (R)--(M); \draw[light] (M)--(1.35,-0.9);
\node[inner sep=0pt,font=\normalsize] at (M) {$\times$}; \node[vertexlabel,anchor=east] at (0.92,-0.72) {$\mathrm{C}$};
\node[operator,anchor=west] at (0.64,0.04)
 {$\dot\xi\widetilde\sigma^\dagger\widetilde\sigma$};
\node[operator,above right=3pt,xshift=-1pt,yshift=-6pt] at (M) {$\xi\widetilde\sigma^\dagger$};
\node[panel] at (0,-1.75) {$(b_3)$};
\end{scope}
\begin{scope}[xshift=11.4cm]

\coordinate (L) at (-0.45,0); \coordinate (R) at (0.45,0);
\draw[light] (L)--(-1.35,0.9);
\draw[light] (L)--(-1.35,-0.9);
\draw[light] (R)--(1.35,0.9);
\draw[heavy] (L)--(R);
\node[vertex] at (L) {}; \node[vertex] at (R) {}; \node[vertexlabel,above=4pt,xshift=3pt] at (L) {$\mathrm{A}$}; \node[vertexlabel,above=4pt,xshift=-3pt] at (R) {$\mathrm{B}$};
\node[momentum,above left=0.5pt,xshift=0.5pt,yshift=-0.5pt] at (-1.35,0.9) {$k_1$};
\node[momentum,below left=0.5pt,xshift=0.5pt,yshift=0.5pt] at (-1.35,-0.9) {$k_2$};
\node[momentum,above right=0.5pt,xshift=-0.5pt,yshift=-0.5pt] at (1.35,0.9) {$k_3$};
\node[momentum,below right=0.5pt,xshift=-0.5pt,yshift=0.5pt] at (1.35,-0.9) {$k_4$};
\node[momentum,below] at (0,-0.09) {$k_s$};
\node[operator,anchor=east] at (-0.64,0) {$(\partial\xi)^2\widetilde\sigma$};

\coordinate (M) at (1,-0.55);
\draw[heavy] (R)--(M); \draw[light] (M)--(1.35,-0.9);
\node[inner sep=0pt,font=\normalsize] at (M) {$\times$}; \node[vertexlabel,anchor=east] at (0.92,-0.72) {$\mathrm{C}$};
\node[operator,anchor=west] at (0.64,0.04)
 {$\dot\xi\widetilde\sigma^\dagger\widetilde\sigma$};
\node[operator,above right=3pt,xshift=-1pt,yshift=-6pt] at (M) {$\dot\xi\widetilde\sigma^\dagger$};
\node[panel] at (0,-1.75) {$(b_4)$};
\end{scope}
\end{tikzpicture}

%% file: figures/current/original_collapsed_diagrams.tex
\begin{tikzpicture}[x=1cm,y=1cm,
  light/.style={line width=0.8pt},
  heavy/.style={line width=0.8pt,dash pattern=on 3pt off 2pt,
    postaction={decorate},decoration={markings,mark=at position 0.56 with {\arrow{>}}}},
  vertex/.style={circle,fill=black,inner sep=1.8pt},
  vertexlabel/.style={font=\footnotesize,inner sep=1pt},   mix/.style={inner sep=0pt,font=\large},
  momentum/.style={font=\footnotesize,inner sep=1pt},
  panel/.style={font=\normalsize}]
\def\ExchangeLength{1.2}
\def\LegLength{1.5}
\def\MixFraction{0.55}
\pgfmathsetmacro{\HalfExchange}{\ExchangeLength/2}
\pgfmathsetmacro{\MixedHeavyLength}{\MixFraction*\LegLength}
\pgfmathsetmacro{\MixedLightLength}{(1-\MixFraction)*\LegLength}
\begin{scope}
  \coordinate (L) at (-\HalfExchange,0); \coordinate (R) at (\HalfExchange,0);
  \draw[light] (L)--++(135:\LegLength); \draw[light] (L)--++(225:\LegLength);
  \draw[light] (R)--++(45:\LegLength); \draw[light] (R)--++(-45:\LegLength);
  \draw[heavy] (L)--(R);
  \node[vertex] at (L) {}; \node[vertex] at (R) {};   \node[vertexlabel,above=5pt,xshift=3pt] at (L) {$\mathrm{A}$}; \node[vertexlabel,above=5pt,xshift=-3pt] at (R) {$\mathrm{B}$};
  \path (L) ++(135:\LegLength) node[momentum,above left=1pt] {$k_1$};
  \path (L) ++(225:\LegLength) node[momentum,below left=1pt] {$k_2$};
  \path (R) ++(45:\LegLength) node[momentum,above right=1pt] {$k_3$};
  \path (R) ++(-45:\LegLength) node[momentum,below right=1pt] {$k_4$};
  \path (L)--node[momentum,midway,below=4pt] {$k_s$} (R);
  \node[panel] at (0,-1.85) {$(a')$};
\end{scope}
\begin{scope}[xshift=4.85cm]
  \coordinate (L) at (-\HalfExchange,0); \coordinate (R) at (\HalfExchange,0);
  \path (R) ++(-45:\MixedHeavyLength) coordinate (M);
  \draw[light] (L)--++(135:\LegLength); \draw[light] (L)--++(225:\LegLength);
  \draw[light] (R)--++(45:\LegLength); \draw[light] (M)--++(-45:\MixedLightLength);
  \draw[heavy] (L)--(R); \draw[heavy] (R)--(M);
  \node[vertex] at (L) {}; \node[vertex] at (R) {};   \node[vertexlabel,above=5pt,xshift=3pt] at (L) {$\mathrm{A}$}; \node[vertexlabel,above=5pt,xshift=-3pt] at (R) {$\mathrm{B}$};
  \node[mix] at (M) {$\times$};
  \node[vertexlabel,below left=3pt] at (M) {$\mathrm{C}$};
  \path (L) ++(135:\LegLength) node[momentum,above left=1pt] {$k_1$};
  \path (L) ++(225:\LegLength) node[momentum,below left=1pt] {$k_2$};
  \path (R) ++(45:\LegLength) node[momentum,above right=1pt] {$k_3$};
  \path (R) ++(-45:\LegLength) node[momentum,below right=1pt] {$k_4$};
  \path (L)--node[momentum,midway,below=4pt] {$k_s$} (R);
  \path (R)--node[momentum,midway,above right=1pt] {$k_4$} (M);
  \node[panel] at (0,-1.85) {$(b')$};
\end{scope}
\begin{scope}[xshift=9.7cm]
  \coordinate (L) at (-\HalfExchange,0); \coordinate (R) at (\HalfExchange,0);
  \path (L) ++(225:\MixedHeavyLength) coordinate (ML);
  \path (R) ++(-45:\MixedHeavyLength) coordinate (MR);
  \draw[light] (L)--++(135:\LegLength); \draw[light] (R)--++(45:\LegLength);
  \draw[light] (ML)--++(225:\MixedLightLength); \draw[light] (MR)--++(-45:\MixedLightLength);
  \draw[heavy] (ML)--(L); \draw[heavy] (L)--(R); \draw[heavy] (R)--(MR);
  \node[vertex] at (L) {}; \node[vertex] at (R) {};   \node[vertexlabel,above=5pt,xshift=3pt] at (L) {$\mathrm{A}$}; \node[vertexlabel,above=5pt,xshift=-3pt] at (R) {$\mathrm{B}$};
  \node[mix] at (ML) {$\times$}; \node[mix] at (MR) {$\times$};
  \node[vertexlabel,below right=3pt] at (ML) {$\mathrm{C}$}; \node[vertexlabel,below left=3pt] at (MR) {$\mathrm{D}$};
  \path (L) ++(135:\LegLength) node[momentum,above left=1pt] {$k_1$};
  \path (L) ++(225:\LegLength) node[momentum,below left=1pt] {$k_2$};
  \path (R) ++(45:\LegLength) node[momentum,above right=1pt] {$k_3$};
  \path (R) ++(-45:\LegLength) node[momentum,below right=1pt] {$k_4$};
  \path (L)--node[momentum,midway,below=4pt] {$k_s$} (R);
  \path (ML)--node[momentum,midway,above left=1pt] {$k_2$} (L);
  \path (R)--node[momentum,midway,above right=1pt] {$k_4$} (MR);
  \node[panel] at (0,-1.85) {$(c')$};
\end{scope}
\end{tikzpicture}

%% file: figures/current/opposite_branch_suppression.tex
\begingroup
\definecolor{pathcreation}{HTML}{21669A}
\definecolor{pathannihilation}{HTML}{A25A27}
\definecolor{pathink}{HTML}{253746}
\begin{tikzpicture}[font=\small,>=stealth,
  state/.style={draw=pathink!40,fill=pathink!3,rounded corners=2pt,
    minimum width=1.55cm,minimum height=.65cm,inner sep=4pt},
  path/.style={->,line width=.85pt,shorten >=2pt,shorten <=2pt},
  lab/.style={align=center,inner sep=1pt},
  weight/.style={line width=.45pt,rounded corners=1pt,inner xsep=5pt,
    inner ysep=3pt,minimum width=.55cm,minimum height=.42cm},
  outcome/.style={align=center,font=\small}]
\node[lab,font=\footnotesize] at (-3.55,0)
  {\textbf{A:} Energy injected};
\node[lab,font=\footnotesize] at (3.55,0)
  {\textbf{B:} Energy injected};
\node[state] (a0) at (-5.9,1.3) {$|0,0\rangle_L$};
\node[state] (a1) at (-5.9,-1.3) {$|1,1\rangle_L$};
\node[state] (b0) at (5.9,1.3) {$|0,0\rangle_L$};
\node[state] (b1) at (5.9,-1.3) {$|1,1\rangle_L$};
\node[state,minimum width=1.8cm] (final) at (0,0) {$|0,1\rangle_L$};
\node[lab,font=\footnotesize,text=pathink] at (0,.8)
  {Common heavy-field\\final state};
\draw[path,pathcreation] (a0.east)--(final.west);
\draw[path,pathcreation] (b0.west)--(final.east);
\draw[path,pathannihilation] (a1.east)--(final.west);
\draw[path,pathannihilation] (b1.west)--(final.east);
\node[lab,text=pathcreation] at (-3.05,2.97)
  {$\hat b_L^\dagger\colon\; \lambda=\mu+\dfrac{k_{12}}{a_{\mathrm A}}$};
\node[lab,text=pathcreation] at (3.05,2.97)
  {$\hat b_L^\dagger\colon\; \lambda=\mu+\dfrac{k_{34}}{a_{\mathrm B}}$};
\node[weight,draw=pathcreation!60,text=pathcreation]
  at (-3.05,1.90) {$\vphantom{\left\{\begin{array}{@{}l@{\enspace}l@{}}1, & \lambda>\mu\\[-1pt]e^{-\pi(\mu-\lambda)}, & 0\leq\lambda<\mu\end{array}\right.}\smash{\biggl\{\begin{array}{@{}l@{\enspace}l@{}}1, & \lambda>\mu\\[1pt]e^{-\pi(\mu-\lambda)}, & 0\leq\lambda<\mu\end{array}\kern\nulldelimiterspace}$};
\node[weight,draw=pathcreation!60,text=pathcreation]
  at (3.05,1.90) {$\vphantom{\left\{\begin{array}{@{}l@{\enspace}l@{}}1, & \lambda>\mu\\[-1pt]e^{-\pi(\mu-\lambda)}, & 0\leq\lambda<\mu\end{array}\right.}\smash{\biggl\{\begin{array}{@{}l@{\enspace}l@{}}1, & \lambda>\mu\\[1pt]e^{-\pi(\mu-\lambda)}, & 0\leq\lambda<\mu\end{array}\kern\nulldelimiterspace}$};
\node[lab,text=pathannihilation] at (-2.91,-1.69)
  {$\hat a_L\colon\; \lambda=-\mu+\dfrac{k_{12}}{a_{\mathrm A}}$};
\node[lab,text=pathannihilation] at (2.91,-1.69)
  {$\hat a_L\colon\; \lambda=-\mu+\dfrac{k_{34}}{a_{\mathrm B}}$};
\node[weight,draw=pathannihilation!60,text=pathannihilation]
  at (-3.05,-2.83) {$\vphantom{\left\{\begin{array}{@{}l@{\enspace}l@{}}1, & \lambda>\mu\\[-1pt]1, & 0\leq\lambda<\mu\end{array}\right.}\smash{\biggl\{\begin{array}{@{}l@{\enspace}l@{}}1, & \lambda>\mu\\[1pt]1, & 0\leq\lambda<\mu\end{array}\kern\nulldelimiterspace}$};
\node[weight,draw=pathannihilation!60,text=pathannihilation]
  at (3.05,-2.83) {$\vphantom{\left\{\begin{array}{@{}l@{\enspace}l@{}}1, & \lambda>\mu\\[-1pt]1, & 0\leq\lambda<\mu\end{array}\right.}\smash{\biggl\{\begin{array}{@{}l@{\enspace}l@{}}1, & \lambda>\mu\\[1pt]1, & 0\leq\lambda<\mu\end{array}\kern\nulldelimiterspace}$};
\node[font=\footnotesize] at (-5.9,.54) {BD factor: $1$};
\node[font=\footnotesize] at (5.9,.54) {BD factor: $1$};
\node[font=\footnotesize] at (-5.9,-2.06) {BD factor: $e^{-\pi\mu}$};
\node[font=\footnotesize] at (5.9,-2.06) {BD factor: $e^{-\pi\mu}$};
\draw[pathink!25] (-6.65,-3.622)--(6.65,-3.622);
\node[outcome,anchor=base] at (-4.5,-4.130) {Creation--creation};
\node[outcome,anchor=base] at (0,-4.130) {Creation--annihilation};
\node[outcome,anchor=base] at (4.5,-4.130) {Annihilation--annihilation};
\node[outcome,anchor=center] at (-4.5,-4.820)
  {$\vphantom{\left\{\begin{array}{@{}l@{\enspace}l@{}}1, & \lambda>\mu\\[-1pt]e^{-2\pi(\mu-\lambda)}, & 0\leq\lambda<\mu\end{array}\right.}\smash{\left\{\begin{array}{@{}l@{\enspace}l@{}}1, & \lambda>\mu\\[1pt]e^{-2\pi(\mu-\lambda)}, & 0\leq\lambda<\mu\end{array}\right.}$};
\node[outcome,anchor=center] at (0,-4.820)
  {$\vphantom{\left\{\begin{array}{@{}l@{\enspace}l@{}}e^{-\pi\mu}, & \lambda>\mu\\[-1pt]e^{-\pi(2\mu-\lambda)}, & 0\leq\lambda<\mu\end{array}\right.}\smash{\left\{\begin{array}{@{}l@{\enspace}l@{}}e^{-\pi\mu}, & \lambda>\mu\\[1pt]e^{-\pi(2\mu-\lambda)}, & 0\leq\lambda<\mu\end{array}\right.}$};
\node[outcome,anchor=center] at (4.5,-4.820)
  {$\vphantom{\left\{\begin{array}{@{}l@{\enspace}l@{}}e^{-2\pi\mu}, & \lambda>\mu\\[-1pt]e^{-2\pi\mu}, & 0\leq\lambda<\mu\end{array}\right.}\smash{\left\{\begin{array}{@{}l@{\enspace}l@{}}e^{-2\pi\mu}, & \lambda>\mu\\[1pt]e^{-2\pi\mu}, & 0\leq\lambda<\mu\end{array}\right.}$};
\path (0,3.39) rectangle (0.001,3.391);
\end{tikzpicture}
\endgroup

%% file: figures/current/same_branch_suppression.tex
\begingroup
\definecolor{pathcreation}{HTML}{21669A}
\definecolor{pathannihilation}{HTML}{A25A27}
\definecolor{pathink}{HTML}{253746}
\begin{tikzpicture}[font=\small,>=stealth,
  state/.style={draw=pathink!40,fill=pathink!3,rounded corners=2pt,
    minimum width=1.55cm,minimum height=.65cm,inner sep=4pt},
  path/.style={->,line width=.85pt,shorten >=2pt,shorten <=2pt},
  lab/.style={align=center,inner sep=1pt},
  factor/.style={line width=.45pt,rounded corners=1pt,inner xsep=5pt,
    inner ysep=3pt,minimum width=.55cm,minimum height=.42cm}]
\node[lab,font=\footnotesize] at (-3.55,0)
  {\textbf{A:} Energy injected};
\node[lab,font=\footnotesize] at (3.55,0)
  {\textbf{B:} Energy extracted};
\node[state] (initial0) at (-5.9,1.3) {$|0,0\rangle_L$};
\node[state] (initial1) at (-5.9,-1.3) {$|1,1\rangle_L$};
\node[state] (final0) at (5.9,1.3) {$|0,0\rangle_L$};
\node[state] (final1) at (5.9,-1.3) {$|1,1\rangle_L$};
\node[state,minimum width=1.8cm] (middle) at (0,0) {$|0,1\rangle_L$};
\node[lab,font=\footnotesize,text=pathink] at (0,.8)
  {Intermediate\\heavy-field state};
\draw[path,pathcreation] (initial0.east)--(middle.west);
\draw[path,pathannihilation] (initial1.east)--(middle.west);
\draw[path,pathannihilation] (middle.east)--(final0.west);
\draw[path,pathcreation] (middle.east)--(final1.west);
\node[lab,text=pathcreation] at (-3.05,2.97)
  {$\hat b_L^\dagger\colon\; \lambda=\mu+\dfrac{k_{12}}{a_{\mathrm A}}$};
\node[lab,text=pathannihilation] at (3.05,2.97)
  {$\hat b_L\colon\; -\lambda=-\mu+\dfrac{k_{34}}{a_{\mathrm B}}$};
\node[factor,draw=pathcreation!60,text=pathcreation]
  at (-3.05,1.90) {$\vphantom{\left\{\begin{array}{@{}l@{\enspace}l@{}}1, & \lambda>\mu\\[-1pt]e^{-\pi(\mu-\lambda)}, & 0\leq\lambda<\mu\end{array}\right.}\smash{\biggl\{\begin{array}{@{}l@{\enspace}l@{}}1, & \lambda>\mu\\[1pt]e^{-\pi(\mu-\lambda)}, & 0\leq\lambda<\mu\end{array}\kern\nulldelimiterspace}$};
\node[factor,draw=pathannihilation!60,text=pathannihilation]
  at (3.05,1.90) {$\vphantom{\left\{\begin{array}{@{}l@{\enspace}l@{}}e^{-\pi(\lambda-\mu)}, & \lambda>\mu\\[-1pt]1, & 0\leq\lambda<\mu\end{array}\right.}\smash{\biggl\{\begin{array}{@{}l@{\enspace}l@{}}e^{-\pi(\lambda-\mu)}, & \lambda>\mu\\[1pt]1, & 0\leq\lambda<\mu\end{array}\kern\nulldelimiterspace}$};
\node[lab,text=pathannihilation] at (-2.91,-1.69)
  {$\hat a_L\colon\; \lambda=-\mu+\dfrac{k_{12}}{a_{\mathrm A}}$};
\node[lab,text=pathcreation] at (2.91,-1.69)
  {$\hat a_L^\dagger\colon\; -\lambda=\mu+\dfrac{k_{34}}{a_{\mathrm B}}$};
\node[factor,draw=pathannihilation!60,text=pathannihilation]
  at (-3.05,-2.83) {$\vphantom{\left\{\begin{array}{@{}l@{\enspace}l@{}}1, & \lambda>\mu\\[-1pt]1, & 0\leq\lambda<\mu\end{array}\right.}\smash{\biggl\{\begin{array}{@{}l@{\enspace}l@{}}1, & \lambda>\mu\\[1pt]1, & 0\leq\lambda<\mu\end{array}\kern\nulldelimiterspace}$};
\node[factor,draw=pathcreation!60,text=pathcreation]
  at (3.05,-2.83) {$\vphantom{\left\{\begin{array}{@{}l@{\enspace}l@{}}e^{-\pi(\lambda+\mu)}, & \lambda>\mu\\[-1pt]e^{-\pi(\lambda+\mu)}, & 0\leq\lambda<\mu\end{array}\right.}\smash{\biggl\{\begin{array}{@{}l@{\enspace}l@{}}e^{-\pi(\lambda+\mu)}, & \lambda>\mu\\[1pt]e^{-\pi(\lambda+\mu)}, & 0\leq\lambda<\mu\end{array}\kern\nulldelimiterspace}$};
\node[font=\footnotesize] at (-5.9,.54) {BD factor: $1$};
\node[font=\footnotesize] at (5.9,.54) {BD factor: $1$};
\node[font=\footnotesize] at (-5.9,-2.06) {BD factor: $e^{-\pi\mu}$};
\node[font=\footnotesize] at (5.9,-2.06) {BD factor: $e^{-\pi\mu}$};
\draw[pathink!25] (-6.65,-3.622)--(6.65,-3.622);
\node[anchor=base,font=\scriptsize] at (-5.1,-4.081) {Creation--creation};
\node[anchor=base,font=\scriptsize] at (-1.7,-4.081) {Creation--annihilation};
\node[anchor=base,font=\scriptsize] at (1.7,-4.081) {Annihilation--creation};
\node[anchor=base,font=\scriptsize] at (5.1,-4.081) {Annihilation--annihilation};
\node[anchor=center,font=\footnotesize] at (-5.1,-4.771)
  {$\vphantom{\left\{\begin{array}{@{}l@{\enspace}l@{}}e^{-\pi(\lambda+2\mu)}, & \lambda>\mu\\[-1pt]e^{-3\pi\mu}, & 0\leq\lambda<\mu\end{array}\right.}\smash{\left\{\begin{array}{@{}l@{\enspace}l@{}}e^{-\pi(\lambda+2\mu)}, & \lambda>\mu\\[1pt]e^{-3\pi\mu}, & 0\leq\lambda<\mu\end{array}\right.}$};
\node[anchor=center,font=\footnotesize] at (-1.7,-4.771)
  {$\vphantom{\left\{\begin{array}{@{}l@{\enspace}l@{}}e^{-\pi(\lambda-\mu)}, & \lambda>\mu\\[-1pt]e^{-\pi(\mu-\lambda)}, & 0\leq\lambda<\mu\end{array}\right.}\smash{\left\{\begin{array}{@{}l@{\enspace}l@{}}e^{-\pi(\lambda-\mu)}, & \lambda>\mu\\[1pt]e^{-\pi(\mu-\lambda)}, & 0\leq\lambda<\mu\end{array}\right.}$};
\node[anchor=center,font=\footnotesize] at (1.7,-4.771)
  {$\vphantom{\left\{\begin{array}{@{}l@{\enspace}l@{}}e^{-\pi(\lambda+3\mu)}, & \lambda>\mu\\[-1pt]e^{-\pi(\lambda+3\mu)}, & 0\leq\lambda<\mu\end{array}\right.}\smash{\left\{\begin{array}{@{}l@{\enspace}l@{}}e^{-\pi(\lambda+3\mu)}, & \lambda>\mu\\[1pt]e^{-\pi(\lambda+3\mu)}, & 0\leq\lambda<\mu\end{array}\right.}$};
\node[anchor=center,font=\footnotesize] at (5.1,-4.771)
  {$\vphantom{\left\{\begin{array}{@{}l@{\enspace}l@{}}e^{-\pi\lambda}, & \lambda>\mu\\[-1pt]e^{-\pi\mu}, & 0\leq\lambda<\mu\end{array}\right.}\smash{\left\{\begin{array}{@{}l@{\enspace}l@{}}e^{-\pi\lambda}, & \lambda>\mu\\[1pt]e^{-\pi\mu}, & 0\leq\lambda<\mu\end{array}\right.}$};
\path (0,3.39) rectangle (0.001,3.391);
\end{tikzpicture}
\endgroup

%% file: figures/current/lean-action.tex
\begingroup
\definecolor{ink}{HTML}{182E40}
\definecolor{flow}{HTML}{405C72}
\definecolor{ice}{HTML}{EFF5FC}
\definecolor{blue}{HTML}{426D9A}
\definecolor{teal}{HTML}{00665D}
\definecolor{mint}{HTML}{EAF7F3}
\definecolor{line}{HTML}{BDC9D1}
\definecolor{sand}{HTML}{FCF3E2}
\definecolor{gold}{HTML}{93621F}
\newcommand{\smalltext}{\normalfont\scriptsize}
\newcommand{\maintext}{\normalfont\footnotesize}
\tikzset{every picture/.style={x=1mm,y=1mm},every node/.style={font=\maintext,align=center,text=ink,inner sep=0pt},head/.style={font=\normalfont\small\bfseries,anchor=west},edge/.style={draw=flow,line width=.6pt,-{Stealth[length=1.7mm]}},pipe/.style={draw=flow,line width=.6pt},nd/.style={draw=blue!75,fill=ice,line width=.55pt,rounded corners=.9mm},start/.style={nd,draw=gold!76,fill=sand},done/.style={nd,fill=mint,draw=teal!77},ref/.style={font=\smalltext,text=teal!92!black},method/.style={font=\smalltext,text=flow}}
\tikzset{cond/.style={font=\smalltext,text=gold!94!black},supply/.style={draw=gold,line width=.65pt,-{Stealth[length=1.7mm]}}}
\newcommand{\inputdown}[4]{\node[cond,anchor=south] at (#1,#2){#4};\draw[supply](#1,#2-1.35)--(#1,#3+.2);}
\hypersetup{hidelinks}
\begin{tikzpicture}
\begin{scope}[xshift=.1mm,yshift=5mm]
\node[start,minimum width=13mm,minimum height=15mm] at (6.5,-32){Action\\\eqref{eq:original-lagrangian}};
\draw[edge](14,-32)--(34.5,-32);
\inputdown{24.25}{-26.1}{-32}{$\chi=e^{-i\phi/\Lambda}\widetilde\chi$}
\node[nd,minimum width=20mm,minimum height=15mm]at (45.5,-32){Rotated\\action \eqref{eq:rotated-lagrangian}};
\draw[pipe](56.5,-32)--(77.5,-32);
\inputdown{67}{-26.1}{-32}{$\phi=\phi_0+\xi$\\$\widetilde\chi=\widetilde\chi_0+\widetilde\sigma$}

\draw[supply](67,-36.55)--(67,-32.2);
\node[cond,anchor=north]at(67,-37.9){Choice of\\free theory};
\draw[edge,rounded corners=1mm](77.5,-32)|-(92,-23);
\draw[edge,rounded corners=1mm](77.5,-32)|-(92,-41);
\inputdown{86}{-13.3}{-23}{BD vacuum and\\canonical commutators\vphantom{g}}
\node[nd,minimum width=20.5mm,minimum height=10.6mm] at (103.25,-23){Free SK\\propagators};
\node[nd,minimum width=20.5mm,minimum height=10.6mm] at (103.25,-41){Interaction\\vertices};
\draw[pipe,rounded corners=.7mm](114.5,-23)--(116.5,-23)--(116.5,-41)--(114.5,-41);
\draw[edge](116.5,-32)--(129,-32);
\inputdown{122.75}{-13.3}{-32}{Coupling order\vphantom{g}}
\node[done,minimum width=21mm,minimum height=15mm]at(140.5,-32){Tree-level\\SK integrals};
\end{scope}
\end{tikzpicture}%
\endgroup

%% file: figures/current/lean-signals.tex
\begingroup
\definecolor{ink}{HTML}{182E40}
\definecolor{flow}{HTML}{405C72}
\definecolor{ice}{HTML}{EFF5FC}
\definecolor{blue}{HTML}{426D9A}
\definecolor{teal}{HTML}{00665D}
\definecolor{mint}{HTML}{EAF7F3}
\definecolor{line}{HTML}{BDC9D1}
\definecolor{sand}{HTML}{FCF3E2}
\definecolor{gold}{HTML}{93621F}
\newcommand{\smalltext}{\normalfont\scriptsize}
\newcommand{\maintext}{\normalfont\footnotesize}
\tikzset{every picture/.style={x=1mm,y=1mm},every node/.style={font=\maintext,align=center,text=ink,inner sep=0pt},head/.style={font=\normalfont\small\bfseries,anchor=west},edge/.style={draw=flow,line width=.6pt,-{Stealth[length=1.7mm]}},pipe/.style={draw=flow,line width=.6pt},nd/.style={draw=blue!75,fill=ice,line width=.55pt,rounded corners=.9mm},start/.style={nd,draw=gold!76,fill=sand},done/.style={nd,fill=mint,draw=teal!77},ref/.style={font=\smalltext,text=teal!92!black},method/.style={font=\smalltext,text=flow}}
\tikzset{cond/.style={font=\smalltext,text=gold!94!black},supply/.style={draw=gold,line width=.65pt,-{Stealth[length=1.7mm]}}}
\newcommand{\spine}[2]{%
\draw[pipe,rounded corners=.75mm] (#1,-10)--(#2,-10)--(#2,-52)--(#1,-52);
\draw[pipe] (#1,-31)--(#2,-31);}
\newcommand{\shared}[3]{
\node[cond,anchor=south] at (#1,-25.1){#2};
\draw[supply](#1,-26.35)--(#1,-30.7);
\draw[supply](#1,-35.65)--(#1,-31.3);
\node[cond,anchor=north] at (#1,-36.9){#3};}
\newcommand{\cells}[4]{
\node at(110.6,#1){#3};
\node at(145.1,#1){#4};}
\newcommand{\chartbase}{

\node[method]at(58.8,1.7){Selected integrals};
\node[method]at(110.6,1.7){Finite $\lambda,\mu$};
\node[method,anchor=east]at(151.1,1.7){Large $\lambda,\mu$};
\begin{scope}[xshift=.1mm]
\node[start,minimum width=19.9mm,minimum height=14.7mm] at(10,-31){Tree-level\\SK integrals};
\draw[pipe](20.65,-31)--(21.9,-31);
\draw[edge,rounded corners=1mm](21.9,-31)|-(35.5,-10);
\draw[edge](21.9,-31)--(35.5,-31);
\draw[edge,rounded corners=1mm](21.9,-31)|-(35.5,-52);
\end{scope}
\foreach \y/\chan/\soft in {-10/{12\vert34}/k_s,-31/{123\vert4}/k_4,-52/{12\vert3}/k_3}{
  \node[cond,anchor=south] at (29.1,\y+3.9){$\chan$};
  \draw[supply](29.1,\y+3.05)--(29.1,\y+.3);
  \draw[supply](29.1,\y-3.05)--(29.1,\y-.3);
  \node[cond,anchor=north] at (29.1,\y-3.9){$\soft\to0$};
  \node[nd,minimum width=45mm,minimum height=14.7mm]at(58.8,\y){};
}
\node at(58.8,-7.45){Collapsed trispectrum\enspace$T_\xi^{12\vert34}$};
\node at(58.8,-28.45){Single-soft trispectrum\enspace$T_\xi^{123\vert4}$};
\node at(58.8,-49.45){Squeezed bispectrum\enspace$B_\xi^{12\vert3}$};
\node[method]at(58.8,-13.05){Integrals from Fig.~\ref{fig:four-point-diagrams}(a)--(c)};
\node[method]at(58.8,-34.05){Integrals from Fig.~\ref{fig:four-point-diagrams}(b)--(e)};
\node[method]at(58.8,-55.05){Integrals from Fig.~\ref{fig:squeezed-bispectrum-diagrams}(a)--(b)};
\spine{81.9}{83.4}
\shared{92.8}{Target\\oscillations}{Boundary\\prescriptions}
\node[cond,anchor=south] at(128.05,-25.1){$\lambda>\mu\to\infty$\\$\mu/\lambda$ fixed};
\draw[supply](128.05,-26.35)--(128.05,-30.7);}
\newcommand{\textcells}{
\cells{-10}{T_\xi^{12\vert34}}{\eqref{eq:b-collapsed-local}\\[-.35mm]$+$\\[-.35mm]\eqref{eq:b-collapsed-nonlocal}}{\eqref{eq:collapsed-total-clock}}
\cells{-31}{T_\xi^{123\vert4}}{\eqref{eq:app-external-soft-total-signal}}{\eqref{eq:single-soft-total}}
\cells{-52}{B_\xi^{12\vert3}}{\eqref{eq:app-bispectrum-total-signal}}{\eqref{eq:app-bispectrum-large-parameter-signal}}}
\hypersetup{hidelinks}
\begin{tikzpicture}
\chartbase

\foreach \y in {-10,-31,-52}{
\node[done,minimum width=12.6mm,minimum height=14.7mm]at(110.6,\y){};
\node[done,minimum width=11.8mm,minimum height=14.7mm]at(145.1,\y){};
}
\spine{103.7}{102.2}
\spine{117.5}{119}
\spine{138.6}{137.1}
\draw[edge](83.4,-31)--(102.2,-31);
\draw[edge](119,-31)--(137.1,-31);
\textcells
\end{tikzpicture}%
\endgroup

%% file: figures/current/collapsed_clock_component_amplitudes.tex
\begingroup
\definecolor{clockblue}{HTML}{416A9C}
\definecolor{clockgold}{HTML}{B1873F}
\definecolor{clockgreen}{HTML}{407D77}
\definecolor{clocktext}{HTML}{303030}
\resizebox{\linewidth}{!}{%
\begin{tikzpicture}[x=1bp,y=1bp,inner sep=0pt,outer sep=0pt,
  sample/.style={line width=.9078bp,line cap=rect},
  labeltext/.style={anchor=base west,text=clocktext,font=\fontsize{7}{8}\selectfont}]
  \path[use as bounding box] (0,0) rectangle (429.499,154);
  \pdfliteral direct {/Span <</ActualText (Clock amplitudes versus M_eff/H for c = 1 and c = 0.5.)>> BDC}%
  \node[anchor=south west] at (0,14)
    {\includegraphics[trim=0 14bp 0 0,clip]{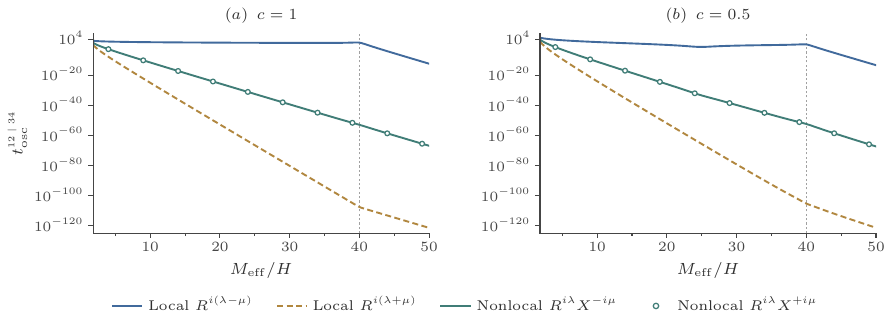}};
  \pdfliteral direct {EMC}%
  \draw[sample,clockblue] (54.163,7.137) -- ++(13.617,0);
  \draw[sample,clockgold,line cap=butt,dash pattern=on 2.894bp off 1.628bp] (133.104,7.137) -- ++(13.617,0);
  \draw[sample,clockgreen] (211.781,7.137) -- ++(13.616,0);
  \draw[clockgreen,line width=.6bp,fill=white] (314.614,7.137) circle[radius=1.3bp];
  \node[labeltext] at (71.184,4.754) {Local $R^{i(\lambda-\mu)}$};
  \node[labeltext] at (150.123,4.754) {Local $R^{i(\lambda+\mu)}$};
  \node[labeltext] at (228.798,4.754) {Nonlocal $R^{i\lambda}X^{+i\mu}$};
  \node[labeltext] at (324.823,4.754) {Nonlocal $R^{i\lambda}X^{-i\mu}$};
\end{tikzpicture}%
}%
\endgroup

%% file: figures/current/squeezed_bispectrum_diagrams.tex
\begin{tikzpicture}[x=1cm,y=1cm,
  light/.style={line width=0.8pt},
  heavy/.style={line width=0.8pt,dash pattern=on 3pt off 2pt,postaction={decorate},decoration={markings,mark=at position 0.54 with
 {\draw[solid,line width=0.65pt,line cap=butt,line join=miter]
 (-2.2pt,1.6pt)--(0,0)--(-2.2pt,-1.6pt);}}},
  vertex/.style={circle,fill=black,inner sep=1.8pt},
  vertexlabel/.style={font=\footnotesize,inner sep=1pt},   mix/.style={inner sep=0pt,font=\large},
  momentum/.style={font=\footnotesize,inner sep=1pt},
  panel/.style={font=\normalsize}]
\def\ExchangeLength{1.2}
\def\LegLength{1.5}
\pgfmathsetmacro{\HalfExchange}{\ExchangeLength/2}
\pgfmathsetmacro{\PanelELightLength}{\LegLength/sqrt(2)}
\begin{scope}
  \coordinate (V) at (-\HalfExchange,0); \coordinate (M) at (\HalfExchange,0);
  \draw[light] (V)--++(135:\LegLength);
  \draw[light] (V)--++(225:\LegLength); \draw[light] (M)--++(0:\LegLength);
  \draw[heavy] (V)--(M);
  \node[vertex] at (V) {}; \node[mix] at (M) {$\times$};
  \node[vertexlabel,above=5pt] at (V) {$\mathrm{A}$}; \node[vertexlabel,above=5pt] at (M) {$\mathrm{B}$};
  \path (V) ++(135:\LegLength) node[momentum,above left=1pt] {$k_1$};
  \path (V) ++(225:\LegLength) node[momentum,below left=1pt] {$k_2$};
  \path (M) ++(0:\LegLength) node[momentum,right=2pt] {$k_3$};
  \path (V)--node[momentum,midway,below=4pt] {$k_3$} (M);
  \node[panel] at (0,-1.85) {$(a)$};
\end{scope}
\begin{scope}[xshift=6.25cm]
  \coordinate (V) at (0,0);
  \coordinate (ML) at (-\ExchangeLength,0); \coordinate (MR) at (\ExchangeLength,0);
  \draw[light] (V)--++(90:\PanelELightLength);
  \draw[light] (ML)--++(180:\PanelELightLength); \draw[light] (MR)--++(0:\PanelELightLength);
  \draw[heavy] (ML)--(V); \draw[heavy] (V)--(MR);
  \node[vertex] at (V) {};
  \node[mix] at (ML) {$\times$}; \node[mix] at (MR) {$\times$};
  \node[vertexlabel,above=5pt] at (0.22,0) {$\mathrm{A}$}; \node[vertexlabel,above=5pt] at (ML) {$\mathrm{B}$}; \node[vertexlabel,above=5pt] at (MR) {$\mathrm{C}$};
  \path (V) ++(90:\PanelELightLength) node[momentum,above=2pt] {$k_1$};
  \path (ML) ++(180:\PanelELightLength) node[momentum,left=2pt] {$k_2$};
  \path (MR) ++(0:\PanelELightLength) node[momentum,right=2pt] {$k_3$};
  \path (ML)--node[momentum,midway,below=4pt] {$k_2$} (V);
  \path (V)--node[momentum,midway,below=4pt] {$k_3$} (MR);
  \node[panel] at (0,-1.85) {$(b)$};
\end{scope}
\end{tikzpicture}